\documentclass[twocolumn,prd,amsmath,amssymb,nofootinbib,superscriptaddress,floatfix]{revtex4-2}
\usepackage{graphicx}
\usepackage{booktabs}
\usepackage{xcolor}
\usepackage[colorlinks=true,allcolors=blue]{hyperref}

\newcommand{\Msun}{M_\odot}

\newcommand{\cosmic}{\textsc{cosmic}}
\newcommand{\jax}{\textsc{jax}}
\newcommand{\ad}{\textsc{ad\_sn\_popsyn}}
\newcommand{\PaperI}{Paper~I}
\newcommand{\llmfig}{ Generated with LLM assistance per Appendix~\ref{app:llm}.}
\providecommand\result[1]{\ifcsname #1\endcsname\csname #1\endcsname\else\textbf{??#1??}\fi}

\expandafter\providecommand\csname AgreeAllDecades\endcsname{}\expandafter\renewcommand\csname AgreeAllDecades\endcsname{\ensuremath{26}}
\expandafter\providecommand\csname AgreeAllMax\endcsname{}\expandafter\renewcommand\csname AgreeAllMax\endcsname{\ensuremath{2.48}}
\expandafter\providecommand\csname AgreeAllN\endcsname{}\expandafter\renewcommand\csname AgreeAllN\endcsname{\ensuremath{190}}
\expandafter\providecommand\csname AgreeAllSystemsMax\endcsname{}\expandafter\renewcommand\csname AgreeAllSystemsMax\endcsname{\ensuremath{148}}
\expandafter\providecommand\csname CachedBroad\endcsname{}\expandafter\renewcommand\csname CachedBroad\endcsname{\ensuremath{4.4}}
\expandafter\providecommand\csname CachedNarrow\endcsname{}\expandafter\renewcommand\csname CachedNarrow\endcsname{\ensuremath{5.9}}
\expandafter\providecommand\csname CollapseGridMax\endcsname{}\expandafter\renewcommand\csname CollapseGridMax\endcsname{\ensuremath{7.6}}
\expandafter\providecommand\csname CollapseGridMin\endcsname{}\expandafter\renewcommand\csname CollapseGridMin\endcsname{\ensuremath{5.2}}
\expandafter\providecommand\csname CombLifetime\endcsname{}\expandafter\renewcommand\csname CombLifetime\endcsname{\ensuremath{100}}
\expandafter\providecommand\csname CombScatter\endcsname{}\expandafter\renewcommand\csname CombScatter\endcsname{\ensuremath{0.05}}
\expandafter\providecommand\csname CurCatMax\endcsname{}\expandafter\renewcommand\csname CurCatMax\endcsname{\ensuremath{3.56}}
\expandafter\providecommand\csname DartBroadDiff\endcsname{}\expandafter\renewcommand\csname DartBroadDiff\endcsname{\ensuremath{0.0054}}
\expandafter\providecommand\csname DartBroadRatio\endcsname{}\expandafter\renewcommand\csname DartBroadRatio\endcsname{\ensuremath{1.70}}
\expandafter\providecommand\csname DartBudgetHours\endcsname{}\expandafter\renewcommand\csname DartBudgetHours\endcsname{\ensuremath{98.7}}
\expandafter\providecommand\csname DartLibKickMax\endcsname{}\expandafter\renewcommand\csname DartLibKickMax\endcsname{\ensuremath{432.0}}
\expandafter\providecommand\csname DartLibKickMin\endcsname{}\expandafter\renewcommand\csname DartLibKickMin\endcsname{\ensuremath{65.4}}
\expandafter\providecommand\csname DartNarrowDiff\endcsname{}\expandafter\renewcommand\csname DartNarrowDiff\endcsname{\ensuremath{0.0051}}
\expandafter\providecommand\csname DartNarrowRatio\endcsname{}\expandafter\renewcommand\csname DartNarrowRatio\endcsname{\ensuremath{2.28}}
\expandafter\providecommand\csname DartTiltHigh\endcsname{}\expandafter\renewcommand\csname DartTiltHigh\endcsname{\ensuremath{59}}
\expandafter\providecommand\csname DartTiltLow\endcsname{}\expandafter\renewcommand\csname DartTiltLow\endcsname{\ensuremath{58}}
\expandafter\providecommand\csname DartTiltMax\endcsname{}\expandafter\renewcommand\csname DartTiltMax\endcsname{\ensuremath{0.19}}
\expandafter\providecommand\csname GridHoursDetached\endcsname{}\expandafter\renewcommand\csname GridHoursDetached\endcsname{\ensuremath{1.08}}
\expandafter\providecommand\csname GridHoursEnvelope\endcsname{}\expandafter\renewcommand\csname GridHoursEnvelope\endcsname{\ensuremath{0.60}}
\expandafter\providecommand\csname IsoAloneShare\endcsname{}\expandafter\renewcommand\csname IsoAloneShare\endcsname{\ensuremath{66}}
\expandafter\providecommand\csname IsoBinaryFraction\endcsname{}\expandafter\renewcommand\csname IsoBinaryFraction\endcsname{\ensuremath{0.69}}
\expandafter\providecommand\csname IsoBirthFixedMean\endcsname{}\expandafter\renewcommand\csname IsoBirthFixedMean\endcsname{\ensuremath{0.221}}
\expandafter\providecommand\csname IsoBirthFixedSd\endcsname{}\expandafter\renewcommand\csname IsoBirthFixedSd\endcsname{\ensuremath{0.120}}
\expandafter\providecommand\csname IsoBirthMainMean\endcsname{}\expandafter\renewcommand\csname IsoBirthMainMean\endcsname{\ensuremath{0.222}}
\expandafter\providecommand\csname IsoBirthMainSd\endcsname{}\expandafter\renewcommand\csname IsoBirthMainSd\endcsname{\ensuremath{0.120}}
\expandafter\providecommand\csname IsoBirthSd\endcsname{}\expandafter\renewcommand\csname IsoBirthSd\endcsname{\ensuremath{0.14}}
\expandafter\providecommand\csname IsoBirthWideMean\endcsname{}\expandafter\renewcommand\csname IsoBirthWideMean\endcsname{\ensuremath{0.223}}
\expandafter\providecommand\csname IsoBirthWideSd\endcsname{}\expandafter\renewcommand\csname IsoBirthWideSd\endcsname{\ensuremath{0.119}}
\expandafter\providecommand\csname IsoCatVersion\endcsname{}\expandafter\renewcommand\csname IsoCatVersion\endcsname{\ensuremath{2.9.0}}
\expandafter\providecommand\csname IsoCcHi\endcsname{}\expandafter\renewcommand\csname IsoCcHi\endcsname{\ensuremath{380}}
\expandafter\providecommand\csname IsoCcLo\endcsname{}\expandafter\renewcommand\csname IsoCcLo\endcsname{\ensuremath{300}}
\expandafter\providecommand\csname IsoDmScatter\endcsname{}\expandafter\renewcommand\csname IsoDmScatter\endcsname{\ensuremath{0.35}}
\expandafter\providecommand\csname IsoHi\endcsname{}\expandafter\renewcommand\csname IsoHi\endcsname{\ensuremath{0.34}}
\expandafter\providecommand\csname IsoLambdaMean\endcsname{}\expandafter\renewcommand\csname IsoLambdaMean\endcsname{\ensuremath{-1.2}}
\expandafter\providecommand\csname IsoLambdaSd\endcsname{}\expandafter\renewcommand\csname IsoLambdaSd\endcsname{\ensuremath{1.1}}
\expandafter\providecommand\csname IsoLo\endcsname{}\expandafter\renewcommand\csname IsoLo\endcsname{\ensuremath{0.10}}
\expandafter\providecommand\csname IsoMean\endcsname{}\expandafter\renewcommand\csname IsoMean\endcsname{\ensuremath{0.22}}
\expandafter\providecommand\csname IsoMetallicity\endcsname{}\expandafter\renewcommand\csname IsoMetallicity\endcsname{\ensuremath{0.02}}
\expandafter\providecommand\csname IsoN\endcsname{}\expandafter\renewcommand\csname IsoN\endcsname{\ensuremath{48}}
\expandafter\providecommand\csname IsoNoDmMean\endcsname{}\expandafter\renewcommand\csname IsoNoDmMean\endcsname{\ensuremath{0.28}}
\expandafter\providecommand\csname IsoParallaxN\endcsname{}\expandafter\renewcommand\csname IsoParallaxN\endcsname{\ensuremath{41}}
\expandafter\providecommand\csname IsoRepN\endcsname{}\expandafter\renewcommand\csname IsoRepN\endcsname{\ensuremath{400}}
\expandafter\providecommand\csname IsoSd\endcsname{}\expandafter\renewcommand\csname IsoSd\endcsname{\ensuremath{0.12}}
\expandafter\providecommand\csname IsoSelSlope\endcsname{}\expandafter\renewcommand\csname IsoSelSlope\endcsname{\ensuremath{0.48}}
\expandafter\providecommand\csname IsoSmallStepMax\endcsname{}\expandafter\renewcommand\csname IsoSmallStepMax\endcsname{\ensuremath{0.03}}
\expandafter\providecommand\csname JointAgeBareKick\endcsname{}\expandafter\renewcommand\csname JointAgeBareKick\endcsname{\ensuremath{300}}
\expandafter\providecommand\csname JointAgeDnsBareMean\endcsname{}\expandafter\renewcommand\csname JointAgeDnsBareMean\endcsname{\ensuremath{-0.35}}
\expandafter\providecommand\csname JointAgeDnsFactor\endcsname{}\expandafter\renewcommand\csname JointAgeDnsFactor\endcsname{\ensuremath{4.5}}
\expandafter\providecommand\csname JointAgeDnsMean\endcsname{}\expandafter\renewcommand\csname JointAgeDnsMean\endcsname{\ensuremath{1.15}}
\expandafter\providecommand\csname JointAgeFreeBareMean\endcsname{}\expandafter\renewcommand\csname JointAgeFreeBareMean\endcsname{\ensuremath{0.11}}
\expandafter\providecommand\csname JointAgeFreeBareSd\endcsname{}\expandafter\renewcommand\csname JointAgeFreeBareSd\endcsname{\ensuremath{0.14}}
\expandafter\providecommand\csname JointAgeFreeIsoMean\endcsname{}\expandafter\renewcommand\csname JointAgeFreeIsoMean\endcsname{\ensuremath{0.29}}
\expandafter\providecommand\csname JointAgeFreeIsoSd\endcsname{}\expandafter\renewcommand\csname JointAgeFreeIsoSd\endcsname{\ensuremath{0.16}}
\expandafter\providecommand\csname JointAgeFreeMean\endcsname{}\expandafter\renewcommand\csname JointAgeFreeMean\endcsname{\ensuremath{0.38}}
\expandafter\providecommand\csname JointAgeFreeSd\endcsname{}\expandafter\renewcommand\csname JointAgeFreeSd\endcsname{\ensuremath{0.15}}
\expandafter\providecommand\csname JointAgeGridLo\endcsname{}\expandafter\renewcommand\csname JointAgeGridLo\endcsname{\ensuremath{-0.6}}
\expandafter\providecommand\csname JointAgeIsoKick\endcsname{}\expandafter\renewcommand\csname JointAgeIsoKick\endcsname{\ensuremath{340}}
\expandafter\providecommand\csname JointAgeJointKick\endcsname{}\expandafter\renewcommand\csname JointAgeJointKick\endcsname{\ensuremath{360}}
\expandafter\providecommand\csname JointAgeLowBareMean\endcsname{}\expandafter\renewcommand\csname JointAgeLowBareMean\endcsname{\ensuremath{0.21}}
\expandafter\providecommand\csname JointAgeLowBareSd\endcsname{}\expandafter\renewcommand\csname JointAgeLowBareSd\endcsname{\ensuremath{0.14}}
\expandafter\providecommand\csname JointAgeLowIsoMean\endcsname{}\expandafter\renewcommand\csname JointAgeLowIsoMean\endcsname{\ensuremath{0.42}}
\expandafter\providecommand\csname JointAgeLowIsoSd\endcsname{}\expandafter\renewcommand\csname JointAgeLowIsoSd\endcsname{\ensuremath{0.16}}
\expandafter\providecommand\csname JointAgeLowMean\endcsname{}\expandafter\renewcommand\csname JointAgeLowMean\endcsname{\ensuremath{0.50}}
\expandafter\providecommand\csname JointAgeLowSd\endcsname{}\expandafter\renewcommand\csname JointAgeLowSd\endcsname{\ensuremath{0.16}}
\expandafter\providecommand\csname JointAgeOrthBareMean\endcsname{}\expandafter\renewcommand\csname JointAgeOrthBareMean\endcsname{\ensuremath{-0.09}}
\expandafter\providecommand\csname JointAgeOrthBareSd\endcsname{}\expandafter\renewcommand\csname JointAgeOrthBareSd\endcsname{\ensuremath{0.12}}
\expandafter\providecommand\csname JointAgeOrthIsoMean\endcsname{}\expandafter\renewcommand\csname JointAgeOrthIsoMean\endcsname{\ensuremath{0.02}}
\expandafter\providecommand\csname JointAgeOrthIsoSd\endcsname{}\expandafter\renewcommand\csname JointAgeOrthIsoSd\endcsname{\ensuremath{0.14}}
\expandafter\providecommand\csname JointAgeOrthMean\endcsname{}\expandafter\renewcommand\csname JointAgeOrthMean\endcsname{\ensuremath{0.13}}
\expandafter\providecommand\csname JointAgeOrthSd\endcsname{}\expandafter\renewcommand\csname JointAgeOrthSd\endcsname{\ensuremath{0.14}}
\expandafter\providecommand\csname JointAgePmBareMean\endcsname{}\expandafter\renewcommand\csname JointAgePmBareMean\endcsname{\ensuremath{-0.15}}
\expandafter\providecommand\csname JointAgePmBareSd\endcsname{}\expandafter\renewcommand\csname JointAgePmBareSd\endcsname{\ensuremath{0.13}}
\expandafter\providecommand\csname JointAgePmIsoMean\endcsname{}\expandafter\renewcommand\csname JointAgePmIsoMean\endcsname{\ensuremath{-0.04}}
\expandafter\providecommand\csname JointAgePmIsoSd\endcsname{}\expandafter\renewcommand\csname JointAgePmIsoSd\endcsname{\ensuremath{0.15}}
\expandafter\providecommand\csname JointAgePmMean\endcsname{}\expandafter\renewcommand\csname JointAgePmMean\endcsname{\ensuremath{0.08}}
\expandafter\providecommand\csname JointAgePmSd\endcsname{}\expandafter\renewcommand\csname JointAgePmSd\endcsname{\ensuremath{0.15}}
\expandafter\providecommand\csname JointAgeRefBareMean\endcsname{}\expandafter\renewcommand\csname JointAgeRefBareMean\endcsname{\ensuremath{0.12}}
\expandafter\providecommand\csname JointAgeRefBareSd\endcsname{}\expandafter\renewcommand\csname JointAgeRefBareSd\endcsname{\ensuremath{0.11}}
\expandafter\providecommand\csname JointAgeRefIsoMean\endcsname{}\expandafter\renewcommand\csname JointAgeRefIsoMean\endcsname{\ensuremath{0.22}}
\expandafter\providecommand\csname JointAgeRefIsoSd\endcsname{}\expandafter\renewcommand\csname JointAgeRefIsoSd\endcsname{\ensuremath{0.12}}
\expandafter\providecommand\csname JointAgeRefMean\endcsname{}\expandafter\renewcommand\csname JointAgeRefMean\endcsname{\ensuremath{0.28}}
\expandafter\providecommand\csname JointAgeRefSd\endcsname{}\expandafter\renewcommand\csname JointAgeRefSd\endcsname{\ensuremath{0.12}}
\expandafter\providecommand\csname JointAgeSpinBareMean\endcsname{}\expandafter\renewcommand\csname JointAgeSpinBareMean\endcsname{\ensuremath{0.30}}
\expandafter\providecommand\csname JointAgeSpinBareSd\endcsname{}\expandafter\renewcommand\csname JointAgeSpinBareSd\endcsname{\ensuremath{0.14}}
\expandafter\providecommand\csname JointAgeSpinIsoMean\endcsname{}\expandafter\renewcommand\csname JointAgeSpinIsoMean\endcsname{\ensuremath{0.51}}
\expandafter\providecommand\csname JointAgeSpinIsoSd\endcsname{}\expandafter\renewcommand\csname JointAgeSpinIsoSd\endcsname{\ensuremath{0.16}}
\expandafter\providecommand\csname JointAgeSpinMean\endcsname{}\expandafter\renewcommand\csname JointAgeSpinMean\endcsname{\ensuremath{0.57}}
\expandafter\providecommand\csname JointAgeSpinSd\endcsname{}\expandafter\renewcommand\csname JointAgeSpinSd\endcsname{\ensuremath{0.15}}
\expandafter\providecommand\csname JointIsoMean\endcsname{}\expandafter\renewcommand\csname JointIsoMean\endcsname{\ensuremath{0.23}}
\expandafter\providecommand\csname JointLooMax\endcsname{}\expandafter\renewcommand\csname JointLooMax\endcsname{\ensuremath{0.30}}
\expandafter\providecommand\csname JointLooMin\endcsname{}\expandafter\renewcommand\csname JointLooMin\endcsname{\ensuremath{0.26}}
\expandafter\providecommand\csname JointMean\endcsname{}\expandafter\renewcommand\csname JointMean\endcsname{\ensuremath{0.28}}
\expandafter\providecommand\csname KiAnchor\endcsname{}\expandafter\renewcommand\csname KiAnchor\endcsname{\ensuremath{1.2}}
\expandafter\providecommand\csname KiCcHi\endcsname{}\expandafter\renewcommand\csname KiCcHi\endcsname{\ensuremath{1400}}
\expandafter\providecommand\csname KiCcLo\endcsname{}\expandafter\renewcommand\csname KiCcLo\endcsname{\ensuremath{540}}
\expandafter\providecommand\csname KiCcRef\endcsname{}\expandafter\renewcommand\csname KiCcRef\endcsname{\ensuremath{270}}
\expandafter\providecommand\csname KiDetFall\endcsname{}\expandafter\renewcommand\csname KiDetFall\endcsname{\ensuremath{6.4}}
\expandafter\providecommand\csname KiEcHi\endcsname{}\expandafter\renewcommand\csname KiEcHi\endcsname{\ensuremath{100}}
\expandafter\providecommand\csname KiEcLo\endcsname{}\expandafter\renewcommand\csname KiEcLo\endcsname{\ensuremath{40}}
\expandafter\providecommand\csname KiEcRef\endcsname{}\expandafter\renewcommand\csname KiEcRef\endcsname{\ensuremath{20}}
\expandafter\providecommand\csname KiGridHi\endcsname{}\expandafter\renewcommand\csname KiGridHi\endcsname{\ensuremath{2.4}}
\expandafter\providecommand\csname KiGridLo\endcsname{}\expandafter\renewcommand\csname KiGridLo\endcsname{\ensuremath{0}}
\expandafter\providecommand\csname KiGridN\endcsname{}\expandafter\renewcommand\csname KiGridN\endcsname{\ensuremath{13}}
\expandafter\providecommand\csname KiHi\endcsname{}\expandafter\renewcommand\csname KiHi\endcsname{\ensuremath{1.65}}
\expandafter\providecommand\csname KiHiNinety\endcsname{}\expandafter\renewcommand\csname KiHiNinety\endcsname{\ensuremath{1.98}}
\expandafter\providecommand\csname KiLevel\endcsname{}\expandafter\renewcommand\csname KiLevel\endcsname{\ensuremath{68}}
\expandafter\providecommand\csname KiLevelWide\endcsname{}\expandafter\renewcommand\csname KiLevelWide\endcsname{\ensuremath{90}}
\expandafter\providecommand\csname KiLo\endcsname{}\expandafter\renewcommand\csname KiLo\endcsname{\ensuremath{0.69}}
\expandafter\providecommand\csname KiLoNinety\endcsname{}\expandafter\renewcommand\csname KiLoNinety\endcsname{\ensuremath{0.40}}
\expandafter\providecommand\csname KiLooRestHi\endcsname{}\expandafter\renewcommand\csname KiLooRestHi\endcsname{\ensuremath{1.25}}
\expandafter\providecommand\csname KiLooRestLo\endcsname{}\expandafter\renewcommand\csname KiLooRestLo\endcsname{\ensuremath{1.05}}
\expandafter\providecommand\csname KiMean\endcsname{}\expandafter\renewcommand\csname KiMean\endcsname{\ensuremath{1.16}}
\expandafter\providecommand\csname KiNoDblMean\endcsname{}\expandafter\renewcommand\csname KiNoDblMean\endcsname{\ensuremath{0.84}}
\expandafter\providecommand\csname KiNoDetEdgeHigh\endcsname{}\expandafter\renewcommand\csname KiNoDetEdgeHigh\endcsname{\ensuremath{0.12}}
\expandafter\providecommand\csname KiNoDetMean\endcsname{}\expandafter\renewcommand\csname KiNoDetMean\endcsname{\ensuremath{1.83}}
\expandafter\providecommand\csname KiNoOutHi\endcsname{}\expandafter\renewcommand\csname KiNoOutHi\endcsname{\ensuremath{1.28}}
\expandafter\providecommand\csname KiNoOutLo\endcsname{}\expandafter\renewcommand\csname KiNoOutLo\endcsname{\ensuremath{0.35}}
\expandafter\providecommand\csname KiNoOutShift\endcsname{}\expandafter\renewcommand\csname KiNoOutShift\endcsname{\ensuremath{0.7}}
\expandafter\providecommand\csname KiPrimaryN\endcsname{}\expandafter\renewcommand\csname KiPrimaryN\endcsname{\ensuremath{7}}
\expandafter\providecommand\csname KiProbeAlphaHi\endcsname{}\expandafter\renewcommand\csname KiProbeAlphaHi\endcsname{\ensuremath{4.1}}
\expandafter\providecommand\csname KiProbeAlphaLo\endcsname{}\expandafter\renewcommand\csname KiProbeAlphaLo\endcsname{\ensuremath{0.12}}
\expandafter\providecommand\csname KiProbeEssMax\endcsname{}\expandafter\renewcommand\csname KiProbeEssMax\endcsname{\ensuremath{5}}
\expandafter\providecommand\csname KiRiseMax\endcsname{}\expandafter\renewcommand\csname KiRiseMax\endcsname{\ensuremath{3.1}}
\expandafter\providecommand\csname KiRiseN\endcsname{}\expandafter\renewcommand\csname KiRiseN\endcsname{\ensuremath{4}}
\expandafter\providecommand\csname KiSd\endcsname{}\expandafter\renewcommand\csname KiSd\endcsname{\ensuremath{0.47}}
\expandafter\providecommand\csname KiYieldFall\endcsname{}\expandafter\renewcommand\csname KiYieldFall\endcsname{\ensuremath{5.2}}
\expandafter\providecommand\csname KinCutoff\endcsname{}\expandafter\renewcommand\csname KinCutoff\endcsname{\ensuremath{116}}
\expandafter\providecommand\csname KinDecayOneLoss\endcsname{}\expandafter\renewcommand\csname KinDecayOneLoss\endcsname{\ensuremath{29}}
\expandafter\providecommand\csname KinDecayOneMean\endcsname{}\expandafter\renewcommand\csname KinDecayOneMean\endcsname{\ensuremath{-0.15}}
\expandafter\providecommand\csname KinDecayOneSd\endcsname{}\expandafter\renewcommand\csname KinDecayOneSd\endcsname{\ensuremath{0.13}}
\expandafter\providecommand\csname KinDecayTenGain\endcsname{}\expandafter\renewcommand\csname KinDecayTenGain\endcsname{\ensuremath{6.8}}
\expandafter\providecommand\csname KinDecayTenMean\endcsname{}\expandafter\renewcommand\csname KinDecayTenMean\endcsname{\ensuremath{0.35}}
\expandafter\providecommand\csname KinDecayTenSd\endcsname{}\expandafter\renewcommand\csname KinDecayTenSd\endcsname{\ensuremath{0.16}}
\expandafter\providecommand\csname KinDecayThreeGain\endcsname{}\expandafter\renewcommand\csname KinDecayThreeGain\endcsname{\ensuremath{-7.3}}
\expandafter\providecommand\csname KinDecayThreeMean\endcsname{}\expandafter\renewcommand\csname KinDecayThreeMean\endcsname{\ensuremath{0.25}}
\expandafter\providecommand\csname KinDecayThreeSd\endcsname{}\expandafter\renewcommand\csname KinDecayThreeSd\endcsname{\ensuremath{0.18}}
\expandafter\providecommand\csname KinDirOne\endcsname{}\expandafter\renewcommand\csname KinDirOne\endcsname{\ensuremath{0.005}}
\expandafter\providecommand\csname KinDirShort\endcsname{}\expandafter\renewcommand\csname KinDirShort\endcsname{\ensuremath{0.7}}
\expandafter\providecommand\csname KinFixedMean\endcsname{}\expandafter\renewcommand\csname KinFixedMean\endcsname{\ensuremath{0.51}}
\expandafter\providecommand\csname KinFixedSd\endcsname{}\expandafter\renewcommand\csname KinFixedSd\endcsname{\ensuremath{0.16}}
\expandafter\providecommand\csname KinFreeMean\endcsname{}\expandafter\renewcommand\csname KinFreeMean\endcsname{\ensuremath{0.29}}
\expandafter\providecommand\csname KinFreeSd\endcsname{}\expandafter\renewcommand\csname KinFreeSd\endcsname{\ensuremath{0.16}}
\expandafter\providecommand\csname KinGainNull\endcsname{}\expandafter\renewcommand\csname KinGainNull\endcsname{\ensuremath{1.7}}
\expandafter\providecommand\csname KinGainWrong\endcsname{}\expandafter\renewcommand\csname KinGainWrong\endcsname{\ensuremath{8.7}}
\expandafter\providecommand\csname KinHeldBoth\endcsname{}\expandafter\renewcommand\csname KinHeldBoth\endcsname{\ensuremath{5.9}}
\expandafter\providecommand\csname KinHeldBothThick\endcsname{}\expandafter\renewcommand\csname KinHeldBothThick\endcsname{\ensuremath{0.5}}
\expandafter\providecommand\csname KinHeldDrop\endcsname{}\expandafter\renewcommand\csname KinHeldDrop\endcsname{\ensuremath{-1}}
\expandafter\providecommand\csname KinHeldFalse\endcsname{}\expandafter\renewcommand\csname KinHeldFalse\endcsname{\ensuremath{1.5}}
\expandafter\providecommand\csname KinHeldGain\endcsname{}\expandafter\renewcommand\csname KinHeldGain\endcsname{\ensuremath{-4.5}}
\expandafter\providecommand\csname KinHeldHigh\endcsname{}\expandafter\renewcommand\csname KinHeldHigh\endcsname{\ensuremath{-2.4}}
\expandafter\providecommand\csname KinHeldLow\endcsname{}\expandafter\renewcommand\csname KinHeldLow\endcsname{\ensuremath{-7.0}}
\expandafter\providecommand\csname KinHeldN\endcsname{}\expandafter\renewcommand\csname KinHeldN\endcsname{\ensuremath{85}}
\expandafter\providecommand\csname KinHeldPower\endcsname{}\expandafter\renewcommand\csname KinHeldPower\endcsname{\ensuremath{85}}
\expandafter\providecommand\csname KinHeldRef\endcsname{}\expandafter\renewcommand\csname KinHeldRef\endcsname{\ensuremath{9.9}}
\expandafter\providecommand\csname KinHeldScale\endcsname{}\expandafter\renewcommand\csname KinHeldScale\endcsname{\ensuremath{1.04}}
\expandafter\providecommand\csname KinHeldSep\endcsname{}\expandafter\renewcommand\csname KinHeldSep\endcsname{\ensuremath{2.2}}
\expandafter\providecommand\csname KinHeldSepThick\endcsname{}\expandafter\renewcommand\csname KinHeldSepThick\endcsname{\ensuremath{-0.4}}
\expandafter\providecommand\csname KinMiss\endcsname{}\expandafter\renewcommand\csname KinMiss\endcsname{\ensuremath{115}}
\expandafter\providecommand\csname KinMockN\endcsname{}\expandafter\renewcommand\csname KinMockN\endcsname{\ensuremath{200}}
\expandafter\providecommand\csname KinMockSets\endcsname{}\expandafter\renewcommand\csname KinMockSets\endcsname{\ensuremath{\text{nine}}}
\expandafter\providecommand\csname KinNFourGain\endcsname{}\expandafter\renewcommand\csname KinNFourGain\endcsname{\ensuremath{9.5}}
\expandafter\providecommand\csname KinNFourMean\endcsname{}\expandafter\renewcommand\csname KinNFourMean\endcsname{\ensuremath{0.28}}
\expandafter\providecommand\csname KinNFourSd\endcsname{}\expandafter\renewcommand\csname KinNFourSd\endcsname{\ensuremath{0.16}}
\expandafter\providecommand\csname KinNoFlux\endcsname{}\expandafter\renewcommand\csname KinNoFlux\endcsname{\ensuremath{0.30}}
\expandafter\providecommand\csname KinNoHigh\endcsname{}\expandafter\renewcommand\csname KinNoHigh\endcsname{\ensuremath{0.29}}
\expandafter\providecommand\csname KinOldHighHi\endcsname{}\expandafter\renewcommand\csname KinOldHighHi\endcsname{\ensuremath{0.12}}
\expandafter\providecommand\csname KinOldHighLo\endcsname{}\expandafter\renewcommand\csname KinOldHighLo\endcsname{\ensuremath{0.06}}
\expandafter\providecommand\csname KinOldPm\endcsname{}\expandafter\renewcommand\csname KinOldPm\endcsname{\ensuremath{0.16}}
\expandafter\providecommand\csname KinOtherMax\endcsname{}\expandafter\renewcommand\csname KinOtherMax\endcsname{\ensuremath{0.1}}
\expandafter\providecommand\csname KinPmHalf\endcsname{}\expandafter\renewcommand\csname KinPmHalf\endcsname{\ensuremath{0.3}}
\expandafter\providecommand\csname KinPoolHit\endcsname{}\expandafter\renewcommand\csname KinPoolHit\endcsname{\ensuremath{534}}
\expandafter\providecommand\csname KinPoolN\endcsname{}\expandafter\renewcommand\csname KinPoolN\endcsname{\ensuremath{800}}
\expandafter\providecommand\csname KinScaleGain\endcsname{}\expandafter\renewcommand\csname KinScaleGain\endcsname{\ensuremath{7.2}}
\expandafter\providecommand\csname KinScaleHi\endcsname{}\expandafter\renewcommand\csname KinScaleHi\endcsname{\ensuremath{0.76}}
\expandafter\providecommand\csname KinScaleLo\endcsname{}\expandafter\renewcommand\csname KinScaleLo\endcsname{\ensuremath{0.67}}
\expandafter\providecommand\csname KinScaleMed\endcsname{}\expandafter\renewcommand\csname KinScaleMed\endcsname{\ensuremath{0.71}}
\expandafter\providecommand\csname KinScalePeak\endcsname{}\expandafter\renewcommand\csname KinScalePeak\endcsname{\ensuremath{9.5}}
\expandafter\providecommand\csname KinShift\endcsname{}\expandafter\renewcommand\csname KinShift\endcsname{\ensuremath{0.3}}
\expandafter\providecommand\csname KinSpinLow\endcsname{}\expandafter\renewcommand\csname KinSpinLow\endcsname{\ensuremath{0.42}}
\expandafter\providecommand\csname KinSpinOrth\endcsname{}\expandafter\renewcommand\csname KinSpinOrth\endcsname{\ensuremath{0.02}}
\expandafter\providecommand\csname KinStaticMean\endcsname{}\expandafter\renewcommand\csname KinStaticMean\endcsname{\ensuremath{0.18}}
\expandafter\providecommand\csname KinThinLoss\endcsname{}\expandafter\renewcommand\csname KinThinLoss\endcsname{\ensuremath{49.5}}
\expandafter\providecommand\csname KinThinThreeMean\endcsname{}\expandafter\renewcommand\csname KinThinThreeMean\endcsname{\ensuremath{0.40}}
\expandafter\providecommand\csname KinThinThreeSd\endcsname{}\expandafter\renewcommand\csname KinThinThreeSd\endcsname{\ensuremath{0.20}}
\expandafter\providecommand\csname KinUpperFixed\endcsname{}\expandafter\renewcommand\csname KinUpperFixed\endcsname{\ensuremath{27}}
\expandafter\providecommand\csname KinUpperMain\endcsname{}\expandafter\renewcommand\csname KinUpperMain\endcsname{\ensuremath{20}}
\expandafter\providecommand\csname KinUpperWide\endcsname{}\expandafter\renewcommand\csname KinUpperWide\endcsname{\ensuremath{15}}
\expandafter\providecommand\csname KinWorldCover\endcsname{}\expandafter\renewcommand\csname KinWorldCover\endcsname{\ensuremath{60}}
\expandafter\providecommand\csname KinWorldFixed\endcsname{}\expandafter\renewcommand\csname KinWorldFixed\endcsname{\ensuremath{0.15}}
\expandafter\providecommand\csname KinWorldFree\endcsname{}\expandafter\renewcommand\csname KinWorldFree\endcsname{\ensuremath{0.09}}
\expandafter\providecommand\csname KinWorldNineScale\endcsname{}\expandafter\renewcommand\csname KinWorldNineScale\endcsname{\ensuremath{0.82}}
\expandafter\providecommand\csname KinWorldOld\endcsname{}\expandafter\renewcommand\csname KinWorldOld\endcsname{\ensuremath{0.07}}
\expandafter\providecommand\csname LallExpNinetyFive\endcsname{}\expandafter\renewcommand\csname LallExpNinetyFive\endcsname{\ensuremath{76.4}}
\expandafter\providecommand\csname LallExpSixtyEight\endcsname{}\expandafter\renewcommand\csname LallExpSixtyEight\endcsname{\ensuremath{54.6}}
\expandafter\providecommand\csname LallInNinetyFive\endcsname{}\expandafter\renewcommand\csname LallInNinetyFive\endcsname{\ensuremath{74}}
\expandafter\providecommand\csname LallInSixtyEight\endcsname{}\expandafter\renewcommand\csname LallInSixtyEight\endcsname{\ensuremath{44}}
\expandafter\providecommand\csname LallN\endcsname{}\expandafter\renewcommand\csname LallN\endcsname{\ensuremath{80}}
\expandafter\providecommand\csname LbcMeanDiffMax\endcsname{}\expandafter\renewcommand\csname LbcMeanDiffMax\endcsname{\ensuremath{0.028}}
\expandafter\providecommand\csname LbcMeanDiffMaxSd\endcsname{}\expandafter\renewcommand\csname LbcMeanDiffMaxSd\endcsname{\ensuremath{0.15}}
\expandafter\providecommand\csname LbcSystems\endcsname{}\expandafter\renewcommand\csname LbcSystems\endcsname{\ensuremath{256}}
\expandafter\providecommand\csname LcovCoreHoursMed\endcsname{}\expandafter\renewcommand\csname LcovCoreHoursMed\endcsname{\ensuremath{0.28}}
\expandafter\providecommand\csname LineIdentDefect\endcsname{}\expandafter\renewcommand\csname LineIdentDefect\endcsname{\ensuremath{55}}
\expandafter\providecommand\csname LineIdentMax\endcsname{}\expandafter\renewcommand\csname LineIdentMax\endcsname{\ensuremath{8\times10^{-11}}}
\expandafter\providecommand\csname LineIdentN\endcsname{}\expandafter\renewcommand\csname LineIdentN\endcsname{\ensuremath{36}}
\expandafter\providecommand\csname LineMain\endcsname{}\expandafter\renewcommand\csname LineMain\endcsname{\ensuremath{16384}}
\expandafter\providecommand\csname LineMinEss\endcsname{}\expandafter\renewcommand\csname LineMinEss\endcsname{\ensuremath{400}}
\expandafter\providecommand\csname LinePilot\endcsname{}\expandafter\renewcommand\csname LinePilot\endcsname{\ensuremath{2048}}
\expandafter\providecommand\csname LineTopShare\endcsname{}\expandafter\renewcommand\csname LineTopShare\endcsname{\ensuremath{5}}
\expandafter\providecommand\csname LowCat\endcsname{}\expandafter\renewcommand\csname LowCat\endcsname{\ensuremath{-0.014\pm0.007}}
\expandafter\providecommand\csname LwidInSixtyEight\endcsname{}\expandafter\renewcommand\csname LwidInSixtyEight\endcsname{\ensuremath{36}}
\expandafter\providecommand\csname LwidN\endcsname{}\expandafter\renewcommand\csname LwidN\endcsname{\ensuremath{64}}
\expandafter\providecommand\csname MotionBhGamma\endcsname{}\expandafter\renewcommand\csname MotionBhGamma\endcsname{\ensuremath{97}}
\expandafter\providecommand\csname MotionBhHi\endcsname{}\expandafter\renewcommand\csname MotionBhHi\endcsname{\ensuremath{73.6}}
\expandafter\providecommand\csname MotionBhHot\endcsname{}\expandafter\renewcommand\csname MotionBhHot\endcsname{\ensuremath{42.2}}
\expandafter\providecommand\csname MotionBhLo\endcsname{}\expandafter\renewcommand\csname MotionBhLo\endcsname{\ensuremath{54.2}}
\expandafter\providecommand\csname MotionBhMed\endcsname{}\expandafter\renewcommand\csname MotionBhMed\endcsname{\ensuremath{63.1}}
\expandafter\providecommand\csname MotionBhShape\endcsname{}\expandafter\renewcommand\csname MotionBhShape\endcsname{\ensuremath{1.71}}
\expandafter\providecommand\csname MotionIso\endcsname{}\expandafter\renewcommand\csname MotionIso\endcsname{\ensuremath{0.079}}
\expandafter\providecommand\csname MotionJointHi\endcsname{}\expandafter\renewcommand\csname MotionJointHi\endcsname{\ensuremath{0.282}}
\expandafter\providecommand\csname MotionJointHot\endcsname{}\expandafter\renewcommand\csname MotionJointHot\endcsname{\ensuremath{0.307}}
\expandafter\providecommand\csname MotionJointLo\endcsname{}\expandafter\renewcommand\csname MotionJointLo\endcsname{\ensuremath{0.067}}
\expandafter\providecommand\csname MotionJointMed\endcsname{}\expandafter\renewcommand\csname MotionJointMed\endcsname{\ensuremath{0.164}}
\expandafter\providecommand\csname MotionLeft\endcsname{}\expandafter\renewcommand\csname MotionLeft\endcsname{\ensuremath{-0.69}}
\expandafter\providecommand\csname MotionNsGamma\endcsname{}\expandafter\renewcommand\csname MotionNsGamma\endcsname{\ensuremath{138}}
\expandafter\providecommand\csname MotionNsHi\endcsname{}\expandafter\renewcommand\csname MotionNsHi\endcsname{\ensuremath{94.5}}
\expandafter\providecommand\csname MotionNsHot\endcsname{}\expandafter\renewcommand\csname MotionNsHot\endcsname{\ensuremath{68.1}}
\expandafter\providecommand\csname MotionNsLo\endcsname{}\expandafter\renewcommand\csname MotionNsLo\endcsname{\ensuremath{75.7}}
\expandafter\providecommand\csname MotionNsMed\endcsname{}\expandafter\renewcommand\csname MotionNsMed\endcsname{\ensuremath{84.5}}
\expandafter\providecommand\csname MotionNsShape\endcsname{}\expandafter\renewcommand\csname MotionNsShape\endcsname{\ensuremath{3.28}}
\expandafter\providecommand\csname MotionPsr\endcsname{}\expandafter\renewcommand\csname MotionPsr\endcsname{\ensuremath{71.5}}
\expandafter\providecommand\csname MotionPulsars\endcsname{}\expandafter\renewcommand\csname MotionPulsars\endcsname{\ensuremath{0.280}}
\expandafter\providecommand\csname MotionRight\endcsname{}\expandafter\renewcommand\csname MotionRight\endcsname{\ensuremath{1.39}}
\expandafter\providecommand\csname MotionXrb\endcsname{}\expandafter\renewcommand\csname MotionXrb\endcsname{\ensuremath{99.4}}
\expandafter\providecommand\csname NatalBirthDelta\endcsname{}\expandafter\renewcommand\csname NatalBirthDelta\endcsname{\ensuremath{4.8}}
\expandafter\providecommand\csname NatalBirthHigh\endcsname{}\expandafter\renewcommand\csname NatalBirthHigh\endcsname{\ensuremath{5.3}}
\expandafter\providecommand\csname NatalBirthLow\endcsname{}\expandafter\renewcommand\csname NatalBirthLow\endcsname{\ensuremath{3.9}}
\expandafter\providecommand\csname NatalControlDelta\endcsname{}\expandafter\renewcommand\csname NatalControlDelta\endcsname{\ensuremath{5.0}}
\expandafter\providecommand\csname NatalControlHigh\endcsname{}\expandafter\renewcommand\csname NatalControlHigh\endcsname{\ensuremath{5.4}}
\expandafter\providecommand\csname NatalControlLow\endcsname{}\expandafter\renewcommand\csname NatalControlLow\endcsname{\ensuremath{4.3}}
\expandafter\providecommand\csname NatalCounts\endcsname{}\expandafter\renewcommand\csname NatalCounts\endcsname{\ensuremath{3,3,2,0}}
\expandafter\providecommand\csname NatalPreDelta\endcsname{}\expandafter\renewcommand\csname NatalPreDelta\endcsname{\ensuremath{0.6}}
\expandafter\providecommand\csname NatalPreHigh\endcsname{}\expandafter\renewcommand\csname NatalPreHigh\endcsname{\ensuremath{0.9}}
\expandafter\providecommand\csname NatalPreLow\endcsname{}\expandafter\renewcommand\csname NatalPreLow\endcsname{\ensuremath{0.2}}
\expandafter\providecommand\csname ObsCeN\endcsname{}\expandafter\renewcommand\csname ObsCeN\endcsname{\ensuremath{6}}
\expandafter\providecommand\csname ObsEdgeMargin\endcsname{}\expandafter\renewcommand\csname ObsEdgeMargin\endcsname{\ensuremath{0.1}}
\expandafter\providecommand\csname ObsEligibleN\endcsname{}\expandafter\renewcommand\csname ObsEligibleN\endcsname{\ensuremath{14}}
\expandafter\providecommand\csname ObsErrMed\endcsname{}\expandafter\renewcommand\csname ObsErrMed\endcsname{\ensuremath{0.007}}
\expandafter\providecommand\csname ObsGapCeMaxP\endcsname{}\expandafter\renewcommand\csname ObsGapCeMaxP\endcsname{\ensuremath{0.47}}
\expandafter\providecommand\csname ObsGapDetMinP\endcsname{}\expandafter\renewcommand\csname ObsGapDetMinP\endcsname{\ensuremath{2.2}}
\expandafter\providecommand\csname ObsGapLowE\endcsname{}\expandafter\renewcommand\csname ObsGapLowE\endcsname{\ensuremath{0.2}}
\expandafter\providecommand\csname ObsGapNearMinE\endcsname{}\expandafter\renewcommand\csname ObsGapNearMinE\endcsname{\ensuremath{0.45}}
\expandafter\providecommand\csname ObsGapNearN\endcsname{}\expandafter\renewcommand\csname ObsGapNearN\endcsname{\ensuremath{51}}
\expandafter\providecommand\csname ObsHealthy\endcsname{}\expandafter\renewcommand\csname ObsHealthy\endcsname{\ensuremath{7}}
\expandafter\providecommand\csname ObsLambdaEnv\endcsname{}\expandafter\renewcommand\csname ObsLambdaEnv\endcsname{\ensuremath{50}}
\expandafter\providecommand\csname ObsN\endcsname{}\expandafter\renewcommand\csname ObsN\endcsname{\ensuremath{8}}
\expandafter\providecommand\csname ObsSeedMaxZ\endcsname{}\expandafter\renewcommand\csname ObsSeedMaxZ\endcsname{\ensuremath{2.04}}
\expandafter\providecommand\csname ObsSynthN\endcsname{}\expandafter\renewcommand\csname ObsSynthN\endcsname{\ensuremath{1312}}
\expandafter\providecommand\csname ObsTailE\endcsname{}\expandafter\renewcommand\csname ObsTailE\endcsname{\ensuremath{0.14}}
\expandafter\providecommand\csname ObsTailP\endcsname{}\expandafter\renewcommand\csname ObsTailP\endcsname{\ensuremath{1.18}}
\expandafter\providecommand\csname ObsWindowP\endcsname{}\expandafter\renewcommand\csname ObsWindowP\endcsname{\ensuremath{0.15}}
\expandafter\providecommand\csname OcovCoreHoursMed\endcsname{}\expandafter\renewcommand\csname OcovCoreHoursMed\endcsname{\ensuremath{3.3}}
\expandafter\providecommand\csname OcovLibraryHours\endcsname{}\expandafter\renewcommand\csname OcovLibraryHours\endcsname{\ensuremath{0.34}}
\expandafter\providecommand\csname OcovN\endcsname{}\expandafter\renewcommand\csname OcovN\endcsname{\ensuremath{16}}
\expandafter\providecommand\csname OptGridMax\endcsname{}\expandafter\renewcommand\csname OptGridMax\endcsname{\ensuremath{0.6}}
\expandafter\providecommand\csname OptGridN\endcsname{}\expandafter\renewcommand\csname OptGridN\endcsname{\ensuremath{7}}
\expandafter\providecommand\csname PTBroadCPU\endcsname{}\expandafter\renewcommand\csname PTBroadCPU\endcsname{\ensuremath{971.3}}
\expandafter\providecommand\csname PdefAllThetaInNinetyFive\endcsname{}\expandafter\renewcommand\csname PdefAllThetaInNinetyFive\endcsname{\ensuremath{30}}
\expandafter\providecommand\csname PdefAllThetaInSixtyEight\endcsname{}\expandafter\renewcommand\csname PdefAllThetaInSixtyEight\endcsname{\ensuremath{18}}
\expandafter\providecommand\csname PdefExpNinetyFive\endcsname{}\expandafter\renewcommand\csname PdefExpNinetyFive\endcsname{\ensuremath{30.4}}
\expandafter\providecommand\csname PdefExpSixtyEight\endcsname{}\expandafter\renewcommand\csname PdefExpSixtyEight\endcsname{\ensuremath{21.8}}
\expandafter\providecommand\csname PdefN\endcsname{}\expandafter\renewcommand\csname PdefN\endcsname{\ensuremath{32}}
\expandafter\providecommand\csname PeriodConditionalMean\endcsname{}\expandafter\renewcommand\csname PeriodConditionalMean\endcsname{\ensuremath{0.23}}
\expandafter\providecommand\csname PeriodConditionalSd\endcsname{}\expandafter\renewcommand\csname PeriodConditionalSd\endcsname{\ensuremath{0.11}}
\expandafter\providecommand\csname PeriodReferenceExpected\endcsname{}\expandafter\renewcommand\csname PeriodReferenceExpected\endcsname{\ensuremath{1.9}}
\expandafter\providecommand\csname RdSelMid\endcsname{}\expandafter\renewcommand\csname RdSelMid\endcsname{\ensuremath{-0.5}}
\expandafter\providecommand\csname RdSelWidth\endcsname{}\expandafter\renewcommand\csname RdSelWidth\endcsname{\ensuremath{0.2}}
\expandafter\providecommand\csname SbcExpNinetyFive\endcsname{}\expandafter\renewcommand\csname SbcExpNinetyFive\endcsname{\ensuremath{30.4}}
\expandafter\providecommand\csname SbcExpSixtyEight\endcsname{}\expandafter\renewcommand\csname SbcExpSixtyEight\endcsname{\ensuremath{21.8}}
\expandafter\providecommand\csname SbcN\endcsname{}\expandafter\renewcommand\csname SbcN\endcsname{\ensuremath{32}}
\expandafter\providecommand\csname SbcThetaInNinetyFive\endcsname{}\expandafter\renewcommand\csname SbcThetaInNinetyFive\endcsname{\ensuremath{32}}
\expandafter\providecommand\csname SbcThetaInSixtyEight\endcsname{}\expandafter\renewcommand\csname SbcThetaInSixtyEight\endcsname{\ensuremath{24}}
\expandafter\providecommand\csname SelAgeAllMean\endcsname{}\expandafter\renewcommand\csname SelAgeAllMean\endcsname{\ensuremath{0.57}}
\expandafter\providecommand\csname SelAgeAllSd\endcsname{}\expandafter\renewcommand\csname SelAgeAllSd\endcsname{\ensuremath{0.15}}
\expandafter\providecommand\csname SelAgeYoungMean\endcsname{}\expandafter\renewcommand\csname SelAgeYoungMean\endcsname{\ensuremath{0.48}}
\expandafter\providecommand\csname SelAgeYoungSd\endcsname{}\expandafter\renewcommand\csname SelAgeYoungSd\endcsname{\ensuremath{0.23}}
\expandafter\providecommand\csname SelBaseYoungMean\endcsname{}\expandafter\renewcommand\csname SelBaseYoungMean\endcsname{\ensuremath{0.30}}
\expandafter\providecommand\csname SelBaseYoungSd\endcsname{}\expandafter\renewcommand\csname SelBaseYoungSd\endcsname{\ensuremath{0.17}}
\expandafter\providecommand\csname SelDetectFast\endcsname{}\expandafter\renewcommand\csname SelDetectFast\endcsname{\ensuremath{2.0}}
\expandafter\providecommand\csname SelDetectSlow\endcsname{}\expandafter\renewcommand\csname SelDetectSlow\endcsname{\ensuremath{7.7}}
\expandafter\providecommand\csname SelFastAllMean\endcsname{}\expandafter\renewcommand\csname SelFastAllMean\endcsname{\ensuremath{0.55}}
\expandafter\providecommand\csname SelFastAllSd\endcsname{}\expandafter\renewcommand\csname SelFastAllSd\endcsname{\ensuremath{0.19}}
\expandafter\providecommand\csname SelFastYoungMean\endcsname{}\expandafter\renewcommand\csname SelFastYoungMean\endcsname{\ensuremath{0.22}}
\expandafter\providecommand\csname SelFastYoungSd\endcsname{}\expandafter\renewcommand\csname SelFastYoungSd\endcsname{\ensuremath{0.24}}
\expandafter\providecommand\csname SelIncrease\endcsname{}\expandafter\renewcommand\csname SelIncrease\endcsname{\ensuremath{42}}
\expandafter\providecommand\csname SelOlderCond\endcsname{}\expandafter\renewcommand\csname SelOlderCond\endcsname{\ensuremath{+2.88}}
\expandafter\providecommand\csname SelOlderHeight\endcsname{}\expandafter\renewcommand\csname SelOlderHeight\endcsname{\ensuremath{-3.83}}
\expandafter\providecommand\csname SelOlderJoint\endcsname{}\expandafter\renewcommand\csname SelOlderJoint\endcsname{\ensuremath{-0.95}}
\expandafter\providecommand\csname SelSlowAllMean\endcsname{}\expandafter\renewcommand\csname SelSlowAllMean\endcsname{\ensuremath{0.45}}
\expandafter\providecommand\csname SelSlowAllSd\endcsname{}\expandafter\renewcommand\csname SelSlowAllSd\endcsname{\ensuremath{0.16}}
\expandafter\providecommand\csname SelSlowYoungMean\endcsname{}\expandafter\renewcommand\csname SelSlowYoungMean\endcsname{\ensuremath{0.36}}
\expandafter\providecommand\csname SelSlowYoungSd\endcsname{}\expandafter\renewcommand\csname SelSlowYoungSd\endcsname{\ensuremath{0.23}}
\expandafter\providecommand\csname SelYoungN\endcsname{}\expandafter\renewcommand\csname SelYoungN\endcsname{\ensuremath{29}}
\expandafter\providecommand\csname SmallWeightedDiff\endcsname{}\expandafter\renewcommand\csname SmallWeightedDiff\endcsname{\ensuremath{-0.0035\pm0.0089}}
\expandafter\providecommand\csname TfNu\endcsname{}\expandafter\renewcommand\csname TfNu\endcsname{\ensuremath{5}}
\expandafter\providecommand\csname XrbCygHighHi\endcsname{}\expandafter\renewcommand\csname XrbCygHighHi\endcsname{\ensuremath{83}}
\expandafter\providecommand\csname XrbCygHighLo\endcsname{}\expandafter\renewcommand\csname XrbCygHighLo\endcsname{\ensuremath{8}}
\expandafter\providecommand\csname XrbCygHighMed\endcsname{}\expandafter\renewcommand\csname XrbCygHighMed\endcsname{\ensuremath{34}}
\expandafter\providecommand\csname XrbCygLowHi\endcsname{}\expandafter\renewcommand\csname XrbCygLowHi\endcsname{\ensuremath{76}}
\expandafter\providecommand\csname XrbCygLowLo\endcsname{}\expandafter\renewcommand\csname XrbCygLowLo\endcsname{\ensuremath{8}}
\expandafter\providecommand\csname XrbCygLowMed\endcsname{}\expandafter\renewcommand\csname XrbCygLowMed\endcsname{\ensuremath{30}}
\expandafter\providecommand\csname XrbGXHighHi\endcsname{}\expandafter\renewcommand\csname XrbGXHighHi\endcsname{\ensuremath{664}}
\expandafter\providecommand\csname XrbGXHighLo\endcsname{}\expandafter\renewcommand\csname XrbGXHighLo\endcsname{\ensuremath{275}}
\expandafter\providecommand\csname XrbGXHighMed\endcsname{}\expandafter\renewcommand\csname XrbGXHighMed\endcsname{\ensuremath{503}}
\expandafter\providecommand\csname XrbGXLowHi\endcsname{}\expandafter\renewcommand\csname XrbGXLowHi\endcsname{\ensuremath{226}}
\expandafter\providecommand\csname XrbGXLowLo\endcsname{}\expandafter\renewcommand\csname XrbGXLowLo\endcsname{\ensuremath{58}}
\expandafter\providecommand\csname XrbGXLowMed\endcsname{}\expandafter\renewcommand\csname XrbGXLowMed\endcsname{\ensuremath{116}}
\expandafter\providecommand\csname XrbTailHigh\endcsname{}\expandafter\renewcommand\csname XrbTailHigh\endcsname{\ensuremath{0.945}}
\expandafter\providecommand\csname XrbTailLow\endcsname{}\expandafter\renewcommand\csname XrbTailLow\endcsname{\ensuremath{0.012}}
\expandafter\providecommand\csname XrbVelaHighHi\endcsname{}\expandafter\renewcommand\csname XrbVelaHighHi\endcsname{\ensuremath{462}}
\expandafter\providecommand\csname XrbVelaHighLo\endcsname{}\expandafter\renewcommand\csname XrbVelaHighLo\endcsname{\ensuremath{55}}
\expandafter\providecommand\csname XrbVelaHighMed\endcsname{}\expandafter\renewcommand\csname XrbVelaHighMed\endcsname{\ensuremath{252}}
\expandafter\providecommand\csname XrbVelaLowHi\endcsname{}\expandafter\renewcommand\csname XrbVelaLowHi\endcsname{\ensuremath{189}}
\expandafter\providecommand\csname XrbVelaLowLo\endcsname{}\expandafter\renewcommand\csname XrbVelaLowLo\endcsname{\ensuremath{27}}
\expandafter\providecommand\csname XrbVelaLowMed\endcsname{}\expandafter\renewcommand\csname XrbVelaLowMed\endcsname{\ensuremath{81}}
\expandafter\providecommand\csname YieldProxyMaxDiff\endcsname{}\expandafter\renewcommand\csname YieldProxyMaxDiff\endcsname{\ensuremath{0.0015}}
\expandafter\providecommand\csname YieldProxyN\endcsname{}\expandafter\renewcommand\csname YieldProxyN\endcsname{\ensuremath{9}}
\expandafter\providecommand\csname ZFigClassMean\endcsname{}\expandafter\renewcommand\csname ZFigClassMean\endcsname{\ensuremath{0.281}}
\expandafter\providecommand\csname ZFigLowMean\endcsname{}\expandafter\renewcommand\csname ZFigLowMean\endcsname{\ensuremath{0.336}}
\expandafter\providecommand\csname ZFigRangeMean\endcsname{}\expandafter\renewcommand\csname ZFigRangeMean\endcsname{\ensuremath{0.325}}

\providecommand{\apj}{ApJ}\providecommand{\apjl}{ApJL}\providecommand{\apjs}{ApJS}
\providecommand{\mnras}{MNRAS}\providecommand{\aap}{A\&A}
\providecommand{\prd}{Phys.~Rev.~D}\providecommand{\prx}{Phys.~Rev.~X}\providecommand{\nat}{Nature}
\providecommand{\nar}{New Astron.~Rev.}

\begin{document}
\title{Backward evolution: a method to infer natal kicks from isolated pulsars, double neutron stars and X-ray binaries}
\author{R.~O'Shaughnessy}
\affiliation{Center for Computational Relativity and Gravitation, Rochester Institute of Technology, Rochester, NY 14623, USA}
\date{2026-12-26}

\begin{abstract}
Inferring natal kicks from the outcomes of binary stars that form one (or more) neutron stars requires knowing both the properties of
the remnant system (single or binary); the branching ratio for forming that outcome; and the probability such an outcome
could be observed.
The evolutionary trajectory connecting  initial properties and final observations can be assigned a
likelihood, assessing compatibility with prior assumptions and data.  In population synthesis calculations, these
trajectories are evolved forward in time, principally to make large synthetic observational catalogs. 
For some outcomes, such as tightly constrained binary pulsars, few progenitors produce outcomes in the narrow range
that real observations permit. 
Working backwards from the final state and performing direct numerical quadrature for natal kicks  provides a
computationally more tractable alternative.  In this configuration, we can incorporate many different natal kick models,
distributions of natal initial conditions,  selection biases, and even different choices for binary evolution
assumptions.
In this work, we illustrate our method with synthetic binaries, benchmarking against existing tools to
infer the second SN kick in an individual system.   We then constrain the kick scale with the
proper motions of young isolated pulsars. Uncertainties in pulsar ages
and survey selection can shift the inferred kick scale by more
than its statistical uncertainty.
With our fiducial (naive)  selection model, adding the orbits
and masses of seven Galactic double neutron stars shifts the estimate
slightly upward with little change in its uncertainty.
Omitting the normalization for the fraction of binaries that survive
and are detected reverses this trend.
As a proof of concept, we repeat the joint fit for several
common-envelope efficiencies and recover nearly the same kick
scale in each case.
We also reanalyze the systemic speeds of the X-ray binaries and
binary pulsars studied by Dashwood Brown et al. Despite uncertain selection biases in this
sample, we recover mean kick speeds for neutron stars and black
holes consistent with those they report.
\end{abstract}
\maketitle

\section{Introduction}\label{sec:intro}
The outcome of  core-collapse
supernovae~\cite{1934PNAS...20..259B,1968Sci...162.1481S,1969Natur.221..453C,1968Natur.220..340L},
neutron stars (NSs)
receive substantial natal 
kicks~\cite{1997ApJ...483..399V,2025arXiv250901430D,2013A&A...552A.126W,Janka2017} with magnitudes of
$\sim100$--$1000\,\mathrm{km\,s^{-1}}$~\cite{2024ApJ...963...63B,2005ApJ...630L..61C}.
The dependence of these kicks on progenitor structure and ejected mass~\cite{2004ApJ...612.1044P,Bray2016Kicks,Bray2018}
affects which binaries survive core collapse and hence the rate at which
compact binaries form and merge~\cite{2017ApJ...846..170T,2018MNRAS.481.4009V,2020MNRAS.499.3214M,Broekgaarden2022Rates,2020ApJ...901L..37G,2021MNRAS.500.1380M}.
The motions of isolated pulsars and the orbits and systemic velocities
of neutron stars in binaries offer complementary means of constraining
the kick distribution~\cite{2004ApJ...616..414W,2023MNRAS.521.2504O,Valli2025Polar,Disberg2026BinaryKicks}.

There is substantial disagreement about the distribution of neutron-star
speeds at birth. Proper motions of young isolated pulsars imply typical
speeds of several hundred $\mathrm{km\,s^{-1}}$~\cite{1994Natur.369..127L,2019ApJ...875..100D}, but analyses differ
on whether a single component suffices~\cite{HobbsKicks,2025ApJ...989L...8D,Hansen1997,2006ApJ...643..332F}
or a second component at low speeds is favored~\cite{2017A&A...608A..57V,2020MNRAS.494.3663I,Cordes1998,ArKicks}.
Reconstructions of Galactic double neutron stars~\cite{Piran2005,psr-kicks-WongWillemsKalogera2010} often favor small
kicks in the second supernova~\cite{2016MNRAS.456.4089B,2017ApJ...846..170T}.
If we overestimate how often these explosions impart small kicks,
we can also overestimate how many binaries survive to
merge~\cite{2018MNRAS.481.4009V,2017arXiv170807885C,2024ApJ...963...80D}.

Even if all neutron stars draw their kicks from the same distribution,
those retained in binaries preferentially receive small
kicks~\cite{1996ApJ...471..352K,2021ApJ...920L..37W,1983ApJ...267..322H,1995MNRAS.274..461B}.
A kick sufficient to disrupt a wide binary may have little effect on
a close binary with a much larger orbital speed. When a binary disrupts,
the speed of the newly isolated pulsar depends on its orbital motion
as well as its kick~\cite{1998A&A...330.1047T,2023MNRAS.519.5893K}.
For double neutron stars this selection acts twice. The first kick
also changes the orbit in which mass transfer and common-envelope
evolution can occur before the second explosion~\cite{2017ApJ...846..170T,2018MNRAS.481.4009V,2003ApJ...592..475I,2015ApJ...801...32A}.

Several studies have used isolated pulsars and binaries together to
constrain natal kicks~\cite{Igoshev2021Combined,Richards2023Multiple,Shariat2026Concordance,Fryer1998}.
The effect of binary survival on the isolated pulsar sample~\cite{2021ApJ...920L..37W,2023MNRAS.519.5893K} has
received less attention. For example, a recent joint analysis models
the survival of wide binaries and Be X-ray binaries, but constrains
the high-kick component with a fit to isolated pulsar speeds that
does not account for neutron stars retained in
binaries~\cite{2025ApJ...989L...8D,Shariat2026Concordance}.
In \PaperI{}~\cite{AdSnPopsynP1InPrep} we showed with synthetic populations
how neglecting survival can bias the inferred kicks. Here we use the
same kick model to predict the proper motions of isolated pulsars,
including those released by disruption, and the orbits and masses of
surviving double neutron stars. At fixed sample size, each binary
contributes $K_i/\epsilon_Y$ to the likelihood, where $K_i$ is the
density of its data per progenitor and $\epsilon_Y$ is the fraction
of progenitors satisfying the modeled selection~\cite{LIGO-P1600187-Farr-SelectionBiasaAndMonteCarlo,VitaleGerosaFarrTaylor2022}.

In forward population synthesis we evolve a population of binaries
from birth and count how often each outcome occurs. Early calculations
used the results of previous simulations to exclude regions of initial
parameter space unlikely to produce the binaries of
interest~\cite{PSutility,PSutil2}. Adaptive importance sampling
uses the same information to draw likely progenitors more frequently
and weights each trial to account for the change in sampling
probability~\cite{2019MNRAS.490.5228B}.
Breivik et al.~\cite{2020ApJ...898...71B} use \cosmic{} to evolve
additional binaries until successive estimates of the distributions
of binary properties agree to a specified tolerance.
The results of earlier calculations can also guide where to compute
additional stellar models or which assumptions about binary evolution
to explore next~\cite{Rocha_2022,popsyn-gwastro-STInterpFinal-Vera2023}.
Fits to simulated formation rates~\cite{PSutility,PSconstraints,PSutil2,OShaughnessy2008Constraints}
and more general models that interpolate between simulations
(emulators) allow us to predict rates and distributions for other
choices of binary-evolution parameters~\cite{2018MNRAS.481.4685T,2019PhRvD.100h3015W,Lin_2021,2023MNRAS.521.2201R,2025ApJ...988..189C,Schuetz2025RESOLVE,Ray2025BNSurrogate}.
Such calculations predict the distribution of double neutron stars
in orbital period and eccentricity~\cite{2018MNRAS.481.4009V,2026ApJ...997...52C,Disberg2026BinaryKicks}.
A forward simulation can accurately predict the abundance of
double neutron stars yet contain no binary that matches the
measured orbit and masses of a particular system within their
uncertainties. This difficulty is especially acute for binary pulsars.
Timing can determine the period, eccentricity and both neutron-star
masses to precisions far exceeding the resolution of a simulated catalog
(Table~\ref{tab:pulsars}). Smoothing the simulated distribution of periods
and eccentricities~\cite{2018MNRAS.481.4009V,Valli2025Polar} can then
average over a range of orbits much wider than the measurement errors.

Less often, population synthesis calculations start with an observed
binary and seek to reconstruct its history. Tauris et al.~\cite{2017ApJ...846..170T}
used the observed properties of double neutron stars to constrain the
mass of the helium star and the kick imparted in the second supernova.
The second explosion has also been reconstructed for individual
Galactic double neutron stars and for the progenitor of GW170817~\cite{psr-kicks-WongWillemsKalogera2010,Abbott_2017}.
Andrews et al.~\cite{2018ApJS..237....1A} developed
\texttt{dart\_board} to sample initial binary parameters and kick vectors
by Markov chain Monte Carlo, with applications to high-mass X-ray
binaries, double neutron stars and binary black
holes~\cite{2018ApJS..237....1A,2019MNRAS.486.3213A,2021ApJ...914L..32A}.
Wong et al.~\cite{2023ApJ...950..181W} used backward population synthesis to infer
both the initial conditions for GW150914 and the parameters
governing the evolution of its progenitor binary.
Related studies have inferred the progenitors of merging
black holes, post-common-envelope binaries and X-ray
binaries~\cite{Mastrogiovanni_2022,Torres_2025,Steinle_2026,DashwoodBrownI,DashwoodBrownKicks}.
The orbits and systemic velocities of detached black hole binaries
also constrain the mass lost and kick imparted at
collapse~\cite{Willcox_2025}.
In \texttt{dart\_board} the observations guide the choice of initial
conditions and kicks. The code evolves each trial binary from birth and
compares its final properties with the data. Thus
\texttt{dart\_board} solves the inverse problem by a forward shooting
method.

We can instead use the measured orbit to solve directly for the
second kick. For a given pre-supernova binary, specifying the phase
of the explosion on the final orbit and the tilt between the two
orbital planes fixes the relative velocity just after the explosion.
Subtracting the relative velocity just before the explosion gives the
kick. Earlier calculations transformed kick distributions into
distributions of post-supernova orbital elements~\cite{1996ApJ...471..352K,2019MNRAS.486.3213A}.
Integrating over the allowed histories, weighted by their
probability of occurrence and the likelihood of the data, gives $K_i$.
At fixed population parameters, $K_i$ normalizes the posterior over
histories for binary $i$. In a population analysis the dependence of
this normalization on the kick model, relative to $\epsilon_Y$, is
precisely the quantity of interest.

In this paper we evaluate $K_i$ by quadrature even for the narrow
range of orbits allowed by pulsar timing. We integrate over
histories that lead to the measured orbit through both supernovae.
For each model of binary evolution we can reuse the same histories
at many kick scales. This makes it practical to repeat the fit
with different progenitor populations and common-envelope efficiencies.
We reanalyze the proper motions of young isolated pulsars
studied by Disberg and Mandel~\cite{2025ApJ...989L...8D}.
Like these authors, we use the present velocities of young
pulsars as estimates of their birth velocities in our reference
calculation. Even a pulsar moving at constant velocity can leave
the region surveyed for radio pulsars. We therefore compare the
same proper motions with a second prediction that accounts for
the time available to reach the observed Galactic latitude.
The change in the inferred kick scale exceeds the shift we find
on adding the measured orbits and masses of double neutron stars.

Radio surveys select among the double neutron stars that survive
both explosions~\cite{Chattopadhyay2020DNS}. Sgalletta et
al.~\cite{Sgalletta_2023} compared the orbital and spin properties
of Galactic binaries with those of a simulated radio-selected
population. Here we use the two component masses and the orbit
of each binary at timing precision. In this proof-of-concept
calculation we adopt simplified assumptions about binary evolution.
We vary the common-envelope efficiency between the two explosions
to ask how the predicted abundance of tight binaries affects the
inferred kick scale.

We also reanalyze the systemic speeds of the X-ray binaries and binary pulsars studied by
Dashwood Brown et al.~\cite{DashwoodBrownKicks}.  Keeping in mind unknown (and unaccounted-for)
selection biases consistent with their approach, we recover similar mean kick speeds for neutron
stars and black holes.

We describe our method in Sec.~\ref{sec:method} and illustrate it
with synthetic binaries in Sec.~\ref{sec:validation}.
In Sec.~\ref{sec:isolated} we infer the kick scale from the proper
motions of young isolated pulsars. In Sec.~\ref{sec:pulsars} we
ask how the measured masses and orbits of Galactic double neutron
stars change this inference. In Sec.~\ref{sec:xrb} we analyze the
space motions of X-ray binaries and binary pulsars and fit a common
kick scale to the neutron stars in all three samples. We discuss
our results in Sec.~\ref{sec:disc} and conclude in
Sec.~\ref{sec:conclude}. The prefix S denotes Supplemental Material.

\section{Method}\label{sec:method}
We work backwards from the measured orbit and masses of a double
neutron star to find the kicks and progenitors that could have
produced it. Many such histories lead to the same binary. We
sum over them, weighting each by how often it occurs in the
population and how well it accounts for the measurements.

\subsection{Binary histories consistent with the observations}\label{sec:clamp}
We describe a binary just before the first and second supernovae
(SN1 and SN2) by $x_0$ and $x_1$, respectively. For a binary
that survives both explosions we predict the orbital period,
eccentricity and component masses at observation,
$y=(\log_{10}(P/{\rm d}),e,m_1,m_2)$. As in \PaperI{}, we
denote the parameters of the natal kicks by $\Lambda$ and those
of binary evolution by $\phi$, with $\psi=(\Lambda,\phi)$.

The progenitor distribution $\pi(x_0)$ describes the binaries
just before SN1. For the timing fits we group these progenitors
according to whether they have already passed through a common
envelope (class C) or have not (class W). After SN1 we distinguish
the formation channels $k$ by the sequence of interactions
between the two explosions. For example, a binary in W can
still enter a common envelope after SN1.

To follow an individual history we specify the progenitor $x_0$,
the two kick vectors $\mathbf w_j$ and the type of each
explosion $b_j$. We denote these quantities collectively by $z$.
Within each channel the evolution is a piecewise smooth function of $z$.
We distinguish core collapse from electron capture, except in
the BSE prescription, which uses a single branch. Within each
branch the model gives a unique remnant mass for a given star
before we add scatter. Each history in channel $k$ contributes
to the population with weight
\begin{align}
 \omega_k(z;\psi)={}&\pi(x_0)\prod_{j=1,2}\Big[P(b_j\mid x_{j-1})(1-p_{{\rm BH},j})\nonumber\\
 &\times p(\mathbf w_j\mid b_j,x_{j-1};\Lambda)\Big]G_k(z;\phi),
 \label{eq:pathweight}
\end{align}
where $p_{{\rm BH},j}$ is the probability that collapse $j$
forms a black hole. The factor $G_k$ accounts for the probabilities
that the binary follows channel $k$, that the second star collapses
and that the stars avoid a merger before SN2.

For binary $i$ we compare the measured orbit and masses $d_i$
with the predictions $y=Y_k(z;\psi)$ of each history. Assuming
independent Gaussian errors $\sigma_i$, we weight each history
by the likelihood of the measurements and sum over channels.
The integral over $z$ includes the sum over the possible types
of explosion. The resulting density is
\begin{equation}
 K_i(\psi)=\sum_k\int\omega_k(z;\psi)\,N\!\left(d_i;Y_k(z;\psi),\sigma_i\right)dz .
 \label{eq:forwardK}
\end{equation}
For a precisely timed binary, very few histories drawn from the
progenitor population reproduce the measured orbit. We therefore
use some of the observables, $y_c$, as integration variables.
For example, we can specify the eccentricity and solve for
the kicks consistent with it. We denote the remaining independent
variables by $u$. Within each channel we choose $(u,y_c)$ so that
each choice specifies a unique history $z=Z_k(u,y_c;\psi)$ and
we count every history exactly once. We then predict the remaining
observables $y_f=F_k(u,y_c;\psi)$. The Jacobian of this change
of variables gives the density of histories in $(u,y_c)$,
\begin{equation}
 f_k(u,y_c;\psi)=\omega_k\!\left(Z_k(u,y_c;\psi);\psi\right)
 \left|\det\frac{\partial Z_k}{\partial(u,y_c)}\right| ,
 \label{eq:chartdensity}
\end{equation}
and Eq.~\eqref{eq:forwardK} becomes
\begin{align}
 K_i(\psi)={}&\sum_k\!\int\! dy_c\,N(d_{i,c};y_c,\sigma_{i,c})\nonumber\\
 &\times\!\int\! du\,f_k(u,y_c;\psi)\,N\!\left(d_{i,f};F_k,\sigma_{i,f}\right).
 \label{eq:clampedK}
\end{align}
As the measurement errors $\sigma_{i,c}$ decrease, the first
Gaussian confines $y_c$ to an increasingly narrow range around
the measured values $d_{i,c}$.

To predict how often a progenitor produces a bound double
neutron star, we integrate the same density over all histories
that leave such a binary. Denoting the allowed orbits and masses
of these binaries by $Y$, we obtain the fraction
\begin{equation}
 \epsilon_Y(\psi)=\sum_k\int_{y\in Y}dy_c\int f_k(u,y_c;\psi)\,du .
 \label{eq:yield}
\end{equation}
As in \PaperI{}~\cite{AdSnPopsynP1InPrep}, we condition the
Poisson likelihood for the population on the observed number
$N$ of binaries~\cite{loredo2019multilevelhierarchicalbayesianmodeling,LIGO-P1600187-Farr-SelectionBiasaAndMonteCarlo,VitaleGerosaFarrTaylor2022}.
Only a fraction $\epsilon_Y$ of progenitors form a bound double
neutron star. The probability density for the measurements of
one such binary is therefore $K_i/\epsilon_Y$. For $N$ independent
binaries the log likelihood is
\begin{equation}
 \ln\mathcal L(\psi)=\sum_{i=1}^N\ln K_i(\psi)-N\ln\epsilon_Y(\psi).
 \label{eq:lnL}
\end{equation}
Thus a system favors a larger kick scale if its $K_i$ increases relative to
$\epsilon_Y$, even if both decrease. For visible pulsars we weight both
integrals by the probability of observation (Appendix~\ref{app:observed}).

\subsubsection{Progenitor priors}
For the same stellar masses, a given kick is a larger fraction
of the orbital speed in a wide binary than in a close one.
We expect mass transfer and common-envelope evolution before
the first supernova to correlate the exploding star's
carbon--oxygen core mass $M_{{\rm CO},1}$, the companion mass
$M_2$ and the orbital separation $a_1$. We therefore need their
joint distribution to infer kicks from the binaries that remain
bound.

For the timing fits we use the distribution of masses and
separations just before SN1 fitted in \PaperI{} to binaries
evolved with \cosmic{}~\cite{2020ApJ...898...71B}. We retain
the metallicity of those calculations, $Z=0.002$, between the
two explosions so that we follow the same low-metallicity
population throughout. The birth metallicities of the observed
binaries are unknown. For comparison, Breivik et al.~\cite{2020ApJ...898...71B}
adopted $Z=0.003$ for the Galactic thick disk and $Z=0.020$ for
the thin disk and bulge.

At SN1 we consider stripped stars with main-sequence companions
in circular orbits (owing to tidal circularization of these
typically close orbits). We fit the two groups C and W separately.
For each group we allow the range of core masses to vary with
companion mass and the range of separations to vary with both
masses. Within these limits we assume a uniform density
in $(M_{{\rm CO},1},M_2,\ln a_1)$, with a separate contribution
at the minimum core mass (Supplemental Material, Sec.~S13). The relative
weights of the two groups follow the numbers of \cosmic{}
binaries within these limits for each group, including systems that never reach SN2.
We keep these weights fixed when varying the efficiency of
common-envelope evolution between SN1 and SN2.

We can instead assign a prior to the masses, orbital period and
eccentricity at the zero-age main sequence and evolve each binary
to SN1.
The birth distribution and the evolution before SN1 then determine
both the fraction of binaries that reach SN1 and the distribution
of their stellar and orbital properties. This calculation replaces
the prior on $x_0$ in both $K_i$ and $\epsilon_Y$. The common
factor giving the fraction that reach SN1 cancels from
Eq.~\eqref{eq:lnL} at fixed catalog size. The distribution of
states at SN1 still affects the likelihood.
Figure~S1 illustrates how the initial primary
mass distribution changes the relative abundance of the two
progenitor groups (Supplemental Material, Sec.~S12).
We repeat the joint fit to isolated pulsars and double neutron
stars with several birth distributions.
At $Z=0.002$ the models evolved from birth give a higher mean
log kick scale than our default model. They also differ from it
in their treatment of binary evolution. Among the birth
distributions we tested, the differences in the estimated mean
are small, comparable to the scatter between repeated integrations (Supplemental Material,
Sec.~S12\,D).

The number of mergers per unit stellar mass formed often depends
less strongly on metallicity for double neutron stars than for
binary black holes~\cite{2012ApJ...759...52D,OShaughnessy2017Hosts,vanSon2025Winds}.
The relative abundance of different orbits can still depend on
metallicity~\cite{Chattaraj2026Metallicity}. We therefore repeat
the joint fit using counts of binaries grouped by period and
eccentricity, integrating over both masses. For binaries evolved
from birth, changing from $Z=0.002$ to a distribution uniform in
$\ln Z$ over $0.008\le Z\le0.020$ shifts the mean log kick scale
from $\result{ZFigLowMean}$ to $\result{ZFigRangeMean}$
(Supplemental Material, Sec.~S12\,F). This comparison
does not test the metallicity dependence of the full timing fit.

\subsection{Proper motions and systemic recoil}\label{sec:motion}

In our reference model the proper motion of a young isolated pulsar constrains the transverse component of its birth velocity. For a pulsar released
when a binary disrupts, this velocity includes the effect of its
orbital motion. We project the velocity at infinity onto the sky
and account for Galactic rotation and the Sun's motion at each
trial distance. We compare both components of the predicted proper
motion with the observations using Gaussian errors and integrate
over distance using the parallax likelihood, the dispersion-measure
distance and a spatial prior. We integrate over the unmeasured radial velocity.

Two kicks can leave a binary with the same period and eccentricity
but different center-of-mass velocities. Reversing the post-explosion
relative velocity leaves both orbital elements unchanged.
The exploding star of mass $M$ leaves a remnant of mass $m$.
Its velocity relative to the companion of mass $d$ changes from
$\mathbf v$ to $\mathbf v'$. If the companion receives no impulse,
the natal kick $\mathbf w$ and the change in center-of-mass
velocity $\Delta\mathbf V$ are
\begin{align}
 \mathbf w &= \mathbf v'-\mathbf v,\nonumber\\
 \Delta\mathbf V &= \frac{m}{m+d}\mathbf w
 -\frac{d(M-m)}{(M+d)(m+d)}\mathbf v .
 \label{eq:xrbrecoil}
\end{align}
A massive companion reduces the contribution of the neutron star's
kick to the systemic velocity by the factor $m/(m+d)$. Even a small
uncertainty in the progenitor velocity can then translate into a
large uncertainty in the kick.

We omit the proper motions of double neutron stars from the
timing fit. The time since the second supernova is poorly known
and can be long enough for Galactic acceleration to change the
systemic velocity appreciably.

For the three high-mass X-ray binaries of Sec.~\ref{sec:xrb},
the parallax, proper motion and systemic radial velocity constrain
the height above the Galactic plane and the peculiar velocity,
$D_i$. We retain the covariance of the parallax and the two
proper-motion components. We propagate the center of mass in the
local Galactic potential over the uncertain time since collapse,
holding the internal orbit and its tilt fixed after the explosion.

We infer the Maxwellian kick dispersion $\sigma$ from $D_i$
at fixed binary measurements $B_i$. Weighting each history $h$
by the likelihood of its measured masses and orbit gives the
density $W_i(h;\sigma)$. All systems share the same solar peculiar
velocity $\mathbf u$. Integrating over this velocity gives the
conditional likelihood
\begin{equation}
 {\cal L}_{\rm X}(\sigma)=\int d^3u\,p(\mathbf u)
 \prod_i\frac{\int dh\, W_i(h;\sigma)\,p(D_i|h,\mathbf u)}
                {\int dh\, W_i(h;\sigma)} .
 \label{eq:xrbconditional}
\end{equation}
By conditioning on the measured masses and orbit $B_i$, we
need not predict the relative numbers of X-ray binaries with
different masses and orbits. We do assume that among binaries
with the same $B_i$, discovery and follow-up favor no particular
height above the Galactic plane or peculiar velocity. For
example, an X-ray survey concentrated on the plane could miss
binaries that travel far from it before they begin to accrete,
leading us to underestimate the kicks. We lack a model for
this selection in the X-ray sample. The radio survey simulations
below (Fig.~\ref{fig:distancebias}) test for bias in the kicks
we infer from young isolated pulsars.

\subsection{Selection of isolated and binary pulsars}\label{sec:radioselection}

Selection can bias the kicks we infer even if we measure each
pulsar's motion or orbit precisely~\cite{AdSnPopsynP1InPrep,Drummond2026RadioSelection}.
A survey must first discover the pulsar. To use its proper
motion we also need astrometry over a long enough interval
to measure its displacement. To use a double neutron star in
our timing fit we need an orbit and timing constraints on
both masses. These requirements favor different systems.
A short orbital period, for example, can make a pulsar harder
to discover in an acceleration search but make relativistic
effects easier to measure once timing begins~\cite{Drummond2026RadioSelection}.

In \PaperI{}~\cite{AdSnPopsynP1InPrep} we modeled radio discovery
in five surveys and applied the model to synthetic Galactic
pulsars. The model accounts for sky coverage, propagation
through the interstellar medium, pulse broadening and survey
sensitivity. Here we use it to test how radio discovery and
a specified choice of astrometric targets affect kick recovery
in simulated catalogs (Fig.~\ref{fig:distancebias}). Discovery
alone cannot tell us which pulsars observers followed, how
precisely they measured their motions or which timing campaigns
yielded both masses. Studies of pulsar velocities have therefore used a
variety of approximations~\cite{2020MNRAS.494.3663I,2025ApJ...989L...8D}.

A pulsar moving perpendicular to the Galactic plane at
$100\,{\rm km\,s}^{-1}$ travels about 1 kpc in 10 Myr.
For births in a thin disk and isotropic directions, the fraction
of stars of speed $v$ within height $Z$ of the plane after a time
$t$ in free flight is $\min(1,Z/vt)$. Among older pulsars near
the plane, those with large speeds preferentially move along it.
Surveys concentrated toward the plane can therefore select both
speed and direction. Spin evolution also affects the time for
which a pulsar is visible~\cite{2006ApJ...643..332F}.

\subsubsection{Assumptions in previous work}

Disberg and Mandel~\cite{2025ApJ...989L...8D} require a measured
proper motion and a dispersion-measure distance within 10 kpc.
For older pulsars they account for the probability of reaching
the solar neighborhood. For young pulsars they infer kicks from
present peculiar velocities and assume a detection probability
independent of kick speed (their Eq.~6). They do not calculate
the probability of passing either cut. We predict the distribution
of proper motions for pulsars with a given dispersion-measure distance
estimate. A cut on that same estimate cancels from the likelihood.
If a later catalog revises the estimate, the cut need no longer cancel.
A preference for large proper motions can still bias the fit.
We test its effect in Appendix~\ref{app:kinage}.

Igoshev~\cite{2020MNRAS.494.3663I} fits parallaxes and proper
motions jointly, requiring a parallax exceeding three times
its uncertainty. He tests for bias by simulating radio surveys
and subsampling the detections using the observed parallax
distribution. His likelihood omits these selection steps.
We retain less precise parallaxes and predict the proper motion
at each measured parallax and uncertainty. We therefore need
no model for the distribution of measured parallaxes in the sample.

For PSR$\pi$, Deller et al.~\cite{2019ApJ...875..100D} describe
how gated flux density and nearby calibrators influenced target
choice. They defer correcting the velocity distribution for
survey selection. In simulated catalogs we include discovery
and a flux cut together in the distance integral. We lack the
records to repeat the calibrator selection for all targets.

Drummond et al.~\cite{Drummond2026RadioSelection} include radio
discovery and mass measurement in their population likelihood.
They simulate acceleration searches and timing campaigns,
requiring a fractional uncertainty below 15\% in the pulsar
mass. Correcting for selection favors longer orbital and spin
periods but changes the inferred mass distributions little.
Our kick fit requires both masses. We lack a comparable model
for measuring both, so we test how strongly the inferred kicks
depend on the abundance of short orbits (Sec.~\ref{sec:joint}).

\subsubsection{Proper motions of isolated and binary pulsars}

For both isolated and binary pulsars, a nearby source has a
larger proper motion at the same transverse speed. Preferential
follow-up of nearby sources can therefore change the distribution
of measured motions. For the binary pulsars of Sec.~\ref{sec:xrb}
we use systemic speeds, which also require radial velocities.
For this comparison we make the same assumption about selection
as for the X-ray binaries in Eq.~\eqref{eq:xrbconditional}.
For the double neutron stars of Sec.~\ref{sec:pulsars} we use
the orbits and masses alone.

In our baseline model for young isolated pulsars, we take
the present peculiar velocity to be the birth velocity and
adopt the standard leading-order approximation that position
and velocity are independent~\cite{2017A&A...608A..57V,2020MNRAS.494.3663I}.
(This approximation is most reliable for the youngest pulsars.
As pulsars age, their heights above the Galactic plane depend
increasingly on their vertical velocities. We test the effect
on the inferred kicks in Sec.~\ref{sec:agefit}.)
For pulsar $i$, we denote the measured sky direction, spin period
and its derivative, parallax, dispersion-measure distance and
measurement uncertainties by $x_i$. In this model, pulsars with
the same $x_i$ have the same chance of entering the sample
regardless of proper motion.

Two parameters describe the kick population in this fit.
We multiply kick speeds by $\exp\theta_k$ and the odds of an
electron-capture supernova by $\exp\lambda$
(Sec.~\ref{sec:isolated}). For $\Lambda=(\theta_k,\lambda)$, the density
of the measured proper motion $\boldsymbol\mu_i$ among selected
pulsars at fixed $x_i$ is
\begin{equation}
 {\cal L}_i =
 \frac{q_i(\boldsymbol\mu_i,x_i\mid\Lambda)}
 {\int q_i(\boldsymbol\mu,x_i\mid\Lambda)\,d^2\boldsymbol\mu},
 \label{eq:pmcondition}
\end{equation}
where $q_i$ includes the probability of entering the sample.
A factor depending only on $x_i$ cancels. A flux threshold can
still change the relative weights of trial distances at fixed
parallax. A cut on measured motion restricts the integral in
Eq.~\eqref{eq:pmcondition} even when every observed pulsar passes.

We consider two alternatives to the reference calculation.
First, we draw a birth height and follow the vertical motion
for an age inferred from the spin. The probability of reaching
the observed height enters the numerator and denominator of
Eq.~\eqref{eq:pmcondition}. We compare a constant dipole field
with a decaying field (Sec.~\ref{sec:agefit}).

Second, in simulated surveys we choose bright targets for
astrometry. For a more distant pulsar to pass the same flux
cut, it must be more luminous. At fixed proper motion it also
has a higher transverse speed. We therefore weight each
trial distance by the joint probability of discovery and
targeting (Eq.~\eqref{eq:distancevisibility}). We lack the
targeting records needed to apply this weight to the observed
sample.

\subsubsection{Orbits of double neutron stars}\label{sec:periodselection}

A given kick is a larger fraction of the orbital speed in
a wide binary than in a tight one. It can therefore disrupt
the wide binary more easily. An abundance of short orbits
among the survivors can favor large kicks. Timing can favor
short orbits for a different reason. At fixed masses and
nonzero eccentricity, periastron advances faster in a tighter
orbit, making it easier to constrain the total mass. Separating
the two masses requires further information~\cite{Drummond2026RadioSelection}.

For each kick model we follow the surviving binaries through
orbital decay and average over the age of the visible pulsar.
We do not use the recycled pulsar's spin to date the second
explosion. At fixed age we weight each binary by its current
orbital period alone (Appendix~\ref{app:observed}), both in
$K_i$ and in $\epsilon_Y$.

In Sec.~\ref{sec:joint} we ask whether the measured orbits
and masses still favor larger kicks once we fix the numbers
of short and wide binaries. Even at a given period, timing
can favor eccentric systems whose periastron advance is
measurable. Our comparison remains sensitive to this bias.

\subsection{Parametrizing a history}\label{sec:chart}
A change of variables from kick
components to orbital elements~\cite{1996ApJ...471..352K} allows us to
impose the measured orbit within its uncertainties and integrate over
the phase of the second explosion and the two orbital tilts.
We first consider the orbit at the formation of the double neutron
star. In the model of \PaperI{} the binary can remain detached
(K0), transfer mass stably (K1), or pass through a common envelope
followed by detachment (K2a) or case BB mass transfer (K2b).

We describe each history by
$u=(M_2,r_{\rm co},t_a,\nu_r,\ln(p_\perp/v_{\rm orb}),\mathcal{E})$,
where $M_2$ is the companion mass just before SN1.
The coordinates $r_{\rm co}$ and $t_a$ give the fractional positions
of the exploding star's core mass and $\ln a_1$ within their
respective ranges (Sec.~\ref{sec:clamp}).
Let $v_{\rm orb}$ be the relative orbital speed just before
SN1. Immediately afterwards the radial component of the relative
velocity is $\nu_r v_{\rm orb}$ and the transverse speed is
$p_\perp$. At fixed masses and separation these
speeds determine the size and shape of the new orbit. Rotating the
transverse velocity changes the orbital plane and the required
kick, but leaves the size and shape unchanged. We follow the
subsequent evolution, including gravitational-wave
decay~\cite{Peters:1964}, to a circular orbit of radius $a_2$ just
before SN2.

At SN2 the measured eccentricity $e$ and the eccentric anomaly $\mathcal{E}$ of the explosion
point fix the post-SN2 orbit, because the explosion occurs at radius $a_2$:
\begin{equation}
 a_f=\frac{a_2}{1-e\cos \mathcal{E}}.
 \label{eq:sn2orbit}
\end{equation}
The kick $\mathbf w_2$ follows from $(a_f,e,\mathcal{E})$, the tilt $\varphi_2$ between the
orbital planes and the pre-SN2 velocity~\cite{1996ApJ...471..352K}. For an isotropic
kick model with speed density $p$, the integral over each tilt is
\begin{align}
 T(x,p_\perp,q_\perp)&=\int_0^{2\pi}\frac{p(|\mathbf w|)}{4\pi|\mathbf w|^2}\,d\varphi,\label{eq:tilt}\\
 |\mathbf w|^2&=x^2+p_\perp^2+q_\perp^2-2p_\perp q_\perp\cos\varphi,\nonumber
\end{align}
with $x$ the radial kick and $p_\perp,q_\perp$ the transverse speeds after and before
the explosion. We evaluate $T$ analytically for Maxwellian kicks and by quadrature
for log-normal kicks. Supplemental Material, Sec.~S13
gives the orbital geometry and integration weights.
The factors $T_1$ and $T_2$ are the integrals over orbital tilt
at SN1 and SN2. For fixed explosion types $b_1$ and $b_2$,
the density of histories in channel $k$ is
\begin{subequations}
\begin{align}
 f_k={}&\pi(M_2,M_{{\rm CO},1},\ln a_1)\nonumber\\
 &\times\left|\frac{\partial(M_2,M_{{\rm CO},1},\ln a_1)}{\partial(M_2,r_{\rm co},t_a)}\right|
 \nonumber\\
 &\times P(b_1)(1-p_{{\rm BH},1})\,T_1 J_1\,G_k\nonumber\\
 &\times P(b_2)(1-p_{{\rm BH},2})\,T_2 J_2\,\frac{a_f}{a_2},\label{eq:density}\\
 J_1={}&v_{\rm orb}p_\perp^2,\label{eq:jacSN1}\\
 J_2={}&\frac{(Gm_{\rm post})^{3/2}e}{2a_2\sqrt{a_f}},\label{eq:jacSN2}
\end{align}
\end{subequations}
where $J_1$ and $J_2$ are the Jacobians for the two kicks and
$G_k$ accounts for the intervening binary evolution
[Eq.~\eqref{eq:pathweight}]. Here $p_\perp$ is the transverse
speed just after SN1 and $m_{\rm post}$ is the total mass after SN2.
We sum over all allowed pairs $(b_1,b_2)$,
distinguishing core collapse from electron capture at each
supernova. The BSE prescription gives a single term.

When we include the uncertainty in the orbital period, we use
the eccentricity alone as the integration variable $y_c$
in Eq.~\eqref{eq:clampedK}. At each trial eccentric anomaly
$\mathcal{E}$, Kepler's third law gives the predicted log period
$\ell_P(\mathcal{E})=\log_{10}(P/{\rm d})$ from $a_f$ in Eq.~\eqref{eq:sn2orbit}
and $m_{\rm post}$. We denote the measured log period and its
standard error by $d_P$ and $\sigma_P$.
For a given separation and eccentricity, a precise period measurement
can restrict the explosion to two short arcs of the orbit, one on
either side of periastron. We integrate over the allowed phases
for each trial progenitor,
\begin{equation}
 2\int_{\mathcal{E}_a}^{\mathcal{E}_b}W(\mathcal{E})\,N\!\left(d_P;\ell_P(\mathcal{E}),\sigma_P\right)d\mathcal{E} ,
 \label{eq:inner}
\end{equation}
where $W$ collects the phase-dependent factors of Eq.~\eqref{eq:density} and the
factor 2 uses the symmetry $\mathcal{E}\to2\pi-\mathcal{E}$ of a circular pre-SN2 orbit. A 24-point
Gauss--Legendre rule covers the phases for which
$|\ell_P(\mathcal{E})-d_P|<8\sigma_P$. We average the mass likelihood over the
two ways of assigning the measured masses $d_1,d_2$ to the
first neutron star after accretion ($m_1$) and the newborn
neutron star ($m_2$). We use the mean of
$N(d_1;m_1,\sigma_1)N(d_2;m_2,\sigma_2)$ and the same product
with $m_1$ and $m_2$ interchanged.

Near periastron and apastron the separation varies little with
orbital phase. For an exactly measured period we can instead fix
the phase $\mathcal{E}$ and solve for the initial separation that leads
to the required $a_2$. Each solution $t_a^*$ contributes the
following density in the remaining coordinates,
\begin{equation}
 \left.f_k\,\left|\frac{\partial\ell_P}{\partial t_a}\right|^{-1}\right|_{t_a=t_a^*},
 \label{eq:exact}
\end{equation}
where we sum over all solutions of $\ell_P=d_P$ with
$\partial \ell_P/\partial t_a\ne0$ and include the mass likelihoods
as above. This choice avoids dividing by $d\ell_P/d\mathcal{E}$, which vanishes
at periastron and apastron (Supplemental Material,
Secs.~S13 and~S3\,A). We use
Eq.~\eqref{eq:inner} in tests with small but finite period errors
and solve for the initial separation at each trial phase in the
timing fits (Appendix~\ref{app:lines}).

\subsection{Changing the binary evolution model}\label{sec:models}

The same measured orbit can require different kicks for different
progenitors. Mass transfer changes the separation at the second
explosion, and the mass ejected at collapse changes the orbit even
in the absence of a kick. In Eq.~\eqref{eq:clampedK} the evolution
model therefore determines both which histories reach the measured
orbit and the weight each receives.

In \ad{} we specify the evolution of the companion and the
prescription for collapse separately. Between explosions we
use either single-star tracks~\cite{2000MNRAS.315..543H} or a
simplified model with a scaled helium-star radius and a prescribed
envelope loss. For both collapses we can use the delayed prescription
of Fryer et al.~\cite{2012ApJ...749...91F}, the Mandel--M\"uller
prescription~\cite{2020MNRAS.499.3214M}, or the remnant-mass
relation in the version of BSE used by
\texttt{dart\_board}~\cite{2002MNRAS.329..897H,2018ApJS..237....1A}.
We write $\theta_k$ for the logarithm of the factor multiplying
the kick speeds in a given prescription. For the BSE choice we
assign both neutron stars Maxwellian kicks
with dispersion $265\exp(\theta_k)\,{\rm km\,s^{-1}}$.
We use the BSE relation with partial fallback for carbon--oxygen
core masses between 5 and $7.6\,\Msun$ and a maximum neutron-star
mass of $2.5\,\Msun$. The progenitor distribution, the criterion
for collapse and the treatment of mass transfer remain those of
\PaperI{}.

For a new evolution model we recompute the histories and their
predicted orbits and masses. Reweighting a fixed set
of kicks cannot supply a formation channel missing from that set.
Within each model we can reuse the quadrature as the kick scale
varies. Each model requires its own selection yield.

\subsection{Evaluating the integrals}\label{sec:eval}
Quite different progenitors and kicks can produce nearly the
same orbit and masses. To find examples of these histories we
first simulate a population without imposing the measurements
of any particular binary. At each reference value $\psi_a$ we
draw $N_a$ progenitors and evolve them through the two
supernovae, sampling the explosion types and natal kicks.
For each surviving double neutron star $j$ we store its integration
coordinates $c_j=(u_j,y_{c,j})$ and weight $W_j$. The coordinates
include the observables $y_c$ over which we integrate in
Eq.~\eqref{eq:clampedK}. We predict the remaining observables
$y_f$ from these coordinates. We normalize the weights so that
$E_a[W\,g(c)]=\int g(c)\,f_k(c;\psi_a)\,dc$ for any function $g$
of a single draw. Combining the histories with the balance
heuristic~\cite{Veach_1995} gives history $j$ the log weight
\begin{equation}
 \ell_j(\psi)=\ln W_j+\ln f_k(c_j;\psi)-\ln\sum_a N_a f_k(c_j;\psi_a)
 \label{eq:pool}
\end{equation}
at any $\psi$ that the reference values bracket.

The same library can serve every binary in a catalog. In the
OSPool tests of Appendix~\ref{app:validation}, each worker
rebuilt the reference libraries in a median of
\result{OcovLibraryHours} core-hours. We exclude this cost from
the per-binary timings in Fig.~\ref{fig:efficiency}.

For each binary in the synthetic catalogs we search this
library separately in each formation channel. Among the
histories closest to the measured orbit and masses we choose
starting points (seeds) spread over the progenitor and kick
parameters. We also include histories that contribute most
to the forward estimate of $K_i$. A history need not reproduce
the orbit to the measured precision to serve as a seed.
For example, we can keep its progenitor and first kick and
solve for a second kick consistent with the measured eccentricity.

We implemented a damped Newton method to locate nearby maxima
of the integrand from each seed, but do not use it in the
production runs for the simplified model.
We center Gaussians on the seeds and include broader
components to sample the regions between them (Supplemental
Material, Sec.~S1\,B). We then draw new histories
and refit this mixture by population Monte Carlo~\cite{Capp__2008},
giving more weight to regions that contribute most to the
integral summed over the reference models. For precise
measurements we also adapt the mixture with the errors enlarged
to three times and then 1.7 times their quoted values. We use
the quoted errors to evaluate the final integral. We also use Student's $t$
distributions with \result{TfNu} degrees of freedom
(Supplemental Material, Sec.~S3). We sample $y_c$
within the measurement errors and denote the full integrand of
Eq.~\eqref{eq:clampedK}, including the measurement factors, by $I_{ik}$.
For each channel we draw $M$ scrambled Sobol' points per replicate from
its mixture $q_k$. Averaging over $R$ replicates gives
\begin{equation}
 \hat K_i(\psi)=\sum_k\frac{1}{RM}\sum_{r=1}^R\sum_{j=1}^{M}
 \frac{I_{ik}(c_{krj};\psi)}{q_k(c_{krj})}.
 \label{eq:mixture}
\end{equation}
The sample points are fixed in the parametrization, so $\hat K_i$ is as smooth in $\psi$ as $I_{ik}$. Its error is the replicate standard
error times $[(R-1)/(R-3)]^{1/2}$, the width of Student's $t$.

A few histories can carry most of the integral. We therefore
check how many sample points contribute appreciably and how
large the weights in the tail can be. For importance weights $\widetilde W_j$ normalized to sum to one, the effective
number of points is $1/\sum_j \widetilde W_j^2$. It equals the number
of draws for equal weights and falls to one if a single draw
carries all the weight. We estimate the
shape $\hat k$ of a Pareto distribution fitted to the largest
weights~\cite{vehtari2024paretosmoothedimportancesampling}.
Larger $\hat k$ indicates a heavier tail. We also use the library
histories with the largest forward contributions as probes to
check for regions the integration may have missed (Supplemental
Material, Sec.~S1\,B). At every reference value
we require at least 100 effective points, $\hat k\le0.7$ and
an uncovered probe share of at most $0.05$. We repeat failed
evaluations with more samples. These checks cannot establish that we have
found every family of solutions. We omit a channel if no stored
history in it comes close to the measured orbit and masses.
We flag the system if the library estimate for an omitted
channel exceeds $10^{-3}$ of $K_i$. We apply the convergence
checks only to parametrizations whose estimated share of
$K_i$ exceeds $10^{-3}$, so a severe underestimate can escape
these checks.

For detached binaries (K0) and those with stable mass transfer (K1),
the evolution of a given history is independent of the kick scale and the
common-envelope efficiency $\alpha_{\rm CE}$. We therefore store the result at each sample point. Only these two parameters may then vary.

Summing Eq.~\eqref{eq:pool} over histories gives the yield,
\begin{equation}
 \epsilon_Y(\psi)=\sum_j\exp\ell_j(\psi) ,
 \label{eq:reweight}
\end{equation}
The reference values bracket the parameter range, because
Eq.~\eqref{eq:lnL} multiplies the error of $\ln\epsilon_Y$ by $N$.

In the synthetic tests of Supplemental Material, Sec.~S4,
we vary only the common-envelope efficiency among the binary
evolution parameters $\phi$. We average the likelihood for the
kick parameters $\Lambda$ over the prior $\pi(\phi)$,
\begin{equation}
 \mathcal L(\Lambda)=\int\pi(\phi)\,\mathcal L(\Lambda,\phi)\,d\phi .
 \label{eq:marginal}
\end{equation}
We evaluate Eq.~\eqref{eq:marginal} on a grid in $\phi$, with Gauss--Hermite and
Laplace approximations as checks. For the observed binaries we
instead compare the likelihoods at fixed efficiencies
(Sec.~\ref{sec:cescan}).

For the much smaller measurement uncertainties of binary pulsars,
we integrate along one-dimensional slices of the progenitor parameter
space (Appendix~\ref{app:lines}).

\begin{figure*}
\centering
\includegraphics[width=\textwidth]{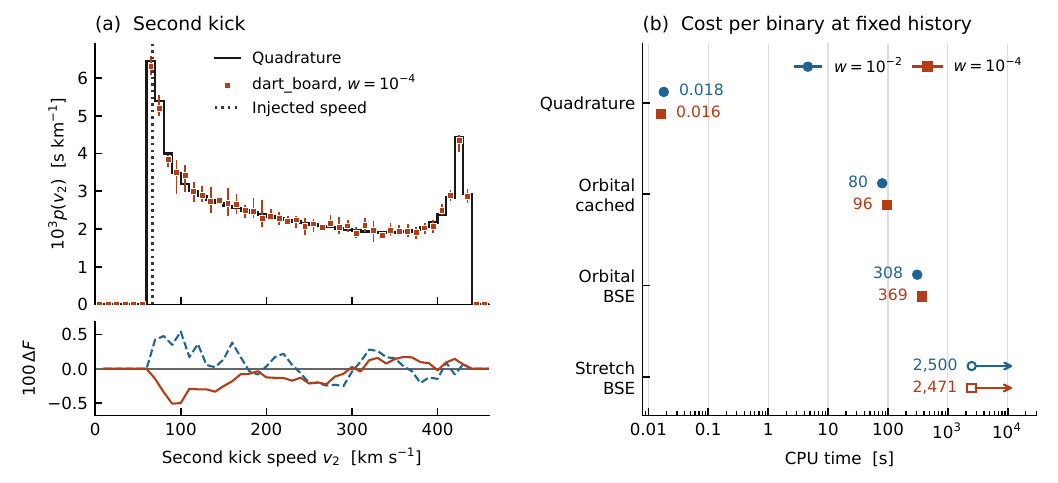}
\caption{\label{fig:dart}Second kick inferred from $P$ and $e$ of a synthetic binary
at fixed history and remnant mass. The standard errors are $P\ln(10)w$ and $w$.
(a) At $w=10^{-4}$ the step curve gives the quadrature density, squares
and bars the mean and range of four \texttt{dart\_board} chains with
the orbital proposal, and the dotted line the injected speed.
Below, $\Delta F$ gives the sampled minus integrated cumulative
probability at each bin edge for $w=10^{-2}$ (dashed) and $10^{-4}$ (solid).
(b) Total CPU seconds for four chains or ensembles versus one quadrature
including refinement. The quadrature starts from the specified
pre-explosion binary and requires no library of histories.
BSE runs repeat the evolution at each physical
proposal. The cached orbital sampler reuses the pre-explosion state.
Open symbols at the bases of the arrows mark time spent with the
stretch move before stopping without convergence.
Produced by \texttt{bin/pathint\_dart\_figure.py}.\llmfig}
\end{figure*}

\section{Demonstrations}\label{sec:validation}
For a given progenitor and remnant mass we can infer the second
kick from the orbit after the explosion. To infer the distribution
of kicks at birth we must also account for the binaries disrupted
in either explosion.

\subsection{Reconstructing the two natal kicks}\label{sec:secondkick}

We first test our calculation in a well-studied case for which
an analytic solution is available. For a circular binary with
known masses and separation just before the supernova, Kalogera~\cite{1996ApJ...471..352K}
derived the joint distribution of orbital elements and tilt
after an isotropic Maxwellian kick (see also
Ref.~\cite{2019MNRAS.486.3213A}). Given the remnant mass and
an exactly measured final orbit, we can use this distribution
to predict the two peaks in the kick speed posterior.

We evolve one fiducial binary with BSE~\cite{2002MNRAS.329..897H}
and take the period and eccentricity after the second explosion
as our data. Allowing for measurement errors, we compute the
posterior by quadrature and compare it with an independent
calculation using
\texttt{dart\_board}~\cite{2018ApJS..237....1A}. Both calculations
use the same Maxwellian prior on kick speed, isotropic directions
and Gaussian measurement errors.
The \href{https://github.com/astroJeff/dart_board/blob/9430d97675d69e381b701499587a02fd71b02990/BSE_updates.patch\#L1197-L1220}{BSE modification}
distributed with this version of \texttt{dart\_board} assumes a circular
orbit at the kick, even for eccentric binaries at birth. The comparison in Fig.~\ref{fig:dart}
therefore checks the second kick at fixed separation.

This deliberately simplified example favors our implementation.
Given the binary immediately before the second explosion and the
remnant mass, our calculation requires no further binary evolution.
In the uncached calculation, however, \texttt{dart\_board} repeats
the full BSE evolution from two zero-age main-sequence stars for
each proposed kick, even though the preceding evolution is
identical in every case.

The two peaks in Fig.~\ref{fig:dart}(a) have a geometric origin.
At fixed separation the period and eccentricity
determine the magnitude of the radial velocity and the transverse
speed, but leave the direction of the transverse velocity free.
The smallest and largest kicks occur when the transverse velocities
before and after the explosion are parallel and antiparallel.
For an exactly known orbit the kick speed $v=|\mathbf w_2|$
lies between $v_-$ and $v_+$, where
$v_\pm^2=x^2+(p_\perp\pm q_\perp)^2$ in Eq.~\eqref{eq:tilt}.
For Maxwellian kicks with dispersion $\sigma$, changing variables
from the tilt in Kalogera's joint distribution~\cite{1996ApJ...471..352K}
to $v$ gives
\begin{equation}
 p(v\mid P,e)\propto
 \frac{v\,\exp[-v^2/(2\sigma^2)]}
 {\sqrt{(v^2-v_-^2)(v_+^2-v^2)}} .
 \label{eq:kickspeed}
\end{equation}
The two integrable singularities occur at \result{DartLibKickMin}
and \result{DartLibKickMax}\,km\,s$^{-1}$ for this binary.
Measurement errors smooth both peaks in Fig.~\ref{fig:dart}(a).
The cumulative probabilities at the bin edges differ by
at most \result{DartBroadDiff} and \result{DartNarrowDiff} at the
two measurement precisions.

We compared the default stretch move of \texttt{dart\_board} in kick
coordinates with an independent Metropolis proposal that draws a
new orbit and transforms it back to a kick. We initialized both
samplers with orbits consistent with the data. Only the orbital
proposal passed our convergence tests at both precisions
(Supplemental Material, Sec.~S6).

For the posterior and relative event densities at seven kick scales,
the orbital sampler used $\result{DartBroadRatio}\times10^4$ and
$\result{DartNarrowRatio}\times10^4$ times the CPU time of quadrature
at $w=10^{-2}$ and $10^{-4}$, respectively. Part of this cost comes
from repeating the same evolution up to the second explosion.
We added a cache to the evolution routine supplied to
\texttt{dart\_board}. Reusing the pre-explosion binary reduced the
cost ratios to $\result{CachedBroad}\times10^3$ and
$\result{CachedNarrow}\times10^3$ [Fig.~\ref{fig:dart}(b)].

\begin{figure*}
\centering
\includegraphics[width=\textwidth]{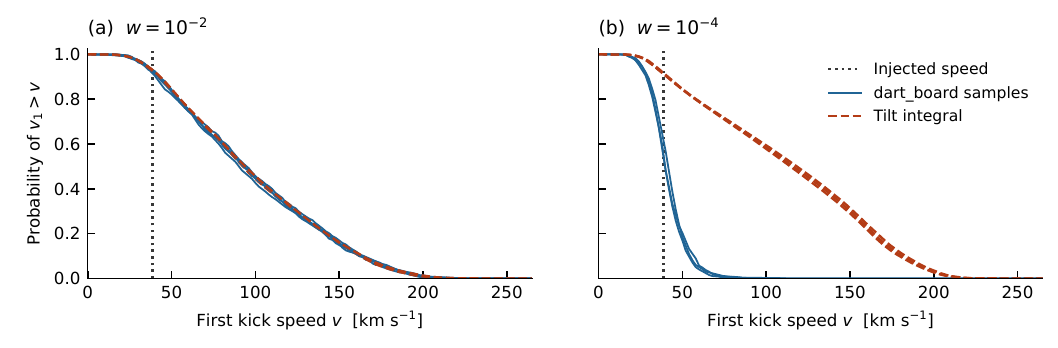}
\caption{\label{fig:darttilt}First kick in the binary of Fig.~\ref{fig:dart} with the
full history allowed to vary. Solid blue curves show the fraction
of kicks above $v$ in each parallel-tempered \texttt{dart\_board}
ensemble. Dashed red curves give the probability of exceeding $v$
after integrating over the first tilt in the same histories.
Dotted lines mark the injected speed. The orbital errors scale with
$w$ as in Fig.~\ref{fig:dart}. We show four ensembles in (a) and
three in (b), where one failed the initial posterior check.
Produced by \texttt{bin/pathint\_dart\_tilt.py}.\llmfig}
\end{figure*}

The first kick can change the subsequent evolution of the binary.
We therefore repeated the full evolution when sampling all 13
parameters with \texttt{dart\_board}, including both kicks and the
progenitor masses and orbit. We used the two remnant masses as
additional data. None of the four groups of stretch-move ensembles
passed our convergence tests after a combined
\result{DartBudgetHours} CPU hours. At $w=10^{-2}$, four
parallel-tempered ensembles completed $10^5$ steps per walker
in \result{PTBroadCPU} CPU hours. They agreed closely on the
relative event densities but failed the mixing tests
(Supplemental Material, Sec.~S6).

The unmeasured tilt of the first orbit provides a test of how
well these chains explore the kick directions. At fixed radial
and transverse speeds after the first explosion, rotating the
transverse velocity changes the kick speed while preserving the
orbital energy and the magnitude of the angular momentum. The
subsequent evolution in this model is insensitive to the tilt.
We can therefore integrate over this angle for each sampled
history using Eq.~\eqref{eq:tilt}.

At $w=10^{-2}$ the sampled and tilt-averaged distributions of
first kick speed nearly coincide [Fig.~\ref{fig:darttilt}(a)].
With the same priors and smaller orbital errors, the chains
miss most of the large kicks allowed by the data
[Fig.~\ref{fig:darttilt}(b)]. At most $\result{DartTiltMax}\%$
of the sampled first kicks exceed $100\,{\rm km\,s^{-1}}$.
Integrating over the tilt in those same histories gives
\mbox{$\result{DartTiltLow}$--$\result{DartTiltHigh}\%$}.
The apparent concentration near the injected speed thus
overstates how well the orbit determines the kick.

\begin{figure*}
\centering
\includegraphics[width=\textwidth]{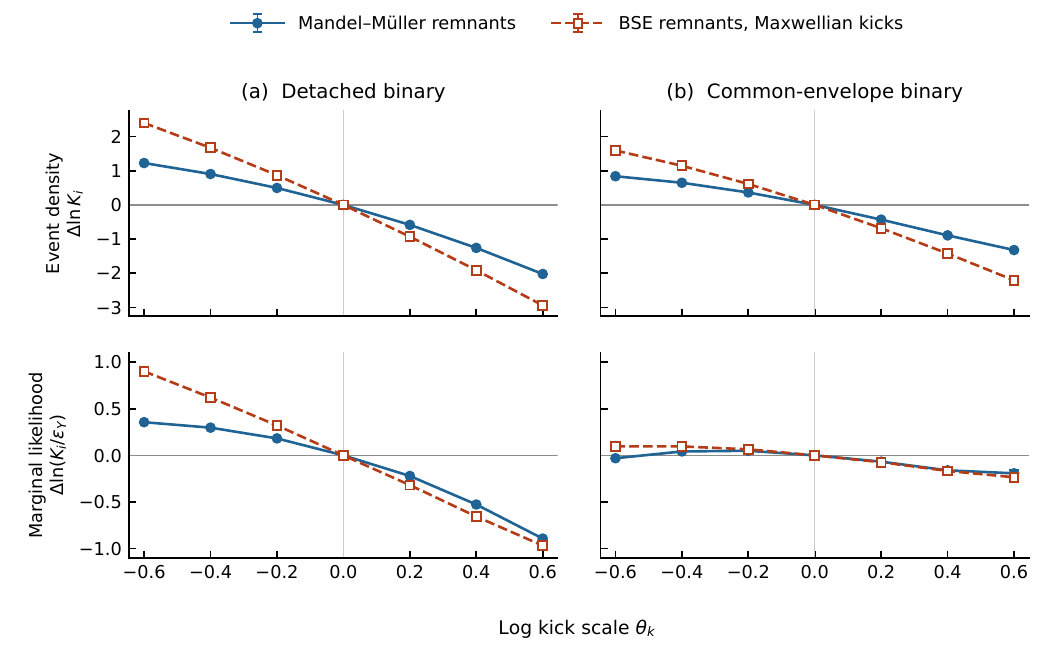}
\caption{\label{fig:collapse}How the likelihood of the kick scale
depends on the collapse prescription for two synthetic double neutron stars with measured periods, eccentricities and component masses. The two columns identify the
formation histories used to generate the data. We sum over both
channels in each reconstruction. The upper panels show the log
density of the measured binary and the lower panels the log
likelihood conditional on detection. We subtract the value at
$\theta_k=0$ from each curve. Circles use the remnant masses and
kick models of Sec.~\ref{sec:isolated}. Squares use BSE remnant masses
and Maxwellian kicks. Vertical bars span two independent estimates
of the change in $\ln K_i$. In the lower panels we extend this range
by one numerical standard error of the change in $\ln\epsilon_Y$
on either side. Lines join the evaluated points.
Produced by \texttt{bin/pathint\_collapse\_figure.py}.\llmfig}
\end{figure*}

\subsection{The likelihood of the population kick scale}\label{sec:physics}

We next ask how much one detected binary tells us about the
scale of the kick distribution in the population. For each $\theta_k$ we integrate over
the progenitor, both kicks and the intervening binary evolution.
We divide the density $K_i$ at the measured orbit and masses
by the fraction $\epsilon_Y$ of progenitors that produce a
detectable binary. The likelihood for one detection in
Eq.~\eqref{eq:lnL} is therefore
\begin{equation}
 \mathcal L_i(\theta_k)=K_i(\theta_k)/\epsilon_Y(\theta_k).
 \label{eq:singlelikelihood}
\end{equation}
The upper panels of Fig.~\ref{fig:collapse} show the change in
$\ln K_i$ relative to $\theta_k=0$. Subtracting the corresponding
change in $\ln\epsilon_Y$ gives the change in $\ln\mathcal L_i$
in the lower panels. For independent detections we sum these
log likelihood differences before applying the prior on $\theta_k$.

We take the first detached binary and the first binary formed
through a common envelope in one synthetic catalog
(Supplemental Material, Sec.~S2\,C). For these synthetic
measurements we assume independent Gaussian errors with standard
deviations of 0.01 in both $\log_{10}(P/{\rm d})$ and $e$, and
$0.03\,\Msun$ in each mass. We repeat the reconstruction with the two collapse
prescriptions in Fig.~\ref{fig:collapse}, changing the remnant
masses and kick models at both explosions together. For each model
we reuse the integration points across the kick grid and compute
the yield once per grid point for both binaries
(Supplemental Material, Sec.~S7).
Once the quadrature was constructed, evaluating $K_i$ at all seven
kick scales took \result{CollapseGridMin} to \result{CollapseGridMax}
minutes of wall time per binary and prescription on two CPU cores.
Including quadrature construction and both independent integrations,
the BSE prescription required \result{GridHoursDetached} core-hours
for the detached binary and \result{GridHoursEnvelope} for the
common-envelope binary. These costs exclude the shared yield
calculation.

The detached binary favors smaller kicks under either prescription.
For the common-envelope example, the two prescriptions give
quite different slopes of $\ln K_i$ but nearly the same, weak
dependence of $\ln\mathcal L_i$ on kick scale. With BSE remnants and
Maxwellian kicks, increasing the kick scale suppresses both the
density of this binary and the yield of detectable binaries more
strongly. The two effects largely cancel in their ratio.

Appendix~\ref{app:validation} tests the full calculation against
direct simulation at broader measurement errors and examines
recovery of the population parameters. The tests with pulsar
selection suggest that the credible intervals may be too narrow.
At timing precision we have no independent test of the full
integral.

\section{Young isolated pulsars}\label{sec:isolated}
The proper motion of a young neutron star probes its natal
kick directly if the star exploded alone. For a pulsar released
when a binary disrupts, the orbital motion also contributes to its
birth velocity. We include both populations when we infer the kick scale from
the proper motions of \result{IsoN} young isolated pulsars.

For isolated pulsars and double neutron stars we multiply natal kick speeds by $\exp\theta_k$.
Core-collapse kicks follow a log-normal distribution with standard
deviation 0.69 in log speed and median
$\result{KiCcRef}\exp\theta_k$\,km\,s$^{-1}$. Electron-capture
kicks follow a Maxwellian with dispersion
$\result{KiEcRef}\exp\theta_k$\,km\,s$^{-1}$. The reference value
$\theta_k=0$ uses the core-collapse location fitted to young
pulsars in Ref.~\cite{2025ApJ...989L...8D}.

\subsection{Sample and model}
The sample is the \result{IsoN} pulsars of Ref.~\cite{2025ApJ...989L...8D}, with
characteristic ages up to 10\,Myr, identified from the figures of that paper. Proper motions and parallaxes are from version \result{IsoCatVersion} of the ATNF
catalogue~\cite{Manchester2005ATNF}; many are interferometric~\cite{2019ApJ...875..100D}.
Every pulsar has a proper motion measured at three standard errors, and
\result{IsoParallaxN} have a parallax at that level. We use the likelihood of Sec.~\ref{sec:motion}
with a log-normal width of \result{IsoDmScatter} about the
dispersion-measure distance.

In the isolated sample, $f_{\rm b}$ is the fraction of progenitor systems
born with a companion in our model. We draw primary masses from
a Salpeter law between $6$ and $25\,\Msun$. In binaries the
companion mass is uniform between $0.1\,\Msun$ and the primary
mass and the period is uniform in its logarithm from 1 to 30,000 days.
We represent a higher multiple by its inner pair and count it once.

We adopt a $\mathrm{Beta}(7,3)$ prior on $f_{\rm b}$, with mean
0.70 and standard deviation 0.14. Correcting for spectroscopic
selection, Ref.~\cite{Sana2012Massive} infers a binary fraction
of $0.69\pm0.09$ for O stars. Our primary mass distribution
favors B stars. For mid- and early-B stars, the estimated numbers
of companions per primary with mass ratio above 0.1 and period
below $10^{3.7}$ days are $0.63\pm0.13$ and $0.8\pm0.2$,
respectively~\cite{Moe2017Multiplicity}. Our model includes longer
periods and smaller mass ratios, but counts only one companion
per system. We use these surveys to set the scale and width of
the prior. We also test a uniform prior on $[0,1]$.

We evolve single stars and binaries with
\cosmic{}~\cite{2020ApJ...898...71B} at $Z=\result{IsoMetallicity}$
to the first supernova. A merger product retains its binary
origin when we weight the births.
For single stars and merger products the natal kick alone
sets the birth velocity relative to the progenitor. For binaries disrupted by the explosion
we calculate the neutron star's speed at infinity
following Ref.~\cite{1998A&A...330.1047T}. Averaging over the reference posterior, we find that
\result{IsoAloneShare}\% of isolated neutron stars form in
explosions with no companion.
One further parameter $\lambda$ multiplies the odds of an electron-capture birth by
$\exp\lambda$, with a flat prior on $-3\le\lambda\le3$.

We evaluate the isolated-pulsar likelihood by direct simulation
of the birth population. We mix the contributions from initially
single and binary systems separately in the event probability and
the selection probability. We integrate over one $f_{\rm b}$
shared by all \result{IsoN} pulsars. For a single log-normal speed distribution
with the adopted width, weighting by $v^a$ would shift the mean
log speed by $\result{IsoSelSlope}\,a$. We test the fit at $f_{\rm b}=0.8$
on synthetic catalogs in Supplemental Material,
Sec.~S8.

\begin{figure*}
\includegraphics[width=\textwidth]{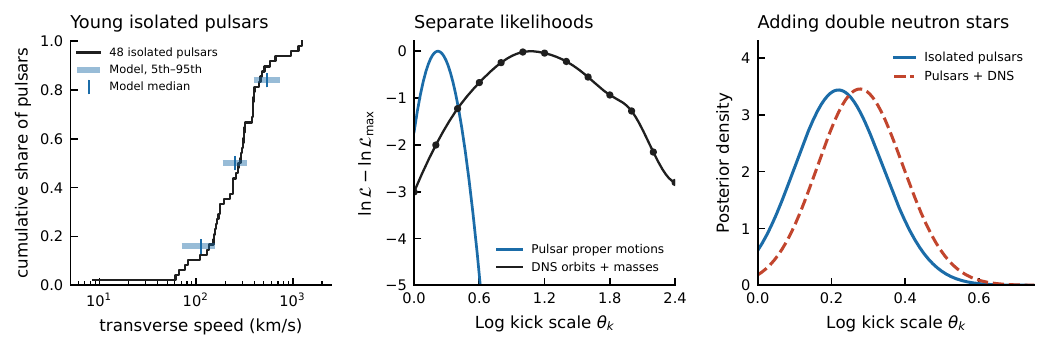}
\caption{\label{fig:isolated}Young isolated pulsars and double neutron stars (DNS)
constrain the same kick scale through different measurements.
We use proper motions and distance information for \result{IsoN}
isolated pulsars and timing measurements of orbital period,
eccentricity and both masses for \result{KiPrimaryN} DNS.
The isolated population uses the reference model throughout this figure. The left panel shows its observed transverse speeds
at their most probable distances.
For the 16th, 50th and 84th speed percentiles, the bars span the
central 90\% of \result{IsoRepN} simulated catalogs and the ticks
mark their medians. The center panel shows the two log likelihoods
relative to their respective maxima over the binary grid. Points
mark the DNS evaluations. With a flat prior on $0\le\theta_k\le\result{KiGridHi}$, adding the
\result{KiPrimaryN} DNS raises the posterior mean of $\theta_k$ from
\result{JointIsoMean} to \result{JointMean} (right), with little change
in the posterior width. Only the region near the
posterior peaks is shown. Produced by
\texttt{bin/pathint\_paper\_figures.py}.\llmfig}
\end{figure*}

\subsection{The kick scale}
In the reference model, with a flat prior on $-4.8\le\theta_k\le3.6$, the posterior of $\theta_k$ has mean \result{IsoMean} and standard
deviation \result{IsoSd}. Its \result{KiLevel}\%
interval is
\begin{equation}
 \result{IsoLo}\le\theta_k\le\result{IsoHi},
 \label{eq:isointerval}
\end{equation}
which is a core-collapse median of \result{IsoCcLo} to \result{IsoCcHi}\,km\,s$^{-1}$.

The reference fit describes the measured transverse speeds
(Fig.~\ref{fig:isolated}, left). It constrains $\lambda$ weakly,
to $\result{IsoLambdaMean}\pm\result{IsoLambdaSd}$. The posterior
for $f_{\rm b}$ remains close to the prior, with mean
\result{IsoBinaryFraction} and standard deviation \result{IsoBirthSd}.
To show the small shifts, we give the kick scale to three
decimal places. We find $\result{IsoBirthMainMean}\pm\result{IsoBirthMainSd}$ with our
adopted prior, $\result{IsoBirthWideMean}\pm\result{IsoBirthWideSd}$
with a uniform prior, and $\result{IsoBirthFixedMean}\pm\result{IsoBirthFixedSd}$
at $f_{\rm b}=0.8$. We give
the distance and population checks in Supplemental Material,
Sec.~S8.

For their young parallax sample, Ref.~\cite{2025ApJ...989L...8D} finds a
log-normal location of $5.60\pm0.12$, corresponding to $\theta_k=0$.
The fits share data, so their difference also reflects analysis choices.
Omitting dispersion-measure distances for pulsars with well-measured
parallaxes increases our estimate to \result{IsoNoDmMean}.
In a separate comparison at $f_{\rm b}=0.8$, changing the catalogue version, the
solar motion or our account of released binary companions moves our value by at most
\result{IsoSmallStepMax}. Like Disberg and Mandel, we use the present peculiar
velocities of young pulsars as their birth velocities. We predict both components
of the proper motion from a mixture of single stars and disrupted
binaries.

The interval in Eq.~\eqref{eq:isointerval} still depends on the
companion mass and period distributions and the \cosmic{}
prescription for mergers before the first supernova.
The proper motions alone cannot
distinguish a merger product from a star born single if both receive
the same kick and have the same progenitor velocity.
Both calculations omit isolated neutron stars born in a second
supernova. Only the reference fit neglects vertical motion since birth.

\subsection{Sensitivity to pulsar ages and positions}\label{sec:agefit}

\begin{figure*}[t]
\includegraphics[width=\textwidth]{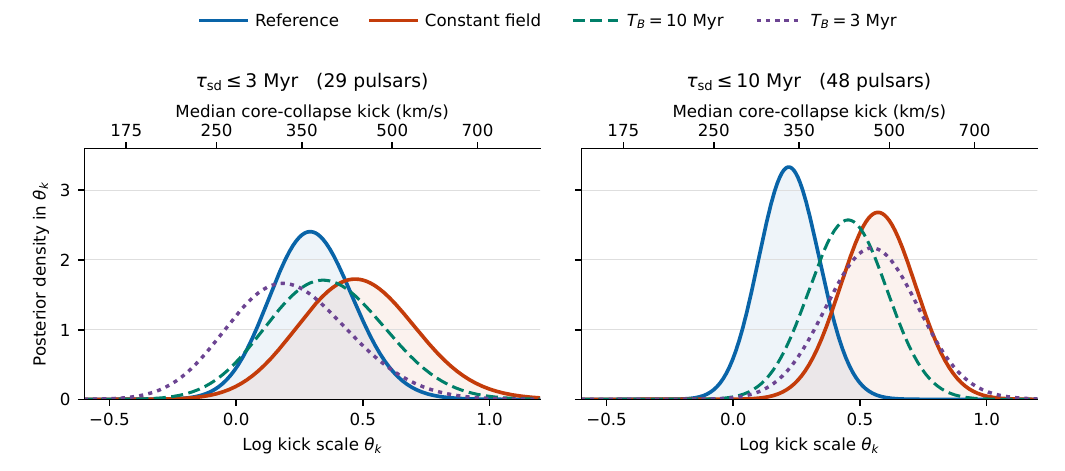}
\caption{\label{fig:agepost}Posterior density of the log kick
scale for isolated pulsars with characteristic ages up to
3 Myr (left) and 10 Myr (right). The larger sample includes
all the pulsars on the left. The solid curves compare the
reference fit (blue) with vertical motion at constant magnetic
field (orange). The dashed and dotted curves include the same
vertical dynamics with exponential field decay on time scales
$T_B=10$ and $3$ Myr, respectively. All curves marginalize over
the electron-capture odds with the same priors as in
Table~\ref{tab:agefit}. The upper axes give the corresponding
median natal kick for core collapse,
$\result{KiCcRef}\exp\theta_k$\,km\,s$^{-1}$. We show the
region around the posterior peaks.\llmfig}
\end{figure*}

The two solid curves in Fig.~\ref{fig:agepost} overlap
substantially for the younger pulsars. Including the older
pulsars moves the two peaks apart. For all \result{IsoN}
pulsars, accounting for vertical motion at constant field
raises the inferred median core-collapse kick by about
\result{SelIncrease}\% (Table~\ref{tab:agefit}).

\begin{table}
\caption{\label{tab:agefit}Posterior mean and standard deviation
of $\theta_k$ for two nested samples of isolated pulsars, with
the same priors on $\theta_k$ and $\lambda$. The columns give
the maximum characteristic age. In the last two rows the dipole
field decays exponentially on the indicated time scale $T_B$.}
\begin{ruledtabular}
\begin{tabular}{lcc}
Model & 3 Myr (\result{SelYoungN}) & 10 Myr (\result{IsoN})\\
\hline
Reference & $\result{SelBaseYoungMean}\pm\result{SelBaseYoungSd}$ & $\result{IsoMean}\pm\result{IsoSd}$\\
Constant field & $\result{SelAgeYoungMean}\pm\result{SelAgeYoungSd}$ & $\result{SelAgeAllMean}\pm\result{SelAgeAllSd}$\\
$T_B=10$ Myr & $\result{SelSlowYoungMean}\pm\result{SelSlowYoungSd}$ & $\result{SelSlowAllMean}\pm\result{SelSlowAllSd}$\\
$T_B=3$ Myr & $\result{SelFastYoungMean}\pm\result{SelFastYoungSd}$ & $\result{SelFastAllMean}\pm\result{SelFastAllSd}$\\
\end{tabular}
\end{ruledtabular}
\end{table}

For pulsars with characteristic ages between 3 and 10 Myr, the
observed positions and the motions at those positions favor
different kick scales. Increasing $\theta_k$ from $0.20$ to $0.55$
at fixed $\lambda=-1.2$ and $f_{\rm b}=0.8$ changes the summed log density of positions
and motions by $\result{SelOlderJoint}$ and that of positions alone
by $\result{SelOlderHeight}$. The difference, $\result{SelOlderCond}$,
is the change in log likelihood for the proper motions at the
observed positions (Eq.~\eqref{eq:pmcondition}). The motions thus
favor the larger kicks.

Faster field decay lowers the inferred scale in the younger
sample, whereas the full sample shows no monotonic trend. In the younger sample
the difference between a constant field and $T_B=3$ Myr is
comparable to the posterior standard deviation. These time
scales illustrate sensitivity to the torque history. We do
not infer a field decay time from these data.

Consider a pulsar whose parallax allows a range of distances.
At twice the distance, the same measured proper motion implies
twice the transverse speed relative to the Sun. To appear
equally bright, the pulsar would also have to be four times
as luminous. If observers preferentially follow up bright
pulsars, the fact that they selected this pulsar gives us
additional information about its distance and hence its speed.

We illustrate the effect by simulating radio surveys in which
only pulsars above a flux threshold are selected for astrometric
follow-up. We know the kick scale used to generate these
pulsars. When we ignore how the targets were chosen, the
reference fit gives too small a kick scale on average, while
the constant-field fit gives too large a scale. In the latter
fit, accounting for the probability of discovery and follow-up
at each distance gives less weight to large distances and
brings the inferred kick scale closer to the input value
(Fig.~\ref{fig:distancebias}).

For the observed pulsars we do not know how often comparable
sources were passed over for astrometric follow-up. We therefore
cannot tell from the \result{SelIncrease}\% increase in the
inferred kick scale which fit is closer to the true value, or
even whether the true value lies between the two estimates.

We treat the dependence on pulsar ages and selection as a
source of systematic uncertainty. Appendix~\ref{app:kinage} explores
how the inferred kick scale changes when we vary the ages, radio
beam geometry and choice of astrometric targets. We retain the
reference model for the joint fit and quote its statistical
uncertainty. Section~\ref{sec:jointselection} gives the joint fit for the alternatives.

\section{Galactic double neutron stars}\label{sec:pulsars}
\begin{table*}
\caption{\label{tab:pulsars}The observed double neutron stars of Sec.~\ref{sec:pulsars}, with their published orbits and masses. Masses are in $M_\odot$ with the published error in the last digits, and the recycled pulsar is the first-born star. $\ln K_i$ is the log density of the data per progenitor at the reference kick scale $\theta_k=0$, with its estimated integration error. These estimates use the original offset proposal. A dagger marks an unresolved likelihood. The errors of J1829+2456 are half the published two-sigma values.}
\begin{ruledtabular}
\begin{tabular}{llrrllr}
System & Ref. & $P$ (d) & $e$ & First-born & Second-born & $\ln K_i$\\
\hline
J0737$-$3039 & \cite{2021PhRvX..11d1050K} & 0.1023 & 0.0878 & 1.338185(14) & 1.248868(13) & $-8.383\pm0.003$\\
B1913+16 & \cite{2016ApJ...829...55W} & 0.3230 & 0.6171 & 1.438(1) & 1.390(1) & $-5.200\pm0.010$\\
B1534+12 & \cite{2014ApJ...787...82F} & 0.4207 & 0.2737 & 1.3330(2) & 1.3455(2) & $-9.354\pm0.036$\\
J1756$-$2251 & \cite{2014MNRAS.443.2183F} & 0.3196 & 0.1806 & 1.341(7) & 1.230(7) & $-5.786\pm0.005$\\
J0509+3801 & \cite{2024ApJ...962..167M} & 0.3796 & 0.5864 & 1.399(6) & 1.412(6) & $-5.478\pm0.007$\\
J0453+1559 & \cite{2015ApJ...812..143M} & 4.0725 & 0.1125 & 1.559(5) & 1.174(4) & $-8.370\pm0.007$\\
J1829+2456$^\dagger$ & \cite{2021MNRAS.500.4620H} & 1.1760 & 0.1391 & 1.306(4) & 1.299(4) & ---\\
J1757$-$1854 & \cite{2026arXiv260623926S} & 0.1835 & 0.6058 & 1.3384(2) & 1.3945(2) & $-6.371\pm0.009$\\
\end{tabular}
\end{ruledtabular}
\end{table*}

The space motion of a double neutron star reflects both explosions
and the subsequent acceleration of the binary in the Galaxy.
Our model follows the decay of the internal orbit but omits the
Galactic trajectory. To use a proper motion we would also have to
infer the systemic velocity before the second explosion and the
flight time since then. We therefore use only the orbital period,
eccentricity and two masses measured by pulsar timing
(Table~\ref{tab:pulsars}). To determine how much these binaries add to the constraint from
isolated pulsars, we fit both samples with the same kick scale.
At timing precision we integrate along one-dimensional slices (Appendix~\ref{sec:lines}). At each allowed orbital phase of the second explosion we solve for the separation before the first explosion
that yields a period drawn from the measurement likelihood.

\subsection{Timing sample}
We apply the calculation to \result{ObsN} Galactic double neutron stars using their
published marginal errors (Table~\ref{tab:pulsars}). They are \result{ObsN} of the
\result{ObsEligibleN} field systems we found with two measured masses and a recycled
first-born pulsar. J1913+1102~\cite{Ferdman2020J1913,Miao2026J1913}, J1946+2052~\cite{Meng2025J1946}, J1856$-$0039~\cite{Yang2026J1856}, J1518+4904~\cite{Tan2024J1518}, J0641+0448~\cite{Yang2026J0641} and
J0653+0443~\cite{Yang2026J0653} were not run, and the set was fixed before any likelihood was computed.
We use the larger side of asymmetric mass errors and neglect timing covariances.

\subsection{Binary evolution in the timing sample}\label{sec:timingmodel}

The first explosion can leave a binary bound yet change whether
the companion subsequently fills its Roche lobe. If the stars
spiral together inside a common envelope, the second kick acts
on a much tighter orbit. The relative numbers of short and wide
binaries therefore depend both on how much the orbit shrinks and
on which binaries the kicks disrupt. We use a simplified model, hereafter the test model,
to follow both effects through the same two explosions in the
likelihood of each binary and in the yield of the population.

Appendices~A--C of \PaperI{}~\cite{AdSnPopsynP1InPrep} describe
the collapse prescriptions, evolution between explosions and
progenitor populations. For the timing sample we start with the
two groups of circular binaries (C and W) fitted to \cosmic{} just before
SN1 (Sec.~\ref{sec:clamp}). We hold their relative abundances and
mass and separation limits fixed as we vary the physics after SN1.
In particular, varying the efficiency of envelope ejection here
leaves unchanged the population that survived a common envelope
before SN1.
For several of the binaries much of the density $K_i$ comes from
progenitors near the lower limits in core mass or separation, so
$K_i$ depends on these assumed limits.

In place of the stellar tracks used in \PaperI{}, we prescribe the
companion's core mass from its mass $M_2$. We use five times the
helium main-sequence radius at $M_2$ both to test for a collision
after SN1 and to decide whether the hydrogen-rich companion later
overflows its Roche lobe. This approximation ties the closest
approach a binary can survive to the largest separation at which
the stars can interact. We retain two channels. A detached companion
(K0) loses half its envelope in a wind. In K2b the stars eject a
common envelope and the exposed helium star subsequently transfers
mass stably to the neutron star (case~BB), with accretion limited
to ten times the Eddington rate. We omit stable hydrogen transfer
(K1) and common-envelope ejection without case~BB (K2a) from
both the event integrals and the yield.

At the onset of mass transfer we circularize at fixed orbital
angular momentum. For post-SN1 semimajor axis $a$ and eccentricity
$e$, the initial separation in the common-envelope energy balance
is then $a_i=a(1-e^2)$, a factor $1+e$ larger than the periastron
distance adopted in \PaperI{}. With the full donor mass in the
initial orbital energy, the separation $a_f^{\rm CE}$ immediately
after ejection satisfies
\begin{equation}
 \frac{a_f^{\rm CE}}{a_i} =
 \frac{M_c}{M_d}
 \left(1+\frac{2a_i(M_d-M_c)}
 {\alpha_{\rm CE}\lambda_{\rm env} R_L M_a}\right)^{-1},
 \label{eq:timingce}
\end{equation}
where $M_d$ and $M_c$ are the donor and helium core masses,
$M_a$ is the accretor mass and $R_L$ is the donor's Roche-lobe
radius at $a_i$. Thus the binding energy uses the size of the
lobe on the circular orbit, whereas the earlier test for overflow
uses the scaled stellar radius.

We adopt an ejection efficiency $\alpha_{\rm CE}=1$ and a
constant binding parameter $\lambda_{\rm env}=\result{ObsLambdaEnv}$
in the fiducial fit. At $\lambda_{\rm env}=0.5$ almost no double
neutron stars form through this channel in the simplified model.
We chose the larger value to retain common-envelope survivors.
It represents an effective binding energy in this model and
has no calibration to individual donors. Even as the binding
energy tends to zero, $a_f^{\rm CE}/a_i$ approaches $M_c/M_d$.
The assumed core mass therefore limits how wide the orbit can
be immediately after ejection. For a given donor and orbit,
varying the efficiency probes only the product
$\alpha_{\rm CE}\lambda_{\rm env}$.

We take the orbit immediately before SN2 to be circular even
in K0, where eccentricity imparted by SN1 could persist.
For an eccentric orbit the speed and separation at SN2 would
also depend on the phase of the explosion. The comparison with
\texttt{dart\_board} in Sec.~\ref{sec:secondkick} tests the
inferred kick at a specified circular orbit. Predicting how
often binaries reach that orbit requires the preceding evolution.
For both explosions we use the modified Mandel--M\"uller
prescription~\cite{2020MNRAS.499.3214M} with a remnant-mass scatter
of $\result{CombScatter}\,\Msun$. In the fiducial fit we vary only
the kick scale of Sec.~\ref{sec:isolated}.

We average over a visible lifetime of \result{CombLifetime}\,Myr
and apply the same radio weight at the evolved orbital period
in $K_i$ and $\epsilon_Y$ (Sec.~\ref{sec:periodselection}).
Conditioning on the sample size then accounts for how the kick
scale changes the fraction of progenitors that yield a visible
binary under these assumptions. The weight depends on period
alone. We do not model how often each channel recycles the first
neutron star or how often timing yields both masses. To assess the importance of
the period distribution we also repeat the fit conditional on
the observed numbers of short and wide binaries
(Sec.~\ref{sec:joint}). The periods within each group still
enter the likelihood, along with the masses and eccentricities.

\begin{figure*}
\includegraphics[width=\textwidth]{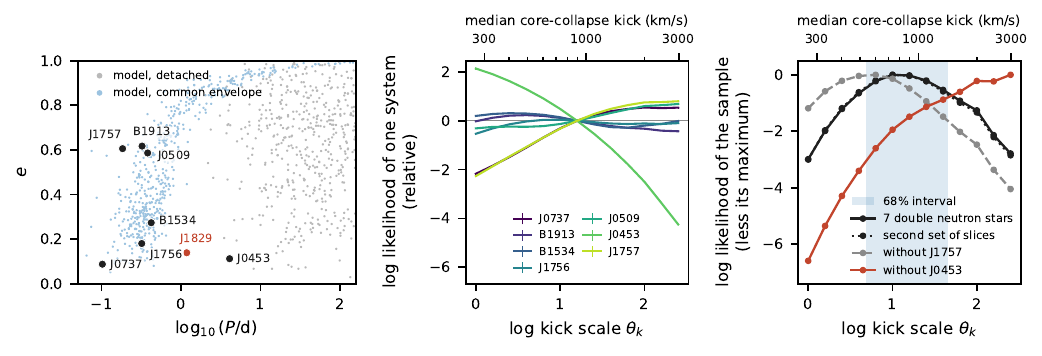}
\caption{\label{fig:pulsars}Galactic double neutron stars detected as binary pulsars.
Pulsar timing supplies the orbital period, eccentricity and both
masses. The radio selection weight depends on period alone.
The fit omits proper motions. The left panel compares the labelled systems of
Table~\ref{tab:pulsars} and \result{ObsSynthN} synthetic systems pooled from the validation catalogs,
by channel. We omit J1829+2456 (red) from the fit because its likelihood remains
unresolved. The center panel shows $\ln(K_i/\epsilon_Y)$ for each of the
\result{KiPrimaryN} systems of the fit as the kick scale changes, relative to its value
at $\theta_k=\result{KiAnchor}$. Vertical bars give the numerical uncertainty estimated by leaving out one block of slices at a time. From the lower to the upper endpoint,
$K_i$ decreases for all \result{KiPrimaryN} binaries, but
$K_i/\epsilon_Y$ increases for \result{KiRiseN}. The right panel gives the sample log likelihood for both sets
of slices, without J0453+1559, and without J1757$-$1854 (dashed). The band is the
\result{KiLevel}\% interval. The upper axes give the median core-collapse kick.
Produced by \texttt{bin/pathint\_paper\_figures.py}.\llmfig}
\end{figure*}

We compare the prior specified just before SN1 with a population evolved from
eccentric binaries at the zero-age main sequence. In the latter
calculation we sample the first explosion uniformly in time along
the evolved orbit (Supplemental Material, Sec.~S12).
Both calculations retain the circular approximation at SN2.

For this comparison we use only the orbital periods and eccentricities of
all \result{ObsN} binaries in Table~\ref{tab:pulsars}, including J1829+2456. Splitting
first at $P=1$ day and then within each period bin at $e=0.3$ gives
counts $(\result{NatalCounts})$ in order of increasing $P$ and then $e$.
We estimate the probability of each bin among detectable binaries by
forward simulation with the same kick model, orbital decay and selection.
Both priors favor the higher of the two kick scales tested.
As $\theta_k$ increases from 0 to $\result{KiAnchor}$, the multinomial
log likelihood rises by $\result{NatalPreDelta}$ with the pre-SN1 prior
and $\result{NatalBirthDelta}$ with the birth prior. The ranges over four
independent simulations are $\result{NatalPreLow}$ to $\result{NatalPreHigh}$
and $\result{NatalBirthLow}$ to $\result{NatalBirthHigh}$, respectively.
Keeping the birth population but setting $e_1=0$ at fixed semimajor
axis gives $\result{NatalControlDelta}$ ($\result{NatalControlLow}$ to
$\result{NatalControlHigh}$). Thus the effect of eccentricity at SN1 on
this comparison is smaller than the scatter between simulations.
The timing fits in Figs.~\ref{fig:isolated}, \ref{fig:pulsars} and \ref{fig:ce-surface} retain the pre-SN1 prior.

\subsection{Likelihoods of the individual systems}
On the initial grid centered at $\theta_k=0$, \result{ObsHealthy} of the \result{ObsN} systems give stable likelihoods
(Table~\ref{tab:pulsars}). Two independent sets of slices agree within
\result{ObsSeedMaxZ} combined numerical standard errors in $\ln K_i$
and in its change with the kick scale. We combine the two
independent errors in quadrature. The median numerical standard
error in $\ln K_i$ is \result{ObsErrMed}.
Of the systems with stable likelihoods, \result{ObsCeN} come from the common-envelope channel and J0453+1559
from the detached channel. No independent reference exists at timing precision, so
these numbers measure the stability of the estimate and leave its accuracy untested
(Supplemental Material, Sec.~S9). For J1829+2456 the likelihood remains unresolved
(Sec.~\ref{sec:j1829}).

The likelihood rose to the upper edge of the original grid
(Supplemental Material, Sec.~S9). On a wider grid we retain only the systems that pass the convergence criterion
in both sets of slices at $\theta_k=\result{KiAnchor}$. This additional cut
depends on the data. In synthetic catalogs, keeping only converged systems
biased the fit (Supplemental Material, Sec.~S2\,C). The yield
does not account for the cut. We therefore interpret the following product
of \result{KiPrimaryN} densities as a diagnostic of the test model.

\subsection{The binary likelihood}\label{sec:interval}
Figure~\ref{fig:pulsars} (centre) shows how the likelihood of each system changes with
the kick scale, on \result{KiGridN} values over
$\result{KiGridLo}\le\theta_k\le\result{KiGridHi}$. From the lower to the upper endpoint,
$\ln\epsilon_Y$ falls by \result{KiYieldFall}. Over the same range $\ln K_i$
decreases for every binary in the fit, but $\ln(K_i/\epsilon_Y)$ increases
for \result{KiRiseN} of them. The largest increase is \result{KiRiseMax} for
J1757$-$1854. The largest decrease is \result{KiDetFall} for J0453+1559.
B1913+16 and J1756$-$2251 have nearly the same period but markedly
different eccentricities (Table~\ref{tab:pulsars}). The net change in
$\ln(K_i/\epsilon_Y)$ is negative for the more eccentric B1913+16 and
positive for J1756$-$2251. Both curves peak inside the grid.
The likelihood of the sample has a maximum inside the
range (Fig.~\ref{fig:pulsars}, right). With a flat prior on that range the posterior has
mean \result{KiMean} and standard deviation \result{KiSd}, and its \result{KiLevel}\%
equal-tailed interval is
\begin{equation}
 \result{KiLo}\le\theta_k\le\result{KiHi},
 \label{eq:interval}
\end{equation}
and the \result{KiLevelWide}\% interval is \result{KiLoNinety} to \result{KiHiNinety}.
Equation~\eqref{eq:interval} corresponds to core-collapse medians of \result{KiCcLo} to
\result{KiCcHi}\,km\,s$^{-1}$ and electron-capture dispersions of \result{KiEcLo} to
\result{KiEcHi}\,km\,s$^{-1}$. The interval is conditional on the prior and on the test
model, and it does not separate the kicks from the model's other assumptions.

The calibration catalogs used $|\theta_k|\le\result{OptGridMax}$. The entire
interval in Eq.~\eqref{eq:interval} lies above that range. Those tests also
used the original offset proposal and retained unconverged systems.
The coverage of the observed fit is therefore unknown.

Two of the systems needed a refinement of the estimator. In the common-envelope channel
the first neutron star accretes, so its mass changes along a slice, by more than the
mass errors of J1757$-$1854. For that system and for B1913+16 the remnant-mass offset is
therefore drawn at each sample point of the slice (Appendix~\ref{app:lines}).

\subsection{Updating the isolated-pulsar constraint}\label{sec:joint}
We first adopt the reference isolated-pulsar model. We treat the samples as independent at fixed $\theta_k$, with
separate selection functions. In the isolated-pulsar fit we
marginalize over both $\lambda$ and $f_{\rm b}$. We then update the posterior for the kick
scale using the measured orbits and masses of the binaries,
\begin{equation}
 p(\theta_k\mid D_{\rm iso},D_{\rm DNS})
 \propto p(\theta_k\mid D_{\rm iso})
 \prod_{i=1}^{\result{KiPrimaryN}}\frac{K_i(\theta_k)}{\epsilon_Y(\theta_k)} .
 \label{eq:joint}
\end{equation}
Over the range favored by the isolated pulsars, the binary
likelihood rises gently (Fig.~\ref{fig:isolated}, center).
The binaries shift the posterior toward larger kicks with
little change in its width (right). Omitting one binary at
a time gives joint means between \result{JointLooMin} and
\result{JointLooMax}. The modest offset between the separate
fits is sensitive to sample membership and to the selection
of systems with resolved likelihoods.

We group the seven binaries in the timing fit by period and
eccentricity alone, again dividing at $P=1$ day and $e=0.3$ (Fig.~S2 of the
Supplemental Material). Adding these counts to
the isolated pulsars raises the posterior mean of $\theta_k$
from $\result{JointIsoMean}$ to $\result{ZFigClassMean}$ for the
pre-SN1 prior and to $\result{ZFigRangeMean}$--$\result{ZFigLowMean}$
for the three populations evolved from birth. The counts reproduce
the direction of the shift in Fig.~\ref{fig:isolated}.

\emph{Information in the orbital periods.}
Six of the seven binaries in the timing fit have periods
below half a day. Only J0453+1559 lies above this cut
(Table~\ref{tab:pulsars}). At each kick scale the model predicts a
fraction $f(\theta_k)$ of the yield $\epsilon_Y$ below the cut.
Averaging $7f(\theta_k)$ over the isolated-pulsar posterior on
the common prior range gives
an expectation of \result{PeriodReferenceExpected} short orbits.

With the full timing likelihood the joint mean of $\theta_k$
is \result{JointMean}. To hold the counts fixed we divide this
likelihood by $f^6(1-f)$, dropping a constant independent of
$\theta_k$. The joint fit then gives
$\result{PeriodConditionalMean}\pm\result{PeriodConditionalSd}$,
close to the isolated-pulsar mean of \result{JointIsoMean}.
Thus the upward shift depends mainly on how well the model
predicts the relative numbers in the two groups. We chose
the cut after inspecting the sample. Moving it to one day
leaves the membership unchanged and gives a similar result.

The seven systems alone cannot tell us whether our model
produces too few short orbits or underestimates their chance
of entering the fit. We apply no correction for the six
eligible systems we did not analyze or for the unresolved
likelihood of J1829+2456.

\subsection{Dependence on selection and pulsar ages}\label{sec:jointselection}
Larger kicks disrupt more binaries. Even if the properties of the
survivors were independent of the kick scale, the density $K_i$
at each observed orbit would therefore decrease with increasing
kick scale. Since we condition on the number of observed binaries,
we divide each $K_i$ by the yield $\epsilon_Y$ of surviving,
detectable systems [Eq.~\eqref{eq:joint}].

For every isolated-pulsar model in Table~\ref{tab:jointages},
adding the seven binaries raises the inferred kick scale.
Omitting $\epsilon_Y$ reverses the shift in every case.
For the binaries alone, with a flat prior on
$\result{JointAgeGridLo}\le\theta_k\le\result{KiGridHi}$,
the posterior mean of $\theta_k$ then falls from
\result{JointAgeDnsMean} to \result{JointAgeDnsBareMean}.
The corresponding median core-collapse kick speeds differ by a
factor of \result{JointAgeDnsFactor}. This factor depends on the
prior range, since without the normalization the posterior peaks
at the lower boundary.

\begin{table}
\caption{\label{tab:jointages}Posterior mean and standard deviation of
$\theta_k$ for isolated pulsars alone, with the seven binaries, and with
the binaries when we omit the normalization by $\epsilon_Y$. The first row is the reference
fit. The others trace Galactic orbits back to birth
(Appendix~\ref{app:kinage}) with the spin-down ages or with a common
age factor $F$ free. The last three rows change one assumption
in the fit with $F$ free: the beam geometry, or a chance of astrometric
follow-up that grows as $|\boldsymbol\mu|^{1/2}$. All rows use
the same prior on $f_{\rm b}$ as in Sec.~\ref{sec:isolated}. We use flat priors in $\theta_k$, $\lambda$ and, where applicable, $\ln F$. The last
two columns use $\result{JointAgeGridLo}\le\theta_k\le\result{KiGridHi}$, a wider
range than in Sec.~\ref{sec:joint}, which changes the reference values slightly.}
\begin{ruledtabular}
\begin{tabular}{lccc}
Model & Alone & With DNS & No $\epsilon_Y$\\
\hline
Reference & $\result{JointAgeRefIsoMean}\pm\result{JointAgeRefIsoSd}$ & $\result{JointAgeRefMean}\pm\result{JointAgeRefSd}$ & $\result{JointAgeRefBareMean}\pm\result{JointAgeRefBareSd}$\\
Spin-down ages & $\result{JointAgeSpinIsoMean}\pm\result{JointAgeSpinIsoSd}$ & $\result{JointAgeSpinMean}\pm\result{JointAgeSpinSd}$ & $\result{JointAgeSpinBareMean}\pm\result{JointAgeSpinBareSd}$\\
$F$ free & $\result{JointAgeFreeIsoMean}\pm\result{JointAgeFreeIsoSd}$ & $\result{JointAgeFreeMean}\pm\result{JointAgeFreeSd}$ & $\result{JointAgeFreeBareMean}\pm\result{JointAgeFreeBareSd}$\\
\quad beam near spin & $\result{JointAgeLowIsoMean}\pm\result{JointAgeLowIsoSd}$ & $\result{JointAgeLowMean}\pm\result{JointAgeLowSd}$ & $\result{JointAgeLowBareMean}\pm\result{JointAgeLowBareSd}$\\
\quad beam orthogonal & $\result{JointAgeOrthIsoMean}\pm\result{JointAgeOrthIsoSd}$ & $\result{JointAgeOrthMean}\pm\result{JointAgeOrthSd}$ & $\result{JointAgeOrthBareMean}\pm\result{JointAgeOrthBareSd}$\\
\quad follow-up & $\result{JointAgePmIsoMean}\pm\result{JointAgePmIsoSd}$ & $\result{JointAgePmMean}\pm\result{JointAgePmSd}$ & $\result{JointAgePmBareMean}\pm\result{JointAgePmBareSd}$\\
\end{tabular}
\end{ruledtabular}
\end{table}

Our assumptions about the isolated pulsars have a larger effect
on the joint fit. Tracing their Galactic orbits back over their
spin-down ages raises the mean of $\theta_k$ from
\result{JointAgeRefMean} to \result{JointAgeSpinMean}. Allowing
the ages to vary by a common factor $F$ reduces the mean to
\result{JointAgeFreeMean}. If, in addition, pulsars with larger
proper motions are preferentially selected for astrometric
follow-up, the mean falls to \result{JointAgePmMean}.

\subsection{Sensitivity of the kick inference to binary evolution}\label{sec:cescan}
With the reference selection, the seven double neutron stars shift the inferred kick scale
slightly upward and add little to the precision of the
isolated-pulsar constraint (Fig.~\ref{fig:isolated}). The
shift may depend on how much the orbit shrinks during
common-envelope evolution. At fixed masses, the same kick
represents a smaller fraction of the orbital speed in a tighter
binary. The predicted fraction of systems that survive the
second explosion therefore depends on both the kick model and
the preceding orbital evolution.

To assess one source of systematic uncertainty in the kick fit,
we vary a single binary evolution parameter, the efficiency
$\alpha_{\rm CE}$ of envelope ejection between the two supernovae.
We keep the relative abundances of C and W at SN1 and the envelope binding
parameter $\lambda_{\rm env}=\result{ObsLambdaEnv}$ fixed.
For each $(\theta_k,\alpha_{\rm CE})$ we recompute both the
timing likelihood integrals $K_i$ and the yield $\epsilon_Y$
in Eq.~\eqref{eq:joint}, retaining the same isolated-pulsar
likelihood.

\begin{figure*}
\includegraphics[width=\textwidth]{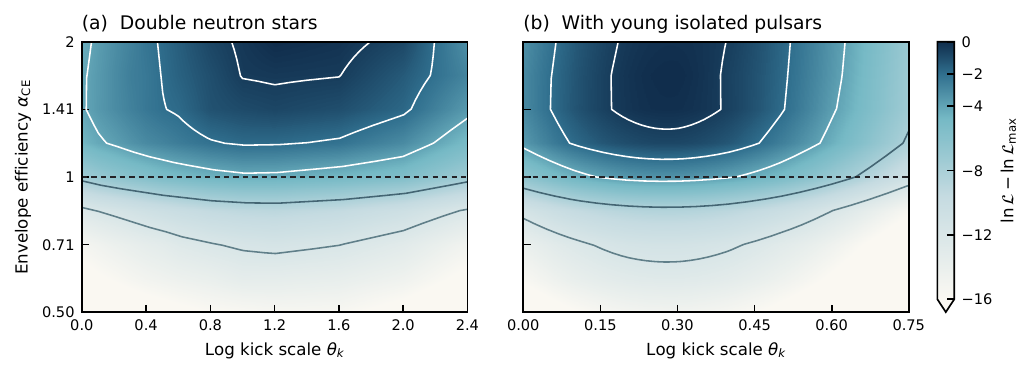}
\caption{\label{fig:ce-surface}Sensitivity of the inferred kick
scale to common-envelope evolution. The left panel shows the
likelihood of the seven double neutron stars. The right panel
adds the isolated-pulsar likelihood marginalized over the
electron-capture parameter $\lambda$ and shows a narrower
range of $\theta_k$. The dashed line marks the fiducial efficiency.
Contours show decreases of $0.5$, $2$, $4$, $8$, and $12$ in
log likelihood from the maximum in each panel. We interpolate
the binary log likelihood linearly in $\theta_k$ and
$\log\alpha_{\rm CE}$.\llmfig}
\end{figure*}

Across the range of efficiencies we consider, the binaries
consistently favor a small upward shift in the kick scale.
The joint likelihood peaks at nearly the same $\theta_k$
for each efficiency (Fig.~\ref{fig:ce-surface},
right). The binary likelihood itself falls steeply toward low
$\alpha_{\rm CE}$ at fixed $\theta_k$ (left). Omitting B1534+12
weakens this trend substantially. With $\lambda_{\rm env}$
fixed, we cannot distinguish a change in ejection efficiency
from a change in the assumed envelope binding energy.

\subsection{Sensitivity to individual binaries}\label{sec:individual}
J0453+1559 sets the upper bound. Without J0453+1559 the posterior mean is
\result{KiNoDetMean}, and \result{KiNoDetEdgeHigh} of the posterior lies within
\result{ObsEdgeMargin} of the upper end of the range. The companion of J0453+1559 has also been
proposed to be a white dwarf~\cite{2019ApJ...886L..20T}, and the system would then not
belong in the sample.

Without J1757$-$1854 the interval is
\result{KiNoOutLo} to \result{KiNoOutHi}, with a mean \result{KiNoOutShift} standard
deviations lower (Fig.~\ref{fig:pulsars}, right). Without J0737$-$3039 the mean is
\result{KiNoDblMean}. Leaving out any one of the other four gives means of
\result{KiLooRestLo} to \result{KiLooRestHi}.

\subsection{An unresolved likelihood}\label{sec:j1829}
J1829+2456 has $P=\result{ObsTailP}$\,d and $e=\result{ObsTailE}$. It resembles the
systems whose second neutron star is thought to have formed in a supernova with a low
kick and little mass loss~\cite{2021MNRAS.500.4620H}. In that interpretation the pre-explosion period
would also be near a day. The \result{ObsGapNearN} synthetic binaries within \result{ObsWindowP} in
$\log_{10}P$ of J1829+2456 all come from the common-envelope channel and have
$e\ge\result{ObsGapNearMinE}$; they were tighter binaries that the kick widened.
Common-envelope systems with $e<\result{ObsGapLowE}$ have
$P\le\result{ObsGapCeMaxP}$\,d, and detached systems have
$P\ge\result{ObsGapDetMinP}$\,d. We varied the common-envelope efficiency to investigate the gap. For $\alpha_{\rm CE}$ from \result{KiProbeAlphaLo} to
\result{KiProbeAlphaHi}, at $\theta_k=0$ and \result{KiAnchor}, no evaluation
converged: each rests on at most \result{KiProbeEssMax} effective slices. These
evaluations set no bound on $\ln K$. The absence of nearby synthetic systems
does not establish that the orbit is inaccessible.

Several changes to the model could affect this comparison. A common envelope followed by
detachment (K2a) has no case BB transfer, and the test model has no such channel. Stable mass
transfer onto the first neutron star (K1) is shut by the stability gate of the updated model, and the slice estimator omits it. Changing the envelope binding parameter from
$\lambda_{\rm env}=\result{ObsLambdaEnv}$ would move the orbits after the common
envelope. A separate possibility is dynamical formation. Ref.~\cite{2019ApJ...880L...8A} places
J1829+2456 among the wide field systems, and argues that the short-period,
high-eccentricity systems are consistent with formation in globular clusters followed by
ejection. Three of our systems are in that group: B1913+16, J0509+3801 and
J1757$-$1854. Cluster simulations produce few merging neutron
star binaries~\cite{2020ApJ...888L..10Y}. In either case a second population needs its
own term in Eq.~\eqref{eq:lnL}, with its own yield and a mixing fraction. The fit above has none. It leaves J1829+2456 out and assigns the other
systems to the model, so Eq.~\eqref{eq:interval} also depends on that assignment, on
the test form of the selection weight and on the single lifetime.

\section{Proper motions of X-ray binaries and binary pulsars}\label{sec:xrb}

The 33 neutron-star X-ray binaries, 15 binary pulsars and
18 black-hole binaries of Dashwood Brown et al.~\cite{DashwoodBrownKicks}
have measured proper motions, systemic radial velocities and distance
estimates. X-ray searches and radio pulsar surveys select different
systems. The period-dependent radio weight of Sec.~\ref{sec:pulsars}
cannot account for discovery and astrometric follow-up across these
samples. We take the members of each sample as given and predict
their velocities at fixed binary measurements. Preferential follow-up
of nearby binaries, for example, could bias the inferred kicks.

\subsection{Three high-mass X-ray binaries}

For GX~301$-$2, Vela~X$-$1 and Cyg~X$-$1~\cite{ZhaoXRB,DashwoodBrownI}, we can isolate the
information that the systemic motion adds to the measured orbit
using Eq.~\eqref{eq:xrbconditional}.
The first two binaries contain neutron stars and the third a
black hole. Table~\ref{tab:xrb} gives the median and central 90\% interval for each
kick speed at two fixed Maxwellian dispersions.

\begin{table}
\caption{\label{tab:xrb}Natal kick speeds in $\mathrm{km\,s^{-1}}$ from
the orbits, Gaia proper motions, parallaxes and systemic radial
velocities of three high-mass X-ray binaries. GX~301$-$2 and
Vela~X$-$1 contain neutron stars and Cyg~X$-$1 contains a black hole.
We give the median and central
90\% interval for two fixed Maxwellian dispersions, taking the
progenitor velocity dispersion to be $8\,\mathrm{km\,s^{-1}}$ per axis.
Section~S10 of the Supplemental Material gives the
measurements and the integration checks.}
\begin{ruledtabular}
\begin{tabular}{lcc}
Binary & $\sigma=80\,\mathrm{km\,s^{-1}}$ & $\sigma=265\,\mathrm{km\,s^{-1}}$\\
\hline
GX~301$-$2 & $\result{XrbGXLowMed}\,[\result{XrbGXLowLo},\result{XrbGXLowHi}]$
 & $\result{XrbGXHighMed}\,[\result{XrbGXHighLo},\result{XrbGXHighHi}]$\\
Vela~X$-$1 & $\result{XrbVelaLowMed}\,[\result{XrbVelaLowLo},\result{XrbVelaLowHi}]$
 & $\result{XrbVelaHighMed}\,[\result{XrbVelaHighLo},\result{XrbVelaHighHi}]$\\
Cyg~X$-$1 & $\result{XrbCygLowMed}\,[\result{XrbCygLowLo},\result{XrbCygLowHi}]$
 & $\result{XrbCygHighMed}\,[\result{XrbCygHighLo},\result{XrbCygHighHi}]$\\
\end{tabular}
\end{ruledtabular}
\end{table}

For Cyg~X$-$1 the two kick models give nearly the same median kick
(Table~\ref{tab:xrb}). For GX~301$-$2 even the two central intervals
are disjoint. Dashwood Brown et al.~\cite{DashwoodBrownI} inferred a
kick above $280\,\mathrm{km\,s^{-1}}$ for GX~301$-$2 from evolutionary
analogues. In our calculation the probability above that speed changes
from \result{XrbTailLow} to \result{XrbTailHigh} between the two columns.
The motion and present orbit alone consequently give no comparable
lower bound under these assumptions.

\subsection{Systemic speeds of the full sample}

For the other binaries the present orbit can differ substantially
from the orbit just after collapse. Dashwood Brown et al.\
\cite{DashwoodBrownI,DashwoodBrownKicks} followed the subsequent
evolution of synthetic binaries to identify possible progenitors.
We instead test how much the observed speeds constrain the kicks
when we allow the period to change and use the present masses as
estimates of the masses just after collapse. This approximation is
particularly uncertain for systems that have transferred mass.

We use the present peculiar speeds and errors of all 66 binaries
in Table~5 of Ref.~\cite{DashwoodBrownKicks}, together with the
mass and period constraints of Refs.~\cite{ZhaoXRB,MataSwift}.
Each speed already incorporates the proper motion, distance and
radial velocity. We use each speed once. For the three binaries in Table~\ref{tab:xrb}
the individual velocity components do not enter this fit separately. We assume isotropic kicks.
For each binary we weight the histories by the likelihood of its
mass and period measurements and normalize these weights over
histories that leave the binary bound (Eq.~\eqref{eq:xrbconditional}).
The Supplemental Material
(Sec.~S10\,A) gives the speed likelihood and the
assumptions about mass loss and orbital evolution.

\begin{figure}[t]
\includegraphics[width=\columnwidth]{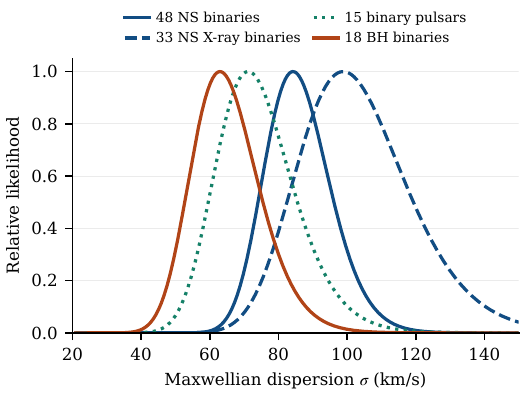}
\caption{\label{fig:binarymotion}Maxwellian kick dispersion inferred
from systemic speeds, with mass and period constraints where available.
The solid blue curve combines the neutron-star (NS) X-ray binaries
(dashed) and binary pulsars (dotted). The orange curve uses only
black-hole (BH) binaries. Each likelihood is relative to its own
maximum. We hold the membership of each sample fixed.
These fits exclude the isolated pulsars and double neutron stars of
Secs.~\ref{sec:isolated} and \ref{sec:pulsars}.
Produced by \texttt{investigations/xrb/plot\_motion.py}.\llmfig}
\end{figure}

For a Maxwellian kick model, the binary pulsars favor a smaller
dispersion than the neutron-star X-ray binaries
(Fig.~\ref{fig:binarymotion}). Their respective posterior medians
are $\result{MotionPsr}$ and $\result{MotionXrb}\,\mathrm{km\,s^{-1}}$
for a prior uniform in $\ln\sigma$ over
$20\leq\sigma/(\mathrm{km\,s^{-1}})\leq600$.
Combining the two neutron-star samples gives a median and central
68\% interval of $\result{MotionNsMed}\,[\result{MotionNsLo},
\result{MotionNsHi}]\,\mathrm{km\,s^{-1}}$. The black holes give
$\result{MotionBhMed}\,[\result{MotionBhLo},\result{MotionBhHi}]
\,\mathrm{km\,s^{-1}}$. Doubling the rms speed of the progenitors
from 40 to $80\,\mathrm{km\,s^{-1}}$ reduces the two medians to
$\result{MotionNsHot}$ and $\result{MotionBhHot}\,\mathrm{km\,s^{-1}}$.
Progenitor motion can thus account for much of the inferred recoil.

For comparison with Ref.~\cite{DashwoodBrownKicks} we also fit a
gamma distribution separately to neutron stars and black holes. At maximum likelihood the mean
kick speeds are $\result{MotionNsGamma}$ for neutron stars and
$\result{MotionBhGamma}\,\mathrm{km\,s^{-1}}$ for black holes.
Dashwood Brown et al. report $141^{+21}_{-19}$ and
$102^{+27}_{-26}\,\mathrm{km\,s^{-1}}$, respectively. Our mean speeds lie within the intervals quoted by Dashwood Brown et
al., although the shapes differ.
We obtain shape parameters $\result{MotionNsShape}$ and
$\result{MotionBhShape}$, compared with their 1.33 and 1.03.
Both calculations use the same systemic speeds.

\subsection{A common kick scale for neutron stars}

We fit the two kick components of Sec.~\ref{sec:isolated} to the
33 neutron-star X-ray binaries and 15 binary pulsars, integrating
over the fraction of slow kicks before disruption. The likelihood
has two maxima, at $\theta_k=\result{MotionLeft}$ and
$\result{MotionRight}$. Adding the proper motions of
\result{IsoN} young isolated pulsars gives a median
$\theta_k=\result{MotionIso}$ for a uniform prior on $[-2.4,2.4]$.

The orbits and masses of the \result{KiPrimaryN} double neutron
stars restrict the comparison to their grid
$\result{KiGridLo}\leq\theta_k\leq\result{KiGridHi}$.
On this interval the isolated pulsars and double neutron stars
alone give a median $\theta_k=\result{MotionPulsars}$.
Adding the systemic speeds of the 48 neutron-star binaries moves
the median to $\result{MotionJointMed}$, with central 68\% interval
$[\result{MotionJointLo},\result{MotionJointHi}]$.
Doubling the rms progenitor speed in the systemic velocity model
gives $\result{MotionJointHot}$. Thus even the direction of the
shift depends on the assumed progenitor motion.

\section{Discussion}\label{sec:disc}

\subsection{Small kicks and the survival of binaries}

Mass transfer to a companion can strip a star of much of its
envelope before core collapse. If the natal kick depends on the
mass ejected in the supernova, these stripped stars could impart
particularly small kicks~\cite{Bray2016Kicks,2017ApJ...846..170T,2020MNRAS.499.3214M}.
Even if all neutron stars receive kicks drawn from the same
distribution, we would preferentially find those with small
kicks in binaries, since large kicks more often disrupt them.

For example, the nearly circular orbit of J0737$-$3039 is
consistent with a small kick in the second
supernova~\cite{2017ApJ...846..170T}. Yet our model predicts a
larger proportion of systems like J0737$-$3039 among observable
double neutron stars at the largest kick scale we tested than at
the smallest. Over this range the density per progenitor falls at
every measured orbit. For \result{KiRiseN} of the \result{KiPrimaryN}
binaries, including J0737$-$3039, it falls more slowly than the
yield of observable double neutron stars (Fig.~\ref{fig:pulsars}).

Wide binaries are particularly sensitive to the frequency of
small kicks. In the model of Shariat et al.~\cite{Shariat2026Concordance},
the minority of neutron stars born with small kicks accounts for
most of the wide neutron star binaries identified by \textit{Gaia}. Disberg et
al.~\cite{Disberg2026BinaryKicks} found that a prescription
calibrated on young isolated pulsars reproduced many properties
of the \textit{Gaia} systems, while double neutron stars favored
smaller kicks. In our fits a single factor multiplies the kick speeds for
both core-collapse and electron-capture supernovae, so we cannot
infer their kick scales independently.

Following Disberg and Mandel~\cite{2025ApJ...989L...8D}, we use
the present velocities of young isolated pulsars to estimate
their birth velocities in our reference calculation. The fastest
pulsars can leave the region surveyed for radio emission. Allowing
for vertical motion at constant magnetic field increases the
inferred median core-collapse kick by \result{SelIncrease}\%
(Table~\ref{tab:agefit}), though preferential astrometric follow-up
of bright pulsars can bias this estimate high in simulated surveys
(Fig.~\ref{fig:distancebias}).

\subsection{Binary evolution and the abundance of short orbits}

Six of the seven binaries in our timing sample have periods below
half a day. Our reference model, with kicks inferred from isolated
pulsars, predicts \result{PeriodReferenceExpected} on average.
Larger kicks preferentially disrupt wide binaries and bring the
predicted fraction of short orbits closer to what we observe.
Holding the numbers of short and wide binaries fixed nearly
eliminates the shift in the mean kick scale when we add the
measured orbits and masses to the isolated pulsars
(Sec.~\ref{sec:joint}). We chose the half-day division after
inspecting the sample.

Chattaraj et al.~\cite{2026ApJ...997...52C}
showed how the evolutionary state of the donor at common-envelope
onset can produce two groups of orbital periods. After the
explosion, a short period makes relativistic periastron advance
easier to measure and can favor inclusion in a timing
sample~\cite{Drummond2026RadioSelection}. The period distribution
of binaries for which timing has yet to yield both masses would
help distinguish these possibilities.

Even for binaries with nearly identical periods, the masses
and eccentricities can lead to quite different inferences.
For example, as we increase the kick scale from the lower to
the upper end of our grid, the likelihood decreases for B1913+16
and increases for the less eccentric J1756$-$2251
(Fig.~\ref{fig:pulsars}). Grichener et
al.~\cite{Grichener2026Eccentricity} showed that even for small
kicks a nonmonotonic relation between progenitor and remnant mass
can produce a deficit of intermediate eccentricities. The observed
masses and eccentricities at a given period can thus constrain
both the mass lost and the kick imparted in the second explosion.

\subsection{Inferring natal kicks from individual binaries and populations}
\label{sec:kickmethods}

The agreement in Fig.~\ref{fig:dart} tests a particularly simple
limit of the reconstruction. With the pre-explosion binary and
remnant mass fixed, we can predict the kick speed distribution
analytically for an exactly known final orbit
[Eq.~\eqref{eq:kickspeed}]. Both our quadrature and
\texttt{dart\_board}~\cite{2018ApJS..237....1A} recover the two
predicted peaks when we include measurement errors.
The relative frequency of different pre-explosion orbits
remains a separate physical question. In a double neutron star
the first kick can determine whether the companion transfers
mass, changing both the orbital speed and the mass available
for ejection at the second explosion.

One way to constrain the kicks that disrupt binaries is to
include isolated pulsars in the fit. Igoshev et
al.~\cite{Igoshev2021Combined} combined the proper motions and
parallaxes of young pulsars and Be X-ray binaries. Valli et
al.~\cite{Valli2025Polar} propose that the orbits of Be X-ray
binaries may provide information about the directions of
natal kicks. Shariat et
al.~\cite{Shariat2026Concordance} fit isolated pulsars, Be X-ray
binaries and wide binaries together, applying the \textit{Gaia}
astrometric selection function to surviving wide binaries.
In our joint fit to isolated pulsars and double neutron
stars, disruption affects both samples. A neutron star retained in a binary is
absent from the isolated sample, while one released by disruption
can contribute to the observed proper motions.

For Galactic double neutron stars, Chattopadhyay et
al.~\cite{Chattopadhyay2020DNS} modeled radio surveys of
synthetic pulsars. Sgalletta et al.~\cite{Sgalletta_2023}
evaluated the likelihood of the orbital period, eccentricity,
spin period and spin derivative using a radio-selected
population. Our radio weight depends only on orbital period.
We integrate over the histories of both explosions consistent
with the two masses and the orbit within their timing errors.
For each kick distribution we also calculate the fraction of
progenitors that produce visible double neutron stars under
the same assumptions about stellar evolution and selection.

With the simplified model of Sec.~\ref{sec:timingmodel} we
can vary the common-envelope efficiency in both calculations.
At fixed envelope binding the seven binaries disfavor low
efficiencies, a preference that weakens substantially without
B1534+12. Yet the kick scale preferred by the joint fit changes
little over the same range of efficiencies
(Fig.~\ref{fig:ce-surface}).

\subsection{What a simplified model can test}
\label{sec:scopebinary}

The same kick can disrupt a wide binary and leave a close
binary bound. Inferring the distribution of kicks therefore
requires a distribution of orbital speeds just before collapse.
Recent analyses differ in how they obtain it.
Shariat et al.~\cite{Shariat2026Concordance} fit separate
distributions of pre-supernova periods and helium star masses
for the \textit{Gaia} and Be X-ray binaries along with a common
kick distribution. The work of Disberg et al.~\cite{Disberg2026BinaryKicks}
exemplifies the complementary approach of forward population
synthesis. They use extensive \textsc{compas} simulations to
compare several binary populations with observations.
Qualitative comparisons in the period--eccentricity plane,
for example, help identify where additional physics may
be needed.

In our timing analysis we supply the population just before
the first explosion and predict the population just before
the second. This choice couples the two explosions.
A change in the first kick can move a binary from the detached
channel into a common envelope and hence change the orbital
speed against which we measure the second kick.
The simplified model of Sec.~\ref{sec:timingmodel} retains
this coupling each time we vary the kick distribution.

The observational selection can be modeled independently of
this choice of progenitor population.
Drummond et al.~\cite{Drummond2026RadioSelection} distinguish
the probability of discovering a radio pulsar from that of
measuring the masses by timing. Our period weight leaves the
second probability unspecified, limiting how well we can predict
which binaries enter the sample. We can nevertheless test
whether we recover the likelihood for a specified model.
For synthetic binaries we can hold the stellar evolution and
selection fixed and compare two independent ways of counting
the same histories. One follows the binaries forward from
their progenitors. The other imposes the measured eccentricity
and integrates over the histories that can produce it
(Appendix~\ref{app:validation}).
With a more complete account of selection, we could eventually
test whether the observed binaries favor unusually
small kicks or kicks preferentially directed along the stellar
spin axis~\cite{Valli2025Polar,Disberg2026BinaryKicks,Shariat2026Concordance}.

\subsection{Natal kicks of neutron stars and black holes}

Dashwood Brown et al.~\cite{DashwoodBrownI,DashwoodBrownKicks}
found no significant difference between the kick distributions
they inferred for neutron stars and black holes. For the
X-ray binaries this comparison depends on which systems survive
the supernova and subsequently accrete enough material to be
detected in X-rays. Even for identical natal kick distributions
the fraction satisfying both requirements can differ for neutron
stars and black holes.

Without a model for X-ray selection and astrometric follow-up,
we take the observed X-ray binaries and binary pulsars as given.
For each binary we predict its systemic speed by averaging over
histories consistent with the available mass and orbital
measurements (Sec.~\ref{sec:xrb}). This calculation makes no use
of the relative numbers of different systems. At fixed binary
properties we assume the probability of inclusion in the sample
is independent of velocity and height above the Galactic plane.
We therefore cannot tell how much the different sky coverage
of X-ray and radio surveys affects the comparison.

Using the same systemic speeds as Dashwood Brown et
al.~\cite{DashwoodBrownKicks}, we recover mean kicks for neutron
stars and black holes within their quoted intervals, although the
shapes of the fitted distributions differ. The motion we observe
combines the velocity of the progenitor with the recoil at collapse.
In our comparison of three high-mass X-ray binaries, support for
the largest kick dispersion we tested falls sharply if we omit
GX~301$-$2 or increase the assumed dispersion of progenitor
velocities (Supplemental Material, Sec.~S10).

\section{Conclusions}\label{sec:conclude}

We have developed a method for inferring the distribution of
natal kicks from the measured orbits and masses of double neutron
stars. At pulsar timing precision, few binaries in a forward
simulation fall within the measurement uncertainties. Working backwards from the final
orbit, we determine the separation required at the second
supernova for each possible orbital phase. We can then solve
for the initial separations that lead to the observed binary,
allowing for both explosions, intervening mass transfer and
subsequent orbital decay.

For each kick model we need both the density $K_i$ at the measured
orbit and the fraction $\epsilon_Y$ of progenitors that enter the
observed sample. For the synthetic binary that evolved through a
common envelope, the two collapse prescriptions predict quite
different dependences of $K_i$ and $\epsilon_Y$ on the kick
scale, yet nearly the same dependence of $K_i/\epsilon_Y$ (Fig.~\ref{fig:collapse}). For some of the Galactic
binaries the yield falls faster than the density at the measured
orbit. Even a binary that received a small kick can then favor
a larger population kick scale.

The nearly circular orbit of the double pulsar J0737$-$3039
is consistent with a small kick in the second
supernova~\cite{2017ApJ...846..170T}. At the largest kick scale
we tested, our model produces fewer binaries like J0737$-$3039
per progenitor than at the smallest. Because larger kicks
preferentially disrupt wide binaries, the total yield of observable
double neutron stars falls even more sharply. Systems like
J0737$-$3039 thus make up a larger fraction of the surviving
binaries we expect to observe
(Fig.~\ref{fig:pulsars}).

In our simplified model, adding seven double neutron stars to
the isolated pulsars raises the inferred median kick speed for
core-collapse supernovae from about \result{JointAgeIsoKick}
to \result{JointAgeJointKick}\,km\,s$^{-1}$. If we omit the
normalization for binary survival and detection, adding the
same seven systems instead lowers it to about
\result{JointAgeBareKick}\,km\,s$^{-1}$.
The seven binaries add little precision. Most of the upward shift
comes from the abundance of short orbits in the timing sample.
We find the same reversal for every model of pulsar ages and
survey selection we tested (Table~\ref{tab:jointages}). Varying
these assumptions has a larger effect on the inferred kick scale
than adding the binaries.

This proof-of-concept calculation extends the analysis of
synthetic populations in \PaperI{}~\cite{AdSnPopsynP1InPrep}
to observed pulsars. We account for the strong selection
imposed by disruption at either explosion and model how long
surviving binaries remain visible.

Like \texttt{dart\_board}~\cite{2018ApJS..237....1A,2021ApJ...914L..32A}
and recent reconstructions of individual binaries~\cite{2023ApJ...950..181W,Steinle_2026},
we use the observations to restrict the possible progenitors.
When posterior samples adequately cover the histories favored
by two kick models, reweighting these samples gives their relative
evidences. We evaluate $K_i$ in the population likelihood of
\PaperI{}~\cite{AdSnPopsynP1InPrep} directly by quadrature along
the measured orbital constraint and importance sampling over the
remaining variables. For fixed binary evolution assumptions we
reuse the same histories at many kick scales and compute the
yield once per scale for systems with the same selection.

For synthetic binaries with broader measurement uncertainties,
our converged estimates agree with direct forward simulation.
At pulsar timing precision, our forward simulations produce too
few binaries within the measurement errors to provide an
independent benchmark. By integrating over histories consistent
with each measured orbit, we obtain reproducible likelihoods for
seven of the eight Galactic double neutron stars we analyzed.
We omit one binary pulsar, J1829+2456, from the fit because we
could not estimate its likelihood to the required accuracy
in our simplified binary evolution model (see Sec.~\ref{sec:j1829}).

The binary fraction at birth affects the relative contributions
of single stars, merger products and disrupted binaries to the isolated
sample. We allow this fraction to vary across population models
but assume it is independent of primary mass. Higher multiples
and companions outside the modeled period range could change
the fraction of systems that merge or disrupt.
The conditional likelihood of the double neutron stars in
Eq.~\eqref{eq:joint} uses no absolute binary counts.

Our timing model (Sec.~\ref{sec:timingmodel}) uses a scaled helium-star radius
even for hydrogen-rich donors and a constant envelope binding
parameter. We retain only two formation channels and assume
a circular orbit before the second explosion even in detached
binaries. Our radio selection depends only on orbital period
and omits the probability of measuring both masses.

With a larger sample and more realistic models of binary evolution
and selection, we could test whether kicks preferentially follow
the stellar spin axis~\cite{ns-polarkicks-rateimplications-Postnov2007,Valli2025Polar}
and whether their speeds require a distinct low-velocity
component~\cite{2018MNRAS.481.4009V,Igoshev2021Combined,2025ApJ...989L...8D,Shariat2026Concordance}.
We could also ask how the kick speed depends on the core mass,
the mass ejected, the companion mass or the orbital separation
just before collapse.
Correlations with progenitor structure and ejected mass have long
been proposed on physical grounds~\cite{Bray2016Kicks,Bray2018,2020MNRAS.499.3214M},
though the observational evidence remains ambiguous~\cite{Richards2023Multiple,Disberg2026BinaryKicks,DashwoodBrownKicks}.
For example, the peculiar speeds of binaries correlate with their
masses and periods~\cite{ZhaoXRB}. To infer how much of this
correlation originates in the explosion we need to predict both
which binaries survive and which of the survivors we observe.

\begin{acknowledgments}
ROS acknowledges support from NSF PHY 2012057, 2309172 and 2206321.
We thank Research Computing at the Rochester Institute of Technology
for providing computational resources on the SPORC cluster and
support for these calculations~\cite{RITResearchComputing}.
This work has made use of data from the European Space Agency mission
\textit{Gaia}, processed by the Gaia Data Processing and Analysis
Consortium (DPAC). Funding for the DPAC has been provided by national
institutions, in particular the institutions participating in the Gaia
Multilateral Agreement.
\end{acknowledgments}

\appendix

\section{Pulsar selection, spin evolution and orbital decay}\label{app:observed}

\subsection{Ages and vertical motion of isolated pulsars}\label{app:spin}

For spin period $P_s$ and derivative $\dot P_s$ we use the
characteristic age $\tau_{\rm sd}=P_s/(2\dot P_s)$. We treat both
measurements as exact. At birth we take independent normal
distributions for $\log_{10}(P_0/{\rm s})$ and
$\log_{10}(B_0/{\rm G})$ with means $-1.04$ and $12.44$
and standard deviations $0.53$ and $0.44$, respectively,
following the radio pulsars associated with supernova remnants
in Ref.~\cite{Igoshev_2022}. We assume a steady birth rate
and spins independent of birth velocity.

For dipole braking the torque coefficient $C=P_s\dot P_s$
satisfies $C/{\rm s}=[B/(3.2\times10^{19}\,{\rm G})]^2$.
If $B=B_0\exp(-t/T_B)$, integrating the torque gives
\begin{align}
 u&=\tau_{\rm sd}[1-(P_0/P_s)^2],\qquad r=1+2u/T_B,\\
 t&=(T_B/2)\ln r,\qquad C_0=r C .
\end{align}
Here $C_0$ is the initial torque coefficient and $u$ is the
constant-field age. At fixed $P_0$ the absolute Jacobian from
$(P_s,\dot P_s)$ to $(t,C_0)$ is $P_s/\dot P_s$.
For a birth-period density $f$ per unit period and field density
$g$ per unit $\log_{10}(B_0/{\rm G})$, we therefore integrate
over $0<P_0<P_s$ with density proportional to
\begin{equation}
 f(P_0)\,g\!\left(\log_{10}[B\sqrt r/{\rm G}]\right)/r .
\end{equation}
The factor $1/r$ converts the logarithmic field density to a
density per unit $C_0$, up to a constant at fixed measured spin.
For a constant field only the truncation of $f$ remains.
A decaying field implies a larger torque in the past.
For the same measured spin and birth period the pulsar is
therefore younger and has less time to reach its present height.
At $T_B=1$ Myr the isolated likelihood peaks at the upper bound
$\lambda=3$. The apparent preference for much larger kicks in this case
depends on the allowed electron-capture contribution. It also depends on the thin birth
layer. With 5\% of births in a 300 pc layer, the Galactic orbit
calculation of Appendix~\ref{app:kinage} gives
$\theta_k=\result{KinDecayOneMean}\pm\result{KinDecayOneSd}$. The motions
disfavor this decay time, lowering the log evidence by
\result{KinDecayOneLoss} relative to a constant field.
We exclude this case from Table~\ref{tab:agefit}.

We assume a Gaussian birth height $z_0$ of dispersion 50 pc
about the plane, a Sun 20 pc above it, and a harmonic vertical
oscillation of period 84 Myr. For distance $D$, latitude $b$,
vertical birth velocity $v_{z0}$ and angular frequency $\nu$,
\begin{align}
 D\sin b+20\,{\rm pc}&=z_0\cos\nu t+(v_{z0}/\nu)\sin\nu t,\\
 v_z&=v_{z0}\cos\nu t-\nu z_0\sin\nu t .
\end{align}
We retain the radial density and assume phase mixing in the
plane. We replace the reference exponential height density
in the distance integral by the density implied by this map.
At fixed speed $v$, averaging over isotropic directions
convolves the distribution of $z_0\cos\nu t$ with a uniform
density of half-width $v|\sin\nu t|/\nu$. This gives the
height factor in the denominator of Eq.~\eqref{eq:pmcondition}.
In the numerator we use the same age, distance and velocity
distribution and project the evolved velocity onto the sky.

\begin{figure*}
\includegraphics[width=\textwidth]{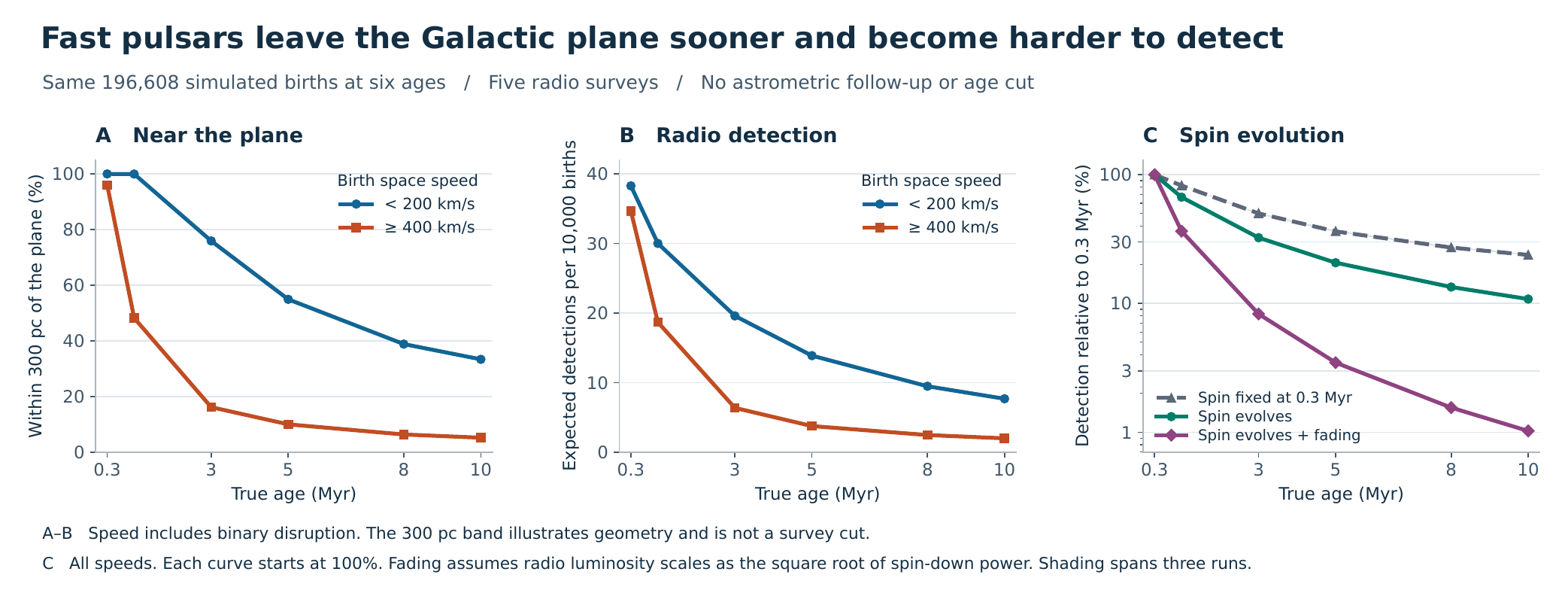}
\caption{\label{fig:ageradio}Simulated isolated pulsars followed
at six true ages with constant magnetic fields. Left, fraction
within 300 pc of the plane for two ranges of birth space speed,
including orbital motion for released stars. Center, expected
detections per 10,000 births in each speed range, with evolving
spins and fixed radio luminosities. Right, detection probability
for all speeds relative to its value at 0.3 Myr, holding the spin
fixed at that age (dashed), evolving the spin (circles) and also
scaling radio luminosity as $\dot E^{1/2}$ (diamonds).
Shading spans three realizations. No cut on characteristic age
or astrometric follow-up enters these curves.\llmfig}
\end{figure*}

\subsection{Radio discovery and follow-up}

Figure~\ref{fig:ageradio} follows the same births at each age
for $\theta_k=0.2$ and $\lambda=0$. We impose a minimum simulated
birth period of 3 ms. We combine the sky coverage and sensitivity
of five surveys, including propagation losses and pulse broadening.
We evaluate the probability of at least one discovery as
$1-\prod_j(1-p_j)$, where $p_j$ includes the footprint, coverage
and signal-to-noise threshold of survey $j$. This assumes
independent coverage where the surveys overlap.
Spin evolution changes the beaming fraction, radio activity and
pulse width. We also test multiplying each radio luminosity by
$[\dot E/(10^{33}\,{\rm erg\,s}^{-1})]^{1/2}$, motivated by
Ref.~\cite{2006ApJ...643..332F}, where
$\dot E=4\pi^2 I\dot P_s/P_s^3$ and $I=10^{45}\,{\rm g\,cm^2}$.
At 10 Myr the model with fixed luminosities predicts
\result{SelDetectFast} detections per 10,000 fast pulsars and
\result{SelDetectSlow} per 10,000 slow pulsars. The 300 pc
band illustrates the displacement and does not enter the survey
selection.

We first simulate proper motions at the observed positions
and distance measurements under the constant-field model. At
$\theta_k=0.20$ and $0.55$ the mean recovered scales agree
with the inputs to within twice the sampling error of the mean for
the full sample. This test assumes the same conditional
distribution in generation and inference.

In a separate test we hold the measured spins fixed, simulate
positions and motions and require radio discovery, declination
above $-20^\circ$ and gated flux density above 3.2 mJy.
We then simulate parallax, dispersion-measure distance and
proper-motion measurements. For these bright targets a large
trial distance requires a correspondingly high radio luminosity.
At fixed proper motion, that same distance implies a large
transverse speed.

We isolate the effect of this correlation by repeating the
constant-field fit on the same simulated catalogs. At each
trial distance $D$ we calculate
\begin{equation}
 S_i(D)=\left\langle p_{\rm det}(D,m) A_i(D,m)\right\rangle_m ,
 \label{eq:distancevisibility}
\end{equation}
where $p_{\rm det}$ is the probability of at least one discovery
and $A_i$ imposes the targeting cuts. We average over the
luminosity, spectral index, pulse width and scattering $m$ at
fixed sky position, spin and distance. The same
pulsar properties enter discovery and targeting. We multiply
the distance integrand by $S_i(D)$ in both the numerator and
denominator of Eq.~\eqref{eq:pmcondition}. Separately we
replace the radial density in the fit by the one used to draw
the simulated positions. The surface density at Galactocentric
radius $R$ changes from $R^{1.9}\exp[-R/(1.7\,{\rm kpc})]$
to $R^{3.51}\exp[-7.89R/(8.5\,{\rm kpc})]$, up to normalization.
The corresponding solar radii are 8.122 and 8.5 kpc.

\begin{figure*}[t]
\includegraphics[width=\textwidth]{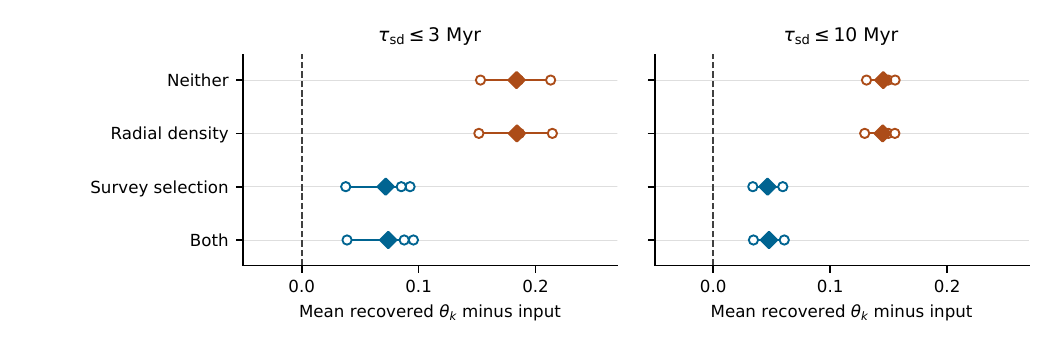}
\caption{\label{fig:distancebias}Mean posterior estimate of
$\theta_k$ minus its input value of 0.20 in simulated
bright-target catalogs. The columns impose the same two
characteristic-age cuts as Fig.~\ref{fig:agepost}. From top
to bottom we change neither assumption in the constant-field fit,
match the radial density alone, include the distance-dependent
survey and targeting probability alone, or make both changes.
Open circles give averages over 32 catalogs drawn from each of
three independent simulated populations. Diamonds average all
three populations. Horizontal lines span the three means.
The dashed vertical line marks recovery of the input.\llmfig}
\end{figure*}

Figure~\ref{fig:distancebias} shows that weighting trial distances
by the probability of inclusion reduces the bias in each
simulated population. Matching the radial density alone has
little effect. After refining the broadest posteriors, increasing
the integration resolution changes the fitted log scales by
less than 0.01 rms in our repeat sample. The mean residual
bias remains positive at both age cuts. We know how these simulated targets were chosen. We lack
the corresponding record for the observed astrometric sample,
so we do not apply these weights to Fig.~\ref{fig:agepost}.

\subsection{Systematic uncertainty from pulsar ages and selection}\label{app:kinage}

Of two pulsars born in the Galactic plane and now at the same
height, the younger generally needs a larger vertical speed. We follow
pulsar orbits back to birth in a Galactic potential to test how
the assumed ages affect the kick scale. We also vary the birth
heights, beam geometry and selection for astrometric follow-up.

\emph{Conditional likelihood.} We predict the proper motion
given the sky position, catalog dispersion-measure distance,
$P_s$, $\dot P_s$, parallax and measured flux density at
1.4 GHz. J0633+1746 lacks this flux measurement, so we omit
the flux factor for that pulsar. Only selection on the
quantities held fixed cancels in Eq.~\eqref{eq:pmcondition}.
For example, a cut on this same flux density cancels, but a
preference for large proper motions would remain.
All the measured proper motions exceed three standard errors.
We have no record establishing a common significance cut and
impose none.

We integrate over distance, birth period and present velocity.
For dipole braking at constant field the birth period sets the age $u$
of Appendix~\ref{app:spin}, which we call the spin-down age. We follow
each orbit backwards for that time.
We weight the birthplace by its density and the peculiar
velocity there by its birth distribution. We include a Gaussian
progenitor velocity with dispersion 10~km\,s$^{-1}$ per component.
A Hernquist bulge, Miyamoto--Nagai disk and NFW halo contribute
5, 60 and 35 percent of the squared circular speed at the Sun.
We retain the reference fit's flat priors on the log kick scale
$\theta_k$ and the log multiplier $\lambda$ for the odds of
electron capture. We also integrate over the same $f_{\rm b}$
as in Sec.~\ref{sec:isolated}.
We use the birth periods of Ref.~\cite{Igoshev_2022} and the
luminosity model of Ref.~\cite{2006ApJ...643..332F}.
Births follow an exponential layer of scale height 50 pc,
with 5\% in a layer of 300 pc. We added the second layer
because J0922+0638 would otherwise need a vertical speed
of about 1400 km\,s$^{-1}$ to reach its present height within
its characteristic age.

With these ages the \result{IsoN} pulsars give
$\theta_k=\result{KinFixedMean}\pm\result{KinFixedSd}$, compared
with $\result{IsoMean}\pm\result{IsoSd}$ in the reference fit.
Setting every age to zero returns $\result{KinStaticMean}$, so
most of the difference comes from the motion since birth.

\begin{figure*}[t]
\includegraphics[width=\textwidth]{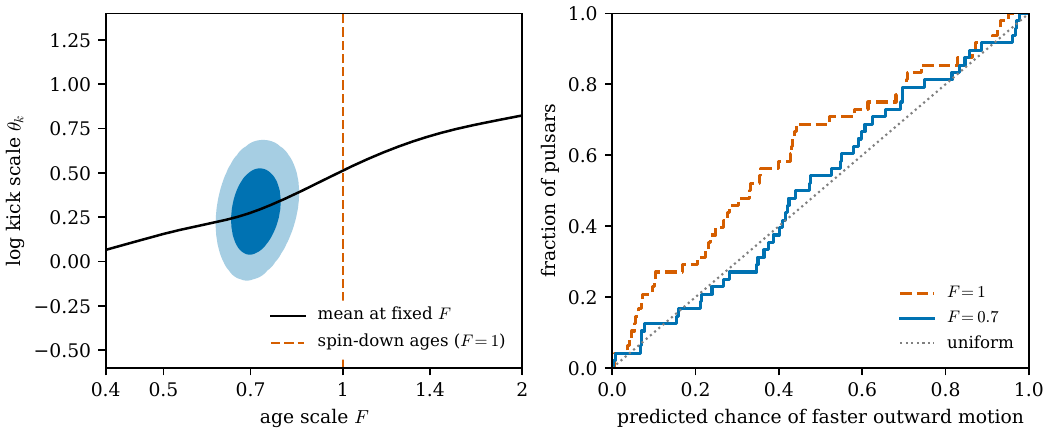}
\caption{\label{fig:kinage}Ages and motions of the
\result{IsoN} isolated pulsars. Left, joint posterior of the log
kick scale and the factor $F$ multiplying all spin-down ages, with
68\% and 95\% regions. The solid line is the mean $\theta_k$ at
fixed $F$. The dashed line marks unmodified spin-down ages. Right,
cumulative distribution of the predicted probability of a larger
proper motion away from the plane than observed, for $F=1$ with
$\theta_k=0.5$ and for $F=0.7$ with $\theta_k=0.3$. The dotted
diagonal shows a uniform distribution for comparison.\llmfig}
\end{figure*}

\emph{An age factor.} Even at this larger kick scale, the model
predicts slower motion away from the Galactic plane than we observe
(Fig.~\ref{fig:kinage}, right). Motivated by this discrepancy, we
multiply the spin-down ages by a common
factor $F$, leaving the distribution of birth periods unchanged. We take a flat prior in $\ln F$ for $F$ between 0.4 and 2,
and fit $F$ and $\theta_k$ together (Fig.~\ref{fig:kinage}, left).
We find $F=\result{KinScaleMed}$, with a 68\% interval from
\result{KinScaleLo} to \result{KinScaleHi}, and
$\theta_k=\result{KinFreeMean}\pm\result{KinFreeSd}$. The interval describes
the fit at fixed population assumptions. Relative to $F=1$,
the gain in log evidence is \result{KinScalePeak} at the best
fixed $F$ and \result{KinScaleGain} after averaging over its
prior. We chose to fit $F$ after seeing these data. The mock tests
and held-out comparisons in this appendix fix $f_{\rm b}=0.8$.
In \result{KinMockSets}
sets of \result{KinMockN} simulated catalogs with $F=1$ and otherwise
correct assumptions, the averaged gain exceeds \result{KinGainNull} in at most
2.5\% of the catalogs in any set. With an unmodified torque but other
assumptions wrong it can reach \result{KinGainWrong}. The gain therefore
argues against the baseline model as a whole, without showing that the
ages are the cause.
Omitting J0922+0638 or J0633+1746 in turn gives means of
\result{KinNoHigh} and \result{KinNoFlux} for $\theta_k$.

For each pulsar we project the proper motion onto the direction
of increasing $|b|$ and predict the fraction of measurements
that would exceed the observed component (Fig.~\ref{fig:kinage}, right).
Small fractions are more common for $F=1$ than for $F=0.7$.
The nominal Kolmogorov-Smirnov probability is \result{KinDirOne} for
$F=1$ and \result{KinDirShort} for $F=0.7$. We set the kick scales and
the distribution of $(\lambda,f_{\rm b})$ using these same motions and chose
the comparison after seeing the data. We use these probabilities
to describe the residuals. We have not calibrated the distribution
of the statistic after fitting.

\emph{Interpretation.} These data do not identify the origin of $F$.
For example, a torque coefficient
$P_s\dot P_s\propto t^{F-1}$ gives the age $Fu$ upon integration
from birth. For $0<F<1$ this idealization is singular but
integrable at birth. A constant braking index of 4 gives a
log evidence gain of \result{KinNFourGain} over $F=1$, close
to that at the best fixed $F$, with
$\theta_k=\result{KinNFourMean}\pm\result{KinNFourSd}$. Field decay
with $T_B=10$ Myr gives \result{KinDecayTenGain} and
$\result{KinDecayTenMean}\pm\result{KinDecayTenSd}$. Other errors can
also move $F$ from one. In one set of simulations with an unmodified
torque, but the wrong birth periods and five other errors, the median
fitted $F$ is \result{KinWorldNineScale}. We therefore treat it as an empirical
correction to this model. It is neither a measured braking index nor
a field decay time. Independent ages would help resolve this ambiguity.
Published comparisons
of kinematic and characteristic
ages~\cite{2013MNRAS.430.2281N,Igoshev2019Ages} also rely on
proper motions. Ref.~\cite{Igoshev2019Ages} found that the two ages
agree in general, with a field decay time of at least 8 Myr.

The birth layer also matters. Field decay with $T_B=3$ Myr changes the
log evidence by \result{KinDecayThreeGain} relative to $F=1$, so the
motions disfavor decay this fast. It gives
$\theta_k=\result{KinDecayThreeMean}\pm\result{KinDecayThreeSd}$, and
$\result{KinThinThreeMean}\pm\result{KinThinThreeSd}$ without the
300 pc layer. Table~\ref{tab:agefit} gives
$\result{SelFastAllMean}\pm\result{SelFastAllSd}$ for this decay time,
with a single Gaussian layer, harmonic vertical motion and a different
distribution of birth fields. The decay fits in this subsection
take $\log_{10}(B_0/{\rm G})$ to be normal with mean 12.65 and standard
deviation 0.55.

The birth fraction matters more in one extreme case. With
$T_B=1$ Myr and no 300 pc layer, the kick posterior has two
peaks. The probability above the minimum between them is
\result{KinUpperFixed}\% for $f_{\rm b}=0.8$,
\result{KinUpperMain}\% with our adopted prior and
\result{KinUpperWide}\% with a uniform prior. With the adopted
prior this model loses \result{KinThinLoss} in log evidence
relative to the constant-field model with both layers and $F=1$.

\emph{Pulsars without parallaxes.} We repeated the comparison for
\result{KinHeldN} other young pulsars with proper motions but no
parallax. We fixed the sample, model and decision rule before fitting
their motions, which are public. The fit also
varies the scale of the dispersion-measure distances and
a preference for publishing significant motions. In simulations of
this sample the log evidence for $F=0.7$ over $F=1$ exceeds 2 in
\result{KinHeldPower}\% of catalogs if $F=0.7$, and in
\result{KinHeldFalse}\% if $F=1$. The observed value is
$\result{KinHeldGain}$. It ranges from $\result{KinHeldLow}$ to
$\result{KinHeldHigh}$ in six fits with other assumptions about birth,
beaming and measurement errors. To estimate the influence of individual
pulsars we subtract the three most negative contributions to the
difference in posterior mean log likelihoods from the log evidence
ratio. This gives about $\result{KinHeldDrop}$ without refitting
the remaining sample. The same
model gives $+\result{KinHeldRef}$ for the \result{IsoN} pulsars, so the
added freedom does not explain the difference.

The two samples do not establish different age factors.
Fitted alone, these pulsars give a median $F$ of
\result{KinHeldScale}. In exploratory fits to both, the log evidence for separate factors over
a common one is only \result{KinHeldSep}, and a common $F=0.7$ is still
preferred to $F=1$ by \result{KinHeldBoth}. With a birth scale height of
180 pc in place of 50 pc these values fall to $\result{KinHeldSepThick}$ and
\result{KinHeldBothThick}. We have not calibrated these fits with
simulations. The preference for shorter ages in the parallax
sample does not recur in the sample without parallaxes. Given the
sensitivity to birth height and the uncertain selection for
astrometric follow-up, we apply no common age correction.

\emph{Sensitivity to beaming and targeting.} A beam near the
spin axis selects different transverse speeds from a beam near
the spin equator if spin and velocity are aligned. We draw the
angle between spin and peculiar birth velocity from a Rayleigh
distribution of scale $15^\circ$. This velocity includes the
progenitor motion. With $F$ free, favoring small angles between
the magnetic and spin axes gives a mean $\theta_k$ of
\result{KinSpinLow}, while favoring nearly perpendicular axes
gives \result{KinSpinOrth}. As a separate test, weighting
inclusion by $|\boldsymbol\mu|^{1/2}$ lowers the mean from
the baseline free-$F$ fit by \result{KinPmHalf}. This is a
trial relative weight. The sample does not measure a targeting
probability. Changes in the birth periods, braking, distance scale, birth
height, or a link between birth speed and spin or luminosity move the
mean by at most \result{KinOtherMax} each among the fits away from the prior boundaries. The reference fit is also
sensitive to targeting. In simulations with the same weight
$|\boldsymbol\mu|^{1/2}$ it is too high by \result{KinOldPm}. These shifts
can reach $\Delta\theta_k\simeq\result{KinShift}$ in magnitude,
compared with a statistical uncertainty of $\result{IsoSd}$ in
the reference fit. We cannot assign probabilities to the
alternative models, so these shifts do not define an uncertainty
interval.

\emph{Recovery tests.} We tested the 68\% intervals for
$\theta_k$ in six sets of \result{KinMockN} simulated catalogs
with $F=1$. With $F$ free, one set covered the input in
\result{KinMiss} catalogs, one below our minimum of
\result{KinCutoff}. We then changed the rule to require three
additional sets at the same input to pass. All three passed. Together the four sets at this input cover
it in \result{KinPoolHit} of \result{KinPoolN} catalogs, including the
set that failed.
We had already examined these catalogs at fixed age and made
exploratory fits to the data. These tests do not establish coverage for $F$, or for $\theta_k$ when the
population model is wrong. In the 12 populations below, the intervals
with $F$ free cover the input in \result{KinWorldCover}\% of catalogs on
average.

We also fit 12 simulated populations with $\theta_k=0.2$. In 11 of them
six assumptions about birth, spin and observation are wrong at once. The rms of the
mean biases across populations was \result{KinWorldFixed} for
spin-down ages, \result{KinWorldFree} with $F$ free and
\result{KinWorldOld} for the reference fit. We used 100 catalogs
per population for the free-$F$ fit and 200 for each of the
others. Twelve populations at one input
do not establish a ranking of the last two. In four further sets
with $\theta_k=0.8$, the reference fit underestimated the
input by \result{KinOldHighLo} to \result{KinOldHighHi}.

\subsection{Double neutron stars}

For the timing fits we use both measured masses, allow for scatter
in both remnant masses, and follow the decay of the orbit until
the pulsar is observed. We test these choices against direct
simulation at the errors of the synthetic catalogs
(Supplemental Material, Sec.~S2\,A).

\emph{Masses.} We write $m_1$ for the first-born mass after accretion and $m_2$ for the second remnant mass. Besides the label average of Sec.~\ref{sec:chart}, the mass factor can be
\begin{equation}
 N(d_1;m_1,\sigma_1)\,N(d_2;m_2,\sigma_2)\quad\text{or}\quad N(d_M;m_1+m_2,\sigma_M),
 \label{eq:massmodes}
\end{equation}
for masses labelled by birth order and for a total mass alone.

\emph{Remnant-mass scatter.} The remnant mass affects the
orbit through the mass lost at each explosion. We integrate
over a Gaussian offset $\delta_j$ of standard deviation $s$
about the predicted mass of each remnant. We include the offset
in the orbital dynamics at collapse $j$ and retain the measured
mass errors in Eq.~\eqref{eq:massmodes}.

\emph{Selection.} A weight $S$ of the observed orbit multiplies the endpoint weight in
$K$ and in the yield. We adopt the illustrative weight
$S=[1+\exp((\result{RdSelMid}-\log_{10}(P/{\rm d}))/\result{RdSelWidth})]^{-1}$.

\emph{Orbital decay.} A pulsar is seen at an age $t$ with density $e^{-t/T}/T$, after
gravitational-wave evolution of its birth orbit~\cite{Peters:1964}. Along that
evolution $a=c_0\,g(e)$ with constant $c_0$, and the time from the birth eccentricity
$e_f$ down to the observed $e_o$ is
\begin{align}
 t&=\tfrac{48}{19}\,\tau_c\,c_0^4\int_{e_o}^{e_f}h(e)\,de,\label{eq:peters}\\
 g&=\frac{e^{12/19}}{1-e^2}\Big(1+\tfrac{121}{304}e^2\Big)^{870/2299},\nonumber\\
 h&=\frac{e^{29/19}}{(1-e^2)^{3/2}}\Big(1+\tfrac{121}{304}e^2\Big)^{1181/2299},\nonumber
\end{align}
where $\tau_c a^4$ is the merger time of a circular orbit. The density of the conditioned
$e_o$ is that of $t$ times $|de/dt|^{-1}=\tfrac{48}{19}\tau_c c_0^4h(e_o)$. The parametrization
gains one coordinate, an age quantile $q$. With $c_0^*$ the constant of the measured
period, $t^*=-T\ln(1-q)$ in Eq.~\eqref{eq:peters} gives $e_f$, and
Eq.~\eqref{eq:inner} is evaluated at eccentricity $e_f$ with
\begin{equation}
 W(\mathcal{E})\to W(\mathcal{E})\,e^{-(t-t^*)/T}\Big(\frac{c_0}{c_0^*}\Big)^{4}\frac{h(e_o)}{h(e_f)},\qquad
 t=t^*\Big(\frac{c_0}{c_0^*}\Big)^{4},
 \label{eq:decay}
\end{equation}
where $c_0=a_f/g(e_f)$ and $\ell_P(\mathcal{E})$ is now the logarithm of the period in days
at the evolved separation $a=c_0\,g(e_o)$. The lifetime weight
of Supplemental Material, Sec.~S3\,B is the integral of this density over the observed orbit.

The timing model omits separate lifetimes for recycled and young pulsars, beaming and Galactic selection.

\section{Slice estimator}\label{app:lines}
\subsection{Tight measurements: one-dimensional slices}\label{sec:lines}
For a given channel, the separation $a_2$ and the stellar masses
just before SN2 specify the state $x_1$ needed to predict the final
orbit and masses. We use $v$ to denote the progenitor properties,
the first kick and the offset of the first remnant mass
(Appendix~\ref{app:observed}). Evolving the binary to SN2 gives
$x_{1,k}(v;\psi)$. Weighting each history by its probability density
$f_{{\rm up},k}$ up to SN2, we obtain
\begin{equation}
 K_i(\psi)=\sum_k\int dv\,f_{{\rm up},k}(v;\psi)\,\beta_i\!\left(x_{1,k}(v;\psi);\psi\right).
 \label{eq:factor}
\end{equation}
Here $\beta_i(x_1)$ is the likelihood of the measurements for binary $i$
given its state $x_1$ just before SN2. It is the integral of the SN2
factors of Eq.~\eqref{eq:density} over the anomaly, the engine branch, the second
remnant's offset and the age [Eq.~\eqref{eq:beta}]. The yield has the same form,
with the probability of producing a bound double neutron star in place
of $\beta_i$. For the pulsar sample both integrals include survival to
the observation age and the radio selection weight (Appendix~\ref{app:observed}).

Even after integrating over the second kick, few pre-explosion states
may contribute appreciably to $K_i$. As a function of $x_1$, $\beta_i$ is
narrow in three directions. Varying the initial separation
through $t_a$ changes the separation $a_2$ just before SN2.
We vary the first remnant's mass offset to change its mass
and the companion mass $M_2$ at SN1 to change the donor mass at SN2. We draw the other coordinates of $v$ and, for each draw, integrate over $t_a$ with the others held fixed. We call each such one-dimensional integral a slice. On each slice we solve
Eq.~\eqref{eq:exact} for $t_a$ at each anomaly and integrate over the
range of anomalies consistent with the measured period. We draw the
first remnant mass offset from a Gaussian proposal based on the
measured mass of the first neutron star. $M_2$ is drawn from the SN2 factors integrated over anomaly and age on
pilot histories. We use \result{LinePilot} preliminary slices to adapt the
one-dimensional sampling densities of the remaining coordinates and
\result{LineMain} slices per parametrization to obtain $\hat K_i$. We include a uniform component in each adapted density
except for the Gaussian distributions of the mass offsets. We account
for all the sampling densities in the importance weight. The first-offset Gaussian is centred on the first mass at a drawn point of the slice, which
is exact without accretion. With accretion and a small mass error we draw the offset at
each anomaly sample point instead, centred on the first mass at the value of $t_a$ obtained there
(Sec.~\ref{sec:interval}). For Table~\ref{tab:pulsars} we estimate the variance of
$\hat K_i$ from the slice contributions, adding variances across
parametrizations. We quote the fractional error in $\hat K_i$ as the
error in $\ln\hat K_i$. For comparisons between sets of slices and
changes along the kick grid we divide the slices into 16 blocks and estimate the
numerical error by leaving out each block in turn (the jackknife). A system counts as converged when it has at least \result{LineMinEss} effective
slices and satisfies the following condition. For each parametrization
contributing more than \result{LineTopShare}\% of $K_i$, no single slice
may account for more than \result{LineTopShare}\% of that contribution.
This condition is necessary but insufficient for convergence because the
estimated fractions exclude regions we have failed to sample. We use the
same slices and sampling densities at every grid point, so $\hat K_i$
varies smoothly with kick scale, as in Eq.~\eqref{eq:mixture}.

\subsection{Likelihood at fixed pre-supernova parameters}
At fixed masses and separation $x_1$ just before SN2, we sum
over core collapse and electron capture at SN2 ($b_2$) and
integrate over the offset $\delta_2$ of the second remnant
mass from its predicted value. Including the effects of
Appendix~\ref{app:observed}, the likelihood of the measurements
for binary $i$ is
\begin{align}
 \beta_i(x_1)={}&\sum_{b_2}P(b_2)(1-p_{{\rm BH},2})\int d\delta_2\,N(\delta_2;0,s)\,M_i
 \nonumber\\
 &\times\int_0^1 dq\;2\,T_2J_2\,S\,\frac{h(e_o)}{h(e_f)}\,\frac{\ln10}{1.5}\,\frac{a_f}{D},
 \label{eq:beta}\\
 D^2={}&\left[a_2-a_f(1-e_f)\right]\left[a_f(1+e_f)-a_2\right].\nonumber
\end{align}
Here $s$ is the scatter in remnant mass and $M_i$ is the
mass likelihood [Eq.~\eqref{eq:massmodes}] evaluated after
adding $\delta_2$. The factors $T_2$ and $J_2$ account for the
orbital tilt and the change from kick velocities to orbital
elements at SN2 [Eqs.~\eqref{eq:tilt} and \eqref{eq:jacSN2}]. For each age quantile
$q$, the birth orbit $(a_f,e_f)$ evolves to the measured period
and eccentricity $e_o$. The ratio $h(e_o)/h(e_f)$ accounts for
orbital decay [Eq.~\eqref{eq:peters}] and $S$ weights the binary
by its probability of detection. Equation~\eqref{eq:beta} holds for an exact period and
eccentricity. To account for measurement errors we average
$\beta_i$ over Gaussian distributions centered on the measured
period and eccentricity. The factor $1/D$ comes from the change of variable
from the anomaly to the period at fixed $a_2$, and it is integrable at both ends. The pre-SN2
orbit is circular in every channel, so $x_1$ holds $a_2$, the first mass, the donor mass
and the core mass at SN2. Under the simplified model the last two depend on $M_2$ alone in the detached channel (K0)
and in the common-envelope channel with case BB transfer (K2b).

On \result{LineIdentN} slices, the integral of the density of Eq.~\eqref{eq:exact} over
the anomaly equals the integral of $f_{\rm up}\beta_i$ over $t_a$ to
\result{LineIdentMax}. Without the factor $1/D$ they differ by at least
\result{LineIdentDefect}\%. The tests of the estimator in Supplemental Material,
Secs.~S2\,B and S3\,A, have no independent reference at
pulsar timing precision.

\emph{Adaptive sampling.} At low common-envelope efficiency,
a few slices dominated the estimate for B1534+12. For this
system and selected evaluations of J1756$-$2251 and J0509+3801
in Fig.~\ref{fig:ce-surface}, we used independent pilot samples
to refine the proposal for $M_2$, the core mass coordinate,
the first kick and the age. We drew the final slices from a
mixture that retained the original proposal with probability
$0.2$ and divided by the full mixture density. At each grid
point we averaged two independent estimates of $K_i$ before
taking the logarithm. We estimated numerical errors by omitting
one block of slices or one batch of forward simulations at a time.
Relative to $(\theta_k,\alpha_{\rm CE})=(0.3,1)$, the yield
contribution to the uncertainty in the binary log likelihood
reaches $0.43$ at the largest kick scale. We therefore do not
interpret small variations in this tail.

\emph{Offset at each sample point.} The proposal described above centres the first offset on the
first mass at one drawn point of the slice, which is exact when the first star does not
accrete. In the common-envelope channel it accretes, and the first mass changes along a
slice by more than the smallest published mass errors. For J1757$-$1854 and B1913+16 we
therefore draw the offset at each sample point of the anomaly, centred on the first mass
at the value of $t_a$ obtained there. We retain the original proposal for the other binaries and the
coverage tests. Supplemental Material, Sec.~S9,
compares the two proposals.

\section{Tests of the full population likelihood}\label{app:validation}
\begin{figure*}
\includegraphics[width=\textwidth]{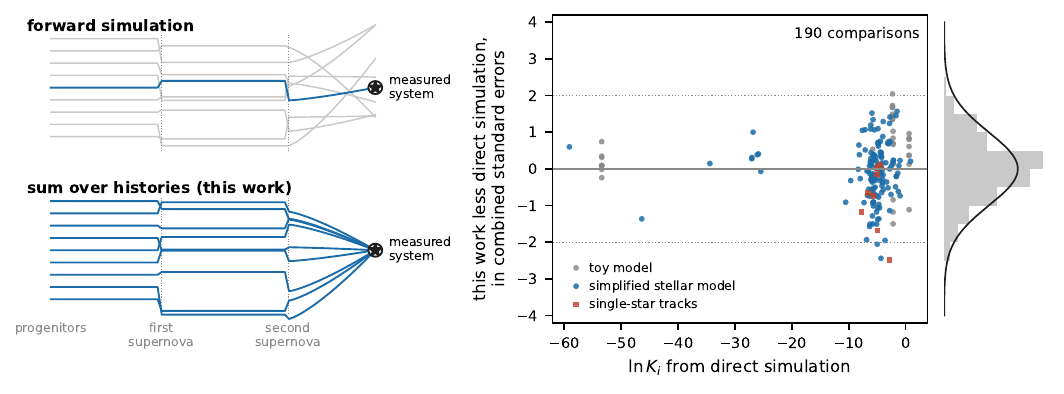}
\caption{\label{fig:validation}Forward and conditioned estimates of the density of a binary.
Left: forward simulation weights each history by the likelihood of the measurements.
The conditioned calculation samples histories at the measured eccentricity.
Right: we divide the difference in $\ln K_i$ (conditioned minus forward)
by the uncertainty in that difference, obtained by adding the two
numerical standard errors in quadrature.
The \result{AgreeAllN} comparisons require convergence and at least 100 effective
reference draws. The histogram shows the residuals with a unit Gaussian for comparison.
Produced by \texttt{bin/pathint\_paper\_figures.py}.\llmfig}
\end{figure*}

We test the sum over histories against direct forward simulation, a calculation that
evaluates the forward integral without the change of variables (Fig.~\ref{fig:validation}, left).
Table~\ref{tab:validation} summarizes the tests. We use a toy model with
closed-form evolution (Supplemental Material, Sec.~S1\,A) and the production
model of \PaperI{} with both treatments of the companion star
(Sec.~\ref{sec:models}). The baseline tests use delayed remnant
masses~\cite{2012ApJ...749...91F} and evaluate the orbit and masses at birth.

\begin{table}
\caption{\label{tab:validation}Direct comparisons and recovery of the kick scale in synthetic catalogs. Interval counts are the number of
synthetic catalogs whose central credible intervals for the kick scale contain the
true value, with expected counts in parentheses. The intervals contain
68.27\% and 95\% of the posterior probability (95.45\% for the wider
interval in the pulsar test).}
\begin{ruledtabular}
\begin{tabular}{p{0.27\columnwidth}p{0.27\columnwidth}p{0.36\columnwidth}}
Quantity & Compared with & Outcome\\
\hline
Likelihood of one system & forward simulation & \result{AgreeAllN} comparisons, all within \result{AgreeAllMax} standard errors\\
Selection term & direct count & within \result{YieldProxyMaxDiff} in $\ln\epsilon_Y$ at \result{YieldProxyN} parameter values\\
Kick scale, toy model & \result{SbcN} catalogs & \result{SbcThetaInSixtyEight} (\result{SbcExpSixtyEight}) and \result{SbcThetaInNinetyFive} (\result{SbcExpNinetyFive})\\
Kick scale, production model & \result{PdefN} catalogs & \result{PdefAllThetaInSixtyEight} (\result{PdefExpSixtyEight}) and \result{PdefAllThetaInNinetyFive} (\result{PdefExpNinetyFive})\\
Kick scale, with the options for pulsars & \result{LallN} catalogs & \result{LallInSixtyEight} (\result{LallExpSixtyEight}) and \result{LallInNinetyFive} (\result{LallExpNinetyFive})\\
\end{tabular}
\end{ruledtabular}
\end{table}

\emph{One system.} Direct simulation evaluates Eq.~\eqref{eq:forwardK} by drawing
histories from the population and weighting each by how well it reproduces
the measured orbit and masses.
Figure~\ref{fig:validation} (right) compares the two over \result{AgreeAllDecades}
decades in $K_i$, wherever the reference is usable and our own estimate passes its
convergence check. The \result{AgreeAllN} comparisons cover at most
\result{AgreeAllSystemsMax} distinct systems, because the toy systems are evaluated
repeatedly. All agree within \result{AgreeAllMax} combined standard errors. The
estimates that fail the check are counted in Table~S1. The updated
model has a separate test, whose largest difference is \result{CurCatMax} combined numerical standard errors
(Supplemental Material, Sec.~S3\,B). The mean difference in $\ln K_i$ is
\result{SmallWeightedDiff} at the errors of our synthetic catalogs and \result{LowCat}
at three times those errors. A heavier-tailed proposal removes most of that small
deficit (Supplemental Material, Sec.~S3).

\emph{The selection term.} The fraction of progenitors that leave a bound double neutron
star, $\epsilon_Y$, follows from the same simulated histories by reweighting
[Eq.~\eqref{eq:reweight}]. At \result{YieldProxyN} parameter values it agrees with a
direct count to \result{YieldProxyMaxDiff} in $\ln\epsilon_Y$.

\emph{The population fit.} We drew and fitted synthetic catalogs
to test how often the credible intervals contain the true kick
scale (Table~\ref{tab:validation}). In the pulsar tests we fix the
common-envelope efficiency. The nominal 68\% intervals contained the input kick scale
in \result{LwidInSixtyEight} of \result{LwidN} new catalogs. Combining these with the catalogs that prompted the test
gives \result{LallInSixtyEight} of \result{LallN}. We chose to
examine the combined count after seeing the first results.
The intervals may be too narrow. Keeping only converged
systems biased the fit (Supplemental Material, Sec.~S2\,C).
These tests do not establish coverage for the timing fit in
Sec.~\ref{sec:interval}.

\begin{figure*}
\includegraphics[width=\textwidth]{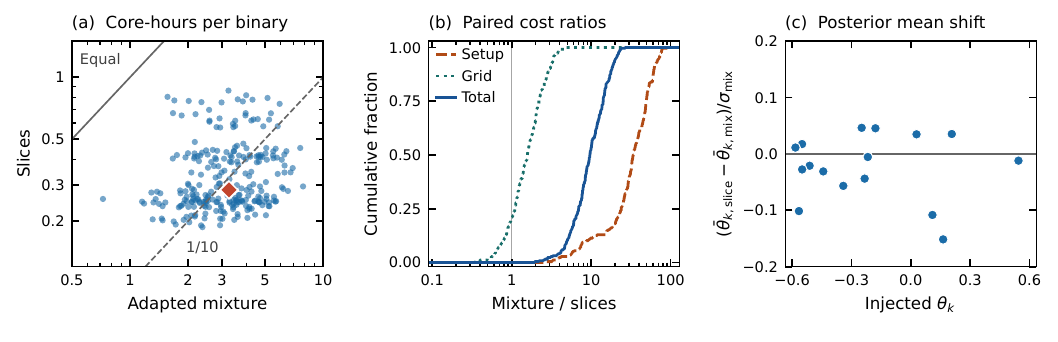}
\caption{\label{fig:efficiency}Cost and posterior agreement for the same
\result{LbcSystems} synthetic binaries. We use the simplified model with
$\alpha_{\rm CE}=1$ and errors $(0.01,0.01,0.03,0.03)$ in $\log_{10}(P/{\rm d})$,
eccentricity and the two masses in solar units.
(a) Recorded core-hours per binary for setup and evaluation at
\result{OptGridN} kick scales, excluding construction of the forward libraries
(Sec.~\ref{sec:eval}), the shared yield and failed attempts.
The mixture ran on OSPool and the slices on SPORC. The diamond marks the
two medians. The solid and dashed lines indicate equal cost and a slice
cost one tenth that of the mixture.
(b) Cumulative distributions of the paired cost ratios across binaries.
Ratios above unity favor slices.
(c) Change in posterior mean in units of the mixture posterior standard
deviation for each catalog. We retain every binary.
Produced by \texttt{bin/pathint\_efficiency\_figure.py}.\llmfig}
\end{figure*}

\emph{Computational cost.} We compared the adapted mixture and the
slices on the same \result{OcovN} synthetic catalogs, including labeled
masses, remnant mass scatter, radio selection and orbital decay
(Appendix~\ref{app:observed}). Both estimators used the same measurement
errors and yield. The median recorded cost per binary was \result{OcovCoreHoursMed}
core-hours for the mixture and \result{LcovCoreHoursMed} for the slices
(Fig.~\ref{fig:efficiency}). Most of the saving came from constructing
the quadrature at $\theta_k=0$. Once constructed, either quadrature
could be reused across the grid. For some binaries the mixture cost less on the grid alone.
The largest change in the posterior
mean of $\theta_k$ was \result{LbcMeanDiffMax}, or
\result{LbcMeanDiffMaxSd} posterior standard deviations for that catalog
(Supplemental Material, Sec.~S2\,C).

We implement the calculation in the \texttt{pathint} module of
\ad{} using double precision in \jax{}. Supplemental Material,
Sec.~S5, gives additional timings.

\section{Use of large language models}\label{app:llm}
The author used ChatGPT (Codex) for manuscript review, revision and numerical experiments and Claude (Opus 5.5, Fable 5.2) to assist with scientific reasoning,
software development, numerical analyses, drafting, and revision. The agents
operated the analysis and plotting tools used to produce the figures
in the article. The author directed the work, reviewed the analyses and revisions,
and takes responsibility for the code, results, and manuscript.

\end{document}


\title{Supplemental Material: Backward evolution: a method to infer natal kicks from isolated pulsars, double neutron stars and X-ray binaries}
\author{R.~O'Shaughnessy}
\affiliation{Center for Computational Relativity and Gravitation, Rochester Institute of Technology, Rochester, NY 14623, USA}
\date{2026-12-26}
\maketitle

We give the numerical tests of the method in Secs.~\ref{sec:agree}--\ref{sec:collapseyield}
and details of the applications in Secs.~\ref{sec:isolateddetail}--\ref{sec:metallicity}.
Section~\ref{app:chart} relates the two kicks to the orbit at formation.
Equation, section and appendix numbers
without the prefix S refer to the main text.

We distinguish measurement uncertainties from numerical errors.
In the synthetic catalogs our standard measurement uncertainties
are 0.01 in $\log_{10}(P/{\rm d})$ and eccentricity and
$0.03\,\Msun$ in each mass. We call these the catalog errors.
The numerical standard error measures how much the estimate
would fluctuate if we repeated the integration. For two
independent estimates we add their variances and take the square
root to obtain the combined standard error.

The production model runs with two treatments of the companion
star: single-star tracks~\cite{2000MNRAS.315..543H}, and a simplified stellar model
that replaces the radius by a scaled helium-star radius and the wind by a one-parameter
envelope loss. The updated model is the one \PaperI{} now uses, with the remnant masses
of Ref.~\cite{2020MNRAS.499.3214M} and a visible pulsar lifetime. A test called
registered or pre-registered had its pass criterion fixed in a dated note before the
run.

\section{Agreement with direct Monte Carlo}\label{sec:agree}

\subsection{Toy model}\label{app:model}

The toy model has two channels with closed-form stages. The exploding star and the
companion have masses uniform in $[2,6]$ and $[8,20]\,\Msun$, and $\ln a_1$ is
Gaussian about $\ln300\,\Rsun$ with unit width. Each neutron-star mass is
$1.2+0.1(m-1.6)\,\Msun$ of the collapsing mass $m$, with a Gaussian scatter of
$0.05\,\Msun$. Kicks are isotropic Gaussians of dispersion $60\exp\theta_k$\,km\,s$^{-1}$.
After SN1 the companion overflows its Roche lobe at periastron with a smooth
probability of width 0.1 in the log radius ratio. In channel ``ce'' the orbit
circularizes at $a'(1-e'^2)$ and a common envelope with the energy formalism and
efficiency $\alpha\lambda$ shrinks it; the stripped star survives if it fits its Roche
lobe, and SN2 occurs on the circular orbit. In channel ``det'' the companion loses its
envelope in a fast wind, and SN2 occurs on the eccentric orbit at a time-weighted
anomaly. We use both the orbital period and eccentricity as integration variables
and allow for scatter in the remnant masses.
The toy model is not calibrated to \cosmic{}.

\subsection{Which systems can we check?}\label{sec:probes}
We compare the density $K_i$ of each synthetic binary with a
direct simulation. Most simulated histories contribute very
little when the orbit is measured precisely. We require at least
100 effective draws in the simulation and apply the convergence
checks of Sec.~II\,F to the conditioned integral
(Table~\ref{tab:agreement}).

In the synthetic catalog tests with the simplified model we
rank the histories in each channel by their distance from the
measured orbit and masses. We divide each residual by the
larger of its measurement error and 5\% of the standard deviation
of that observable in the reference population. This allows us
to find starting points even for very precisely measured orbits.
We retain up to 512 of the closest histories with a root mean
square scaled residual below six. Starting with the closest,
we successively choose the history farthest in the free
coordinates $u$ from its nearest already selected neighbor,
up to 24 histories. We add up to eight histories with the
largest contributions to the forward estimate of $K_i$.

We use these seeds directly to initialize the sampling
distribution. We include a uniform component and components
uniform in the eccentric anomaly $\mathcal{E}$. Even many
effective draws can miss a region of the integral. We therefore
compare the integration sample with up to 512 library histories
weighted by their forward contributions (probes). Some of
these probes also help initialize the sampling distribution.
A probe is uncovered if its importance weight exceeds the largest
weight in the integration sample. We also fit the tail of the
weights. A large Pareto shape parameter $\hat k$ warns that a few
rare histories may dominate the result. Our cutoff of 0.7 still
admits values above 0.5, for which the fitted variance is infinite.

At the catalog errors, \result{SmallHeavy} systems had an
unconverged contribution exceeding 5\% of $K_i$. We had required
none. Applying the tail check at the evaluation point left
\result{HealthKhatCount} of \result{AgreeSmallTotal} systems
converged. The comparisons in Fig.~12
therefore test only part of the population.

\begin{table}
\caption{\label{tab:agreement}Which evaluations enter Fig.~12?
We exclude evaluations that fail the original convergence checks
or lack enough effective draws in the direct simulation.
The toy model counts evaluations, the single-star tracks count
channels, and the remaining rows count binaries. The three
simplified-model rows use broad uncertainties, three times the
catalog errors and the catalog errors, respectively.}
\begin{ruledtabular}
\begin{tabular}{lrrr}
Model & Tried & Failed$^{a}$ & Compared\\
\hline
Toy & \result{AgreeTestTotal} & \result{AgreeTestUnq} & \result{AgreeTestN}\\
Simplified, broad & \result{AgreeBroadTotal} & \result{AgreeBroadUnq} & \result{AgreeBroadN}\\
Simplified, $3\times$ & \result{AgreeCatTotal} & \result{AgreeCatUnq} & \result{AgreeCatN}\\
Simplified, $1\times$ & \result{AgreeSmallTotal} & \result{AgreeSmallUnq} & \result{AgreeSmallN}\\
Single-star tracks & \result{AgreeSseTotal} & \result{AgreeSseUnq} & \result{AgreeSseN}\\
\end{tabular}
\end{ruledtabular}
$^{a}$Failed the convergence check on the conditioned integral.
\end{table}
\subsection{Recovering the kick scale}\label{sec:recovery}
We drew the kick scale and the efficiency parameter from their
priors for each synthetic catalog. Table~V
counts how often the inferred interval contains the injected kick
scale. For example, a calibrated 68\% interval should contain
the true value in about 68\% of repeated catalogs~\cite{talts2020validatingbayesianinferencealgorithms}.
For the toy model we drew \result{SbcNSys} systems per catalog,
with uncertainties of \result{SbcSigmaOrbit} in log period and
eccentricity and \result{SbcSigmaMass}\,$\Msun$ in each mass.
For the simplified stellar model we used \result{PdefNSys}
systems and the catalog errors. We retained even the systems
that failed to converge. Dropping them selects on the data.

We checked the normalization separately. For the simplified
model we compared the reweighted yield with direct counts
from at least \result{YieldProxyDraws} progenitors at each of
\result{YieldProxyN} parameter values (Table~V).

\section{Tests with synthetic binary pulsars}\label{sec:pulsarchecks}
\subsection{Masses, selection and orbital decay}\label{sec:optionchecks}
We compared each change in Appendix~A with
direct simulation at the catalog errors, at one choice of the
population parameters. The same simulated histories show why
we include the scatter in remnant mass in the orbital dynamics.
Widening the measurement errors alone leaves the mass lost
at each explosion unchanged. For a scatter of
$\result{RdScatter}\,\Msun$, including both offsets in the
dynamics changed $\ln K_i$ by $\result{RdScatWorst}$ for one
binary relative to that approximation. We also checked that the period weight enters
both $K_i$ and the yield.

\subsection{Integrating along the orbit}\label{sec:slicechecks}
Of \result{LineN} synthetic binaries, \result{LineCompared} had
a usable direct simulation. The largest difference from the
slice estimate was \result{LineMaxZ} combined numerical standard
errors. Two binaries failed the convergence check. In one,
very few slices contributed. In the other, the orbit could
reach the observed period only near periastron.

\subsection{How often do the intervals contain the true kick scale?}\label{sec:optcov}
We drew catalogs of \result{OptNSys} binaries from the updated
model of Sec.~\ref{app:current} with the simplified companion,
both masses labelled by birth order, scatter in both remnant
masses, the period weight and orbital decay. We used the catalog
errors and fixed the common-envelope efficiency $\alpha_{\rm CE}$.
We fitted only the log kick scale $\theta_k$,
with a uniform prior on $|\theta_k|\le\result{OptGridMax}$
and \result{OptGridN} grid points. We drew the true kick scale from this same prior.
For the first \result{OcovN} catalogs we compared the adapted
mixture with \result{LineMain} slices per parametrization.
We constructed both integrals at $\theta_k=0$ and used the
same simulated yield.

The two methods gave nearly the same kick scale for each
catalog (Fig.~13).
In two catalogs both missed the true value by nearly three
posterior standard deviations. We therefore tested the slices
on \result{LwidN} further catalogs. The intervals passed the
test of their width specified in advance, though they contained
the true value less often than expected (Appendix~C).
Dropping systems that failed to converge biased the inferred
kick scale. We retained them in both tests.

\section{Limits of the numerical tests}\label{sec:numlimits}
A channel missing from the library near an observed binary
cannot contribute to our estimate. Even a channel that passes
the convergence checks can be underestimated. With single-star
tracks we found two such cases when we sampled only one second
kick per history. Sampling 16 kicks per history brought both
into agreement with direct simulation.

The Gaussian proposal tends to underestimate $\ln K_i$.
A constant offset cancels from the posterior, but one that
varies with kick scale can bias the fit. At three times the
catalog errors, adding Student-$t$ components with
$\result{TfNu}$ degrees of freedom and adapting the proposal
at several measurement uncertainties reduced the mean offset
to within \result{TfAllMaxAbs} of zero at all five parameter
values tested. We tested this change only with the simplified
companion.

The intervals in Sec.~\ref{sec:optcov} may be too narrow.
That test kept every system and fixed the common-envelope
efficiency. For Fig.~7 we repeated the
integration along each common-envelope slice at each efficiency.
We have not measured the coverage of that fit.

\subsection{Exact orbital period}\label{app:exact}
For each trial phase at the second explosion, we solve for
the separation before the first explosion that reproduces the
measured period [Eq.~(14)]. We bracket the solution
within the allowed range of the separation coordinate $t_a$
and solve to a tolerance of $10^{-12}$. An unsolved point fails
the convergence check. We extrapolated direct simulations to
zero period uncertainty by fitting a straight line in $\sigma_P^2$
at $\sigma_e=\result{ErefSigmaE}$ and mass
uncertainties of \result{ErefSigmaM}\,$\Msun$. All \result{ErefFixN}
estimates agreed within \result{ErefFixMaxZ} combined numerical
standard errors. At timing precision we can check whether
independent integrations reproduce each other. We have no
independent calculation of their accuracy.

\subsection{Updated model of \PaperI{}}\label{app:current}
With the remnant masses of Ref.~\cite{2020MNRAS.499.3214M}
and the 100\,Myr pulsar lifetime, the yield falls to
\result{CurYieldRatio} times the yield with delayed remnant masses
and binaries counted at birth. At three times
the catalog errors the largest difference in $\ln K_i$ from
direct simulation was \result{CurCatMax} combined numerical
standard errors among \result{CurCatN} comparisons out of
\result{CurCatTotal} binaries. We did not repeat the single-star
tests or the two-parameter recovery of Sec.~\ref{sec:recovery}
with this model.

\section{Marginalizing over the common-envelope efficiency}\label{app:recovery}
In the simplified model, fixing $\alpha_{\rm CE}$ at the wrong
value shifted the inferred kick scale by only \result{RecWrongShiftSd}
posterior standard deviations. This gives little leverage to
test marginalization.

With single-star tracks the marginalization matters. One catalog of \result{GSixFourN} systems
with truth $\theta_k=0$ and $\alpha_{\rm CE}=1$ gives $\theta_k=\result{GSixFourOne}$ with
$\alpha_{\rm CE}$ at the truth and \result{GSixFourMarg} marginalized over
$\alpha_{\rm CE}\in\{1/2,1,2\}$. With $\alpha_{\rm CE}$ fixed at $1/2$ or $2$ it would give
\result{GSixFourHalf} or \result{GSixFourTwo}. The data disfavor these two values by
\result{GSixFourExclHalf} and \result{GSixFourExclTwo} in $\ln\mathcal L$.

This one catalog is not a coverage test. Only \result{GSixFourQualified} of its systems converge
at every grid point, and those alone give $\theta_k=\result{GSixFourQualTheta}$, with the
maximum at the edge of the grid. Its library holds one SN2 kick per row, the setting that can
underestimate a channel even when the integral appears to converge (Sec.~\ref{sec:numlimits}).

\section{Evaluation times}\label{app:cost}

We timed a separate double-precision \jax{} implementation of the
fixed-history integral in Fig.~1 on one SPORC node.
For the broader errors the first call, including compilation,
took \result{CpuSingleCold}\,s on the CPU and
\result{GpuSingleCold}\,s on an NVIDIA A100. Subsequent calls took
\result{CpuSingleMs} and \result{GpuSingleMs}\,ms, respectively.
A batch of 32 evaluations alternating between the two measurement
precisions took \result{CpuBatchMs} and \result{GpuBatchMs}\,ms.
We quote median wall times for 21 calls including data transfers
and synchronization. These are repeated evaluations of the same
binary. Figure~1 uses CPU times throughout.

\section{Comparison with \texttt{dart\_board}}\label{sec:dart}

We evolve one synthetic binary with
\texttt{dart\_board}~\cite{2018ApJS..237....1A} and
BSE~\cite{2002MNRAS.329..897H}. Before the second explosion a
$\result{DartCompanion}\,\Msun$ neutron star and a
$\result{DartDonor}\,\Msun$ star are in a circular orbit at separation
$\result{DartRadius}\,\Rsun$. The explosion leaves a
$\result{DartRemnant}\,\Msun$ neutron star. We hold this history
fixed and vary only the second kick, with independent Gaussian
components of dispersion $265\,{\rm km\,s^{-1}}$.
We neglect subsequent orbital decay. The Gaussian likelihoods
are centered on $P=\result{DartPeriod}\,{\rm d}$ and
$e=\result{DartEcc}$ with standard deviations $P\ln(10)w$ and $w$.

For the quadrature in Fig.~1 we integrate over the
angle in Eq.~(11) with the isotropic kick prior and use
Gaussian quadrature over period and radial speed. We use the orbital
constants and angular momentum conversion of BSE.

\emph{Check with a forward library.}
For the same pre-explosion binary we drew eight independent
samples of 500,000 kicks from the Maxwellian and weighted
each kick by the likelihood of the resulting orbit. At
$w=10^{-2}$ and $10^{-4}$ the median maximum differences from
the quadrature cumulative distribution at the bin edges were
\result{DartLibDirectBroad} and \result{DartLibDirectTight},
respectively. At the smaller errors a single kick typically
carried nearly all the weight.

We then drew $2^{17}$ scrambled Sobol' points per sample in
period, eccentricity and tilt. We drew the orbital elements
from their Gaussian measurement distributions, discarded
impossible orbits and solved for the kick. We sampled the tilt
from an equal mixture of a uniform distribution and a histogram
of the tilts of the 512 closest library orbits. We weighted
each solution by the kick prior and orbital Jacobian divided by
the tilt sampling density. The largest cumulative discrepancies
over all eight samples were \result{DartLibGuideBroad} and
\result{DartLibGuideTight}, respectively. Sampling the tilt
uniformly without a library gave \result{DartLibFlatBroad}
and \result{DartLibFlatTight}. Neither calculation required
a search for maxima of the likelihood.

\emph{Comparison with the sampler.}
For comparison we evaluate the \texttt{dart\_board} posterior,
including BSE evolution, for each physical proposal. We draw initial
orbits from the measurement errors, with either radial sign equally
likely and uniform transverse angle. In kick coordinates we used the stretch move with $a=2$ and
32 walkers, retained every step after burn-in and set the run
length by convergence tests.
For the orbital sampler we wrote a separate Metropolis loop with
independent proposals drawn as for the initial orbits.
We include the Jacobian from orbital to kick coordinates in the
acceptance probability. For post-explosion semimajor axis $a$,
radial velocity $v_r$, kick speed $|\mathbf w_2|$ and polar angle $\theta$
relative to the pre-explosion velocity, this Jacobian is proportional
to $e/(aP|v_r|\,|\mathbf w_2|^2\sin\theta)$.

We evaluate the change in log event density as the dispersion
is multiplied by $\exp(h)$, $h=-0.6,-0.4,\ldots,0.6$, reweighting
the chains by the kick prior ratio. We discard the first quarter
of each chain. At $h=\pm0.2$ we require agreement to 0.02 among
runs, between halves of each run and with quadrature, and a standard
error below 0.01 across runs. For the kick speed and both weights
we compare the variation between half-chains with the variation
within them. The resulting diagnostic, split $\widehat R$, approaches
one when the chains sample the same distribution. We require
$\widehat R<1.01$ and a run spanning at least 50 autocorrelation
times, the time scale over which successive samples remain
correlated. For the stretch move we use the ensemble means. We require two
successive passes as the chain length doubles. We time sampling
through the second pass including initialization and burn-in, and
take the median of 21 quadrature runs on the same host.

Quadrature includes orders 32 and 64 for both the cumulative
probabilities and all seven log density ratios. Their changes
were below $10^{-3}$. We checked these results separately at order
256. For comparison, timing orders 32, 64, 128 and 256 for the
log density ratios alone gives cost ratios of
\result{DartBroadFull} and \result{DartNarrowFull}.

To measure the cost of binary evolution we reran the orbital
runs with the same random seeds and a custom \texttt{evolve\_binary}
callback. The version of \texttt{dart\_board} we tested supplies
this interface but no cache. We recorded the circular orbit and
masses at the second explosion in BSE once per chain, including
this evolution in the timing. For each subsequent kick the callback
computed the period and eccentricity using the same orbital equations as
the quadrature. This timing control applies to the detached binary
with negligible subsequent evolution. The independent posterior
comparison in Fig.~1(a) uses the uncached BSE runs.

\emph{Sampling the full history.}
To generate the example we drew both kick speeds uniformly between
10 and $90\,{\rm km\,s^{-1}}$ and retained a bound double neutron star.
For inference we used independent isotropic Maxwellian kicks with
the same dispersion of $265\,{\rm km\,s^{-1}}$ at both precisions.
We included independent Gaussian errors of $0.03\,\Msun$ on each
remnant mass.
At each precision we initialized four independent ensembles of 32
walkers near the injected solution and four more with the second
tilt spread over its conditional distribution at the known orbit.
We used the stretch move in all 13 parameters and reweighted both
kick priors together. We discarded the first 2048 steps per walker
once, continuing each ensemble from its saved state. We applied the
internal convergence tests above to both kick speeds and the two
weights at $h=\pm0.2$, first using all retained steps and then
using only the second half. No reference integral was assumed.

The CPU times include burn-in and exclude the search for the initial solution.

We continued the stretch-move ensembles to a combined
\result{DartBudgetHours} CPU hours including the initial runs.
None of the four groups passed. For parallel tempering we
adopted the 320 walkers, maximum temperature of 10 and
100000 steps per walker (including 10000 for burn-in) of
Ref.~\cite{2021ApJ...914L..32A}. We used ten temperatures as in
the \href{https://github.com/astroJeff/dart_board/blob/9430d97675d69e381b701499587a02fd71b02990/paper/scripts/mock_3_low.py}{third mock binary example}
of \texttt{dart\_board}. We initialized from the dispersed runs
and excluded the cost of obtaining these starting points.
In a separate capped test the eight ensembles used
\result{DartCapCpu} CPU hours of \result{DartCapAllocated}
allocated core-hours. None reached the end of burn-in.

At $w=10^{-2}$ all four long runs completed. The largest
difference between ensembles in the change in log event
density at $h=\pm0.2$ was \result{PTBroadBaseSpread}.
The largest split $\widehat R$ was \result{PTBroadBase}
over the retained steps and \result{PTBroadLate} over the
second half. Both exceed the threshold of 1.01.

At $w=10^{-4}$ one ensemble failed before sampling. The log
posterior recomputed at initialization disagreed with the saved
value. The three completed ensembles used \result{PTNarrowCPU}
CPU hours. Their largest split $\widehat R$ was
\result{PTNarrowBase} over the retained steps and
\result{PTNarrowLate} over the second half. Even these three ensembles failed the mixing tests. We could not
perform the four-ensemble comparison at this precision.

\emph{The first tilt.}
For Fig.~2 we drew 12 cold walkers without replacement
at each of 88 checkpoints spaced 512 steps apart in the last
45000 steps of each completed ensemble. We repeated the evolution
to recover the orbit at the first explosion. For the circular
orbit assumed by the kick prescription, the Maxwellian in
Eq.~(11) gives the conditional tilt density
\begin{equation}
 p(\varphi_1\mid x,p_\perp,q_\perp)
 =\frac{\exp(\kappa\cos\varphi_1)}{2\pi I_0(\kappa)},\qquad
 \kappa=\frac{p_\perp q_\perp}{\sigma^2},
\end{equation}
where $x$ is the radial kick and $p_\perp$ and $q_\perp$ are
the transverse speeds just after and just before the explosion,
respectively. The dispersion of each kick component is $\sigma$
and $I_0$ is the modified Bessel function of order zero. We
integrate over the tilts $\varphi_1$ for which the first kick
speed $|\mathbf w_1|$ exceeds the threshold $v$. A measurement of the
systemic velocity could break this degeneracy.

We repeated the evolution on a second machine at the sampled
tilt and at $\varphi_1=\pi/2$. Among pairs with finite log
likelihoods, the largest absolute change in log likelihood was
\result{DartTiltRotation}. For one history at $w=10^{-4}$ the
likelihood vanished at both tilts despite a finite original
log likelihood. We retained its first orbit in both curves.
Omitting it changes either curve by at most
\result{DartTiltException} percentage points.

Averaging the first kick prior ratio over the tilt changes the
estimated log event density contrast by more than our tolerance
of 0.02 at both $h=\pm0.2$ in all three narrow ensembles.
The corresponding changes at $w=10^{-2}$ are below this tolerance.

For the quadratures in Fig.~3 we multiply the
combined construction and evaluation times on Cardassia by two cores.
The two calculations use different synthetic binaries and hardware.

\section{Selection yields for the two collapse prescriptions}\label{sec:collapseyield}
For Fig.~3 we evaluate Eq.~(5)
separately for each prescription, restricting both the event
integral and the yield to the detached and common-envelope
channels of Sec.~V. The simulated formation channel
is used only to choose the examples. At each kick scale we draw
\result{CollapseParts} independent batches of $2^{18}$ progenitors
and sample eight second kicks per contributing history. The forward
calculation includes both remnant-mass offsets, orbital decay
and the radio selection weight at the evolved period. We use the
same batch seeds across kick scales and estimate the numerical
error of $\ln[\epsilon_Y(\theta_k)/\epsilon_Y(0)]$ by leaving out
one batch at a time across the grid. We average the two independent
estimates of $K_i$ before taking logarithms. Normalizing each curve
at zero removes information on the relative evidences of the two
evolution models.

\section{Young isolated pulsars in detail}\label{sec:isolateddetail}
\begin{table*}
\caption{\label{tab:isolated}Fits of the kick scale to the sky motions of young isolated pulsars. The shift is from the main fit, in units of its standard deviation. $\lambda$ is the log factor on the odds of an electron-capture birth.}
\begin{ruledtabular}
\begin{tabular}{lcccc}
Fit & Pulsars & $\theta_k$ & $\lambda$ & Shift\\
\hline
main & 48 & $0.22\pm0.12$ & $-1.2\pm1.1$ & \\
$f_{\rm b}=0.8$ & 48 & $0.22\pm0.12$ & $-1.3\pm1.1$ & $-0.01$\\
uniform prior on $f_{\rm b}$ & 48 & $0.22\pm0.12$ & $-0.8\pm1.4$ & $+0.01$\\
electron-capture factor fixed & 48 & $0.23\pm0.12$ & fixed at 0 & $+0.06$\\
parallax at three sigma only & 41 & $0.21\pm0.13$ & $-1.0\pm1.2$ & $-0.14$\\
distance scatter 0.65 & 48 & $0.26\pm0.12$ & $-1.1\pm1.2$ & $+0.32$\\
no DM distance where the parallax is good & 48 & $0.28\pm0.12$ & $-1.1\pm1.2$ & $+0.48$\\
timing proper motions for 4 & 48 & $0.21\pm0.12$ & $-1.1\pm1.2$ & $-0.11$\\
finer error integral & 48 & $0.22\pm0.12$ & $-1.2\pm1.1$ & $+0.00$\\
\end{tabular}
\end{ruledtabular}
\end{table*}

We describe the reference fit of Sec.~II\,C.
The age-dependent alternative is given in Appendix~A\,1.
For the reference likelihood of Eq.~(6), pulsar $i$ contributes
\begin{align}
 K_i={}&\sum_s W_s\int\pi(\vec v_k|\theta_k,\lambda)\,[\mathrm{alone\ or\ released}]\nonumber\\
 &\times L(\vec\mu_i|\vec v_\infty,D)\,p_i(D)\,d\vec v_k\,dD ,
\end{align}
and the yield is the same sum with $L=1$. The sum runs over the stored births $s$ with
weights $W_s$. In the distribution of natal kicks $\vec v_k$,
$\exp\theta_k$ multiplies the kick speeds and $\exp\lambda$
multiplies the odds of electron capture. The velocity at infinity $\vec v_\infty$ is the kick for a star that
explodes alone, and the outcome of the explosion for a star on an orbit. $L$ is a
Gaussian in the two components of the proper motion $\vec\mu_i$ with the catalogue
errors, after the Sun's motion and Galactic rotation are removed at distance $D$. The
distance law $p_i(D)$ multiplies the parallax likelihood, a log-normal about the
dispersion-measure distance and a spatial prior. \result{IsoParallaxN} pulsars have a
parallax at three standard errors. For the other \result{IsoDmOnlyN} the
dispersion-measure distance and the spatial prior carry the distance.

We partition the births by whether they had a companion at birth.
The event integrals $K_{i,s}$ and $K_{i,b}$ are per system
born single and binary, respectively, with corresponding yields
$Y_{i,s}$ and $Y_{i,b}$. Merger products and pulsars released
in disruptions both enter the binary terms. At fixed $\theta_k$
and $\lambda$, we use
\begin{equation}
 {\cal L}_{\rm iso} =
 \int_0^1 df_{\rm b}\,p(f_{\rm b})
 \prod_i\frac{(1-f_{\rm b})K_{i,s}+f_{\rm b}K_{i,b}}
 {(1-f_{\rm b})Y_{i,s}+f_{\rm b}Y_{i,b}} .
\end{equation}
The reference yield is common to the sample. In the age models
it depends on the data on which we condition for pulsar $i$.
We use 32 Gauss--Jacobi nodes for the adopted prior and 64 for
the uniform prior. We then integrate over $\lambda$ and, where
applicable, the common age scale.

On \result{IsoRecN} synthetic catalogs of \result{IsoN} pulsars at
each of $\theta_k=\result{IsoRecTruthLo}$ and \result{IsoRecTruthHi},
the \result{KiLevel}\% intervals cover \result{IsoCovLo}\% to
\result{IsoCovHi}\% of the catalogs. These catalogs use the same
selection assumptions as the reference fit. We fixed $f_{\rm b}=0.8$
in both generation and recovery for this test. It does not establish
coverage after marginalizing over the birth fraction.
Two halves of the simulated births give means that differ by
\result{IsoHalfDiff}. Fixing $\lambda=0$ moves the mean by
\result{IsoFixedShift} standard deviations, a wider distance
distribution by \result{IsoScatterShift} and omitting any one
pulsar by at most \result{IsoLooMax}.

The largest shift in Table~\ref{tab:isolated} comes from dropping
the dispersion-measure distance for the \result{IsoParallaxN}
pulsars with a good parallax. For some pulsars the two distances
disagree. For \result{IsoSwapN} pulsars an earlier
version of the catalogue listed timing proper motions where version
\result{IsoCatVersion} lists interferometric ones. With the timing values the mean
moves by \result{IsoSwapShift} standard deviations.

Two statistics of the predictive check were fixed before the fit. The first is the
largest distance between the distribution of the measured speeds and the model's. The
second is the sum over pulsars of the log density at the posterior mean. Among
\result{IsoRepN} catalogs drawn from the posterior, \result{IsoKsP}\% exceed the
first, and the second lies at the \result{IsoLnDensP}th percentile. The measured
median speed is \result{IsoSpeedMed}\,km\,s$^{-1}$. The slowest pulsar has a
probability of \result{IsoSlowMaxP} of being an electron-capture birth, the largest in
the sample.

\section{Observed double neutron stars in detail}\label{sec:pulsarsdetail}
\begin{table*}
\caption{\label{tab:pulsarsdetail}The estimates behind Table~II. Effective slices is the effective number of slices at $\theta_k=0$. The common-envelope share is the part of $K_i$ from the common-envelope channel; the rest is from the detached channel. Model systems counts the \result{ObsSynthN} synthetic systems of Sec.~\ref{sec:optcov} within \result{ObsWindowP} in $\log_{10}P$ and \result{ObsWindowE} in $e$.}
\begin{ruledtabular}
\begin{tabular}{lrrr}
System & Effective slices & Common-envelope share & Model systems\\
\hline
J0737$-$3039 & 83595 & 1.00 & 3\\
B1913+16 & 9771 & 1.00 & 22\\
B1534+12 & 763 & 1.00 & 98\\
J1756$-$2251 & 28495 & 1.00 & 68\\
J0509+3801 & 16566 & 1.00 & 38\\
J0453+1559 & 16615 & 0.00 & 2\\
J1829+2456$^\dagger$ & 1 & --- & 0\\
J1757$-$1854 & 12400 & 1.00 & 2\\
\end{tabular}
\end{ruledtabular}
\end{table*}

Table~\ref{tab:pulsarsdetail} gives the numerical checks for
the \result{ObsN} binaries in Table~II.
We first use the model, parametrization, grid and yield of
Sec.~\ref{sec:optcov}, varying only $\theta_k$. We use the published marginal mass errors in the likelihood and draw the remnant offsets separately in the dynamics. The period and eccentricity errors are below
$10^{-5}$ and we integrate over both errors. Each system has \result{ObsLinesMain} slices
per parametrization, against \result{LineMain} in Sec.~\ref{sec:optcov}, made once at
$\theta_k=0$, and a second independent set. The tests and their thresholds were
registered before the runs.

For the interval in Eq.~(23) we use the simplified
companion model, fix $\alpha_{\rm CE}$ and assign all pulsars
the same lifetime. We selected these binaries for their measured
masses. The period dependence in Sec.~II\,C\,3
tests how radio visibility affects the fit. It does not describe
how binaries enter this sample.

At $\theta_k=0$, \result{ObsHealthy} systems passed the
convergence tests. Table~\ref{tab:pulsarsdetail} shows how
many slices contributed effectively to each integral.
One system took a median of \result{ObsMinutesMed} minutes
on two cores. Repeating the integration tests its stability
at timing precision. Its accuracy remains untested.

For J1829+2456 the likelihood estimate is unstable. None of the \result{ObsSynthN}
synthetic systems lies within \result{ObsWindowP} in $\log_{10}P$ and
\result{ObsWindowE} in $e$ of it (Fig.~6, left). Only \result{ObsTailEss} effective slice contributes at
$\theta_k=0$. The result cannot distinguish a rare history from a gap in
the model population.

On the grid of Sec.~\ref{sec:optcov} the catalog likelihood of these systems rises to
the upper end. \result{ObsEdgeHigh} of the posterior lies within \result{ObsEdgeMargin}
of it, against a registered limit of \result{ObsEdgeLimit}, so that grid gives no
interval. We therefore ran a second registered set on \result{KiGridN} points over
$\result{KiGridLo}\le\theta_k\le\result{KiGridHi}$. The slices of each system were made
at $\theta_k=\result{KiAnchor}$, and the yield was simulated at every grid point in
\result{KiYieldParts} parts. A pilot at \result{LineMain} slices chose this grid before
the registration. The fit holds the systems that pass the convergence rule at
$\theta_k=\result{KiAnchor}$ in both sets of slices. Under the proposal of Appendix~B\,1 J1757$-$1854 fails it, with \result{KiOutEss}
effective slices in one set against the \result{LineMinEss} required. Its common-envelope
parametrization has accretion, and the first mass changes along a slice by more than the mass error.
For J1757$-$1854 and B1913+16, which share that parametrization and its slices, we therefore drew the
first offset at each sample point. Both are then converged in both sets, with at least
\result{NcEssLo} effective slices, and the fit holds all \result{KiPrimaryN} converged
systems. J1829+2456 fails again. The normalization in
Eq.~(6) includes visibility and orbital decay but omits this
convergence cut.

Repeating the fit with independent slices changed the posterior
mean of $\theta_k$ by \result{KiRepDiff}. For J1757$-$1854 we
also compared the two ways of sampling the first remnant-mass
offset.
They agreed when we increased the mass uncertainties to
\result{NcLadderTop}\,$\Msun$. At the measured uncertainties
the change in $\ln K_i$ depends on kick scale, reaching
\result{NcGainEnd} at the upper end of the grid.

The calibration of Sec.~\ref{sec:optcov} used a narrower grid,
the original offset proposal and every system. It does not test the coverage
of Eq.~(23). Section~V\,H of the main text
reports the sensitivity to individual systems.

\emph{Joint fit.}
For Eq.~(24) we interpolate the reference isolated and binary log likelihoods
separately with cubic splines, add them on their common support
and normalize once with a flat prior in $\theta_k$. We use the
same seven systems and the same set of slices as for
Eq.~(23). Linear interpolation changes the joint
mean by \result{JointInterp}. We do not extrapolate the binary
likelihood below $\theta_k=0$. On this grid the joint means are
\result{JointBirthFixed} for $f_{\rm b}=0.8$, \result{JointBirthMain}
for the adopted prior and \result{JointBirthWide} for a uniform
prior. The extra digits show the size of the change with the
binary likelihood held fixed.
For Table~III we use the original grid for the same
seven systems down to $\theta_k=\result{JointAgeGridLo}$.
After matching the log likelihoods at $\theta_k=0$, we find
that they differ by at most about 0.01 where the grids overlap. Both $\lambda$ and
$f_{\rm b}$ apply only to the isolated population.

Restricting the isolated posterior to the binary grid removes
\result{JointLost}\% of its probability. On this common range
the mean and standard deviation change from
$\result{JointIsoMean}\pm\result{JointIsoSd}$ to
$\result{JointMean}\pm\result{JointSd}$ when we include the
binaries at fixed $\alpha_{\rm CE}=1$. The joint central
\result{KiLevel}\% interval is
$\result{JointLo}\le\theta_k\le\result{JointHi}$.
With the original priors the separate means differ by
\result{IsoDnsDiff} times the quadrature sum of the standard
deviations. This ratio ranges from \result{IsoDnsDiffLooLo}
to \result{IsoDnsDiffLooHi} on omitting a binary, with the
largest value obtained without J0453+1559. The upper prior
boundary affects this last fit. The ratio has no calibrated
significance.

\section{Kinematics of the X-ray binaries}\label{sec:xrbdetail}

We use the positions, corrected parallaxes and systemic radial
velocities in Tables~1 and 4 of Zhao et al.~\cite{ZhaoXRB}. In the order
GX~301$-$2, Vela~X$-$1 and Cyg~X$-$1 the parallaxes are 0.28, 0.51 and
0.47~mas and the radial velocities are $4.1\pm2.4$, $-3.4\pm1.0$ and
$-5.1\pm0.5\,\mathrm{km\,s^{-1}}$. We use the proper motions and the
three-dimensional covariance of parallax and both proper motions from
\textit{Gaia} DR3~\cite{GaiaDRThree}. For Cyg~X$-$1 this choice keeps
the optical covariance with the optical proper motion, replacing the
radio proper motion used by Zhao et al. We draw correlated Gaussian
astrometric errors and independent radial velocity errors. We invert
each parallax and transform the velocity at that distance. This
approximates the error distribution in height and velocity about the
reported data. We omit a spatial prior and any correlation of the
astrometry with the inferred stellar parameters. We use the published
peculiar speeds only for comparison.

We take the initial orbit to be circular with a prior uniform in the
logarithm of separation over the radii sampled. For post-explosion
semimajor axis $a$, eccentricity $e$, eccentric anomaly $\mathcal{E}$ at collapse
and signed tilt $\phi$, the separation is $r=a(1-e\cos \mathcal{E})$. At fixed
masses the part of $W_i$ in Eq.~(8) due to the
kick and separation is proportional to
\begin{equation}
 p_{\rm vec}(\mathbf w|\sigma)
 \frac{[G(m+d)]^{3/2} e}{2r^2\sqrt{a}}\frac{2a}{3P}
 \,dP\,de\,d\mathcal{E}\,d\phi .
\end{equation}
Here $p_{\rm vec}$ is the density per unit volume in kick velocity
and $P$ is the period. One factor $1/r$ comes from the separation
prior and the other from the orbital Jacobian. We integrate both
angles over a full turn. At the sampled inclination we average over
the longitude of the ascending node and a rotation about the final
orbital angular momentum, discarding the argument of periastron.

We draw the observed binary properties listed below independently
and require each draw to satisfy the spectroscopic or timing mass function. These summaries do not supply
the joint parameter likelihoods. Masses below are in solar units.

For GX~301$-$2, Kaper et al.~\cite{KaperGX} give a lower limit of
$1.85\pm0.6$ on the neutron star mass for a stellar radius of
$62\,\Rsun$. We instead use their mass ratio $q=m/d=0.046\pm0.014$,
mass function $f=31.1\pm0.9$ and approximate inclination
$i=60^\circ\pm10^\circ$. We set $d=f(1+q)^2/\sin^3 i$ and restrict
$39\le d\le68$, $1\le m\le2.5$ and $0<i<90^\circ$. These cuts
approximate the radius and eclipse constraints. We take
$P=41.498\pm0.002$~d, $e=0.462\pm0.014$ and $M=5.8$, the latter
motivated by the analogues in Ref.~\cite{DashwoodBrownI}.

For Vela~X$-$1 we use the timing solution of Bildsten et al. and
the mass and inclination of Falanga et al. as compiled by
Kretschmar et al.~\cite{KretschmarVela}. We draw
$P=8.964368\pm0.00004$~d, $e=0.0898\pm0.0012$,
the projected pulsar semimajor axis $113.89\pm0.13$ light seconds,
$i=72.8^\circ\pm0.4^\circ$ and $m=2.12\pm0.16$.
We infer $d$ from the timing mass function and take $M=6$.

For Cyg~X$-$1 we use Table~1 of Miller-Jones et al.~\cite{MillerJonesCyg}.
We scale the negative and positive halves of a standard normal variate
by the respective errors for $d=40.6^{+7.7}_{-7.1}$,
$e=0.0189^{+0.0028}_{-0.0026}$ and
$i=27.51^{+0.77}_{-0.57}$ degrees. We infer $m$ from the donor
velocity semiamplitude $75.21\pm0.415\,\mathrm{km\,s^{-1}}$ at
$P=5.6$~d and set $M=m+0.5$. The mean flight time for
$\sigma=80\,\mathrm{km\,s^{-1}}$ is \result{XrbAge}~Myr.
We have not required the donor to survive for that time.

We draw the time since collapse uniformly over 0--10~Myr for
GX~301$-$2 and Cyg~X$-$1 and 0--5~Myr for Vela~X$-$1.
We adopt a solar height of 20~pc, a solar Galactocentric radius
of 8.34~kpc and a flat circular speed of $240\,\mathrm{km\,s^{-1}}$.
In local axes pointing inward, along rotation and northward, the
peculiar velocity $(U,V,W)$ and height $z$ obey
\begin{equation}
 \dot U=-2\Omega V,\quad \dot V=\Omega U,\quad
 \dot z=W,\quad \dot W=-\nu^2 z .
\end{equation}
We fix the circular frequency $\Omega$ at the nominal Galactocentric
radius of each source and take $\nu=0.075\,\mathrm{Myr}^{-1}$.
This linear flow preserves volume. We propagate back to collapse,
subtract Eq.~(7) in the rotating birth frame and
evaluate independent zero-mean Gaussian densities for the birth
height (width 35~pc) and velocity components. We integrate a single
solar velocity with independent Gaussian components
$(10.7\pm1.8,15.6\pm6.8,8.9\pm0.9)\,\mathrm{km\,s^{-1}}$
for all three systems~\cite{ZhaoXRB}.

We checked the orbital Jacobian independently by drawing Cartesian
kicks for circular binaries of masses 6 and 12 with separations
logarithmically uniform from 8 to $260\,\Rsun$. For
$\sigma=80\,\mathrm{km\,s^{-1}}$ we counted bound binaries with
$30<a/\Rsun<150$ and $0.05<e<0.65$. For remnants of mass 1.4 and 3,
respectively, we drew 650\,000 and 350\,000 binaries. The observed
minus predicted counts in units of the binomial standard deviation
were \result{XrbForwardLight} and \result{XrbForwardHeavy}. This comparison tests the predicted distribution of orbits
without making assumptions about Galactic motion.

We use $2^{19}$ scrambled Sobol points per source and a product
Gauss--Hermite rule of orders $(3,9,3)$ for the solar velocity.
To test sensitivity to the progenitor velocity dispersion, we
assign all three binaries the same kick dispersion, with equal
prior probabilities at 30, 50, 80, 120, 180 and
$265\,\mathrm{km\,s^{-1}}$. Increasing the progenitor velocity dispersion from 8 to
$15\,\mathrm{km\,s^{-1}}$ per axis lowers the posterior probability at
$\sigma=265\,\mathrm{km\,s^{-1}}$ from \result{XrbAll} to
\result{XrbHot}. At $8\,\mathrm{km\,s^{-1}}$ per axis, omitting
GX~301$-$2 lowers it to \result{XrbWithoutGX}.
Omitting Vela~X$-$1 or Cyg~X$-$1 gives probabilities
\result{XrbWithoutVela} and \result{XrbWithoutCyg}, respectively,
at $\sigma=265\,\mathrm{km\,s^{-1}}$. For GX~301$-$2 the inverse
sum of squared normalized weights is only \result{XrbEssSmall}
at $\sigma=30\,\mathrm{km\,s^{-1}}$, rising to \result{XrbEssLow}
and \result{XrbEssHigh} at the two dispersions in Table~IV.
The low-dispersion likelihood is poorly sampled.

With an independent scramble and orders $(3,7,3)$, the probability
in the highest cell changes from \result{XrbAll} to
\result{XrbCheckBaseline} for the three binaries and from
\result{XrbHot} to \result{XrbCheckHot} for the larger progenitor
dispersion. With this second rule we change one assumption at a time
from the $8\,\mathrm{km\,s^{-1}}$ calculation. Using uncorrected
parallaxes gives \result{XrbCheckRaw}. Adding in quadrature 0.02~mas
in parallax, $0.03\,\mathrm{mas\,yr^{-1}}$ in each proper motion
and $5\,\mathrm{km\,s^{-1}}$ in radial velocity gives
\result{XrbCheckWide}. These additional errors illustrate possible
systematics. Limiting all flights to 5~Myr gives \result{XrbCheckYoung}.
Using the alternative Vela~X$-$1 solution of Rawls et al.\
($i=78.8^\circ\pm1.2^\circ$, $m=1.770\pm0.083$) from
Ref.~\cite{KretschmarVela} gives \result{XrbCheckAlternate}.
These tests assess numerical and model sensitivity. They do not
calibrate coverage for a selected X-ray sample.

\subsection{Conditional fits to 66 systemic speeds}\label{sec:dbdetail}

The full sample supplies a scalar speed for each binary. We use
the present peculiar speed $s_i$ and its quoted error $\delta_i$
in Table~5 of Ref.~\cite{DashwoodBrownKicks}. We make no subtraction
from $s_i$. For a predicted recoil of magnitude $V$, averaging
over the direction of an isotropic Gaussian velocity perturbation
gives the noncentral Maxwell density
\begin{align}
 p(s_i|V)&=\sqrt{\frac{2}{\pi}}\frac{s_i^2}{a_i^3}
 e^{-(s_i-V)^2/(2a_i^2)}
 \frac{1-e^{-z}}{z},\nonumber\\
 z&=2s_iV/a_i^2,\qquad a_i^2=\delta_i^2+u^2/3 .
\end{align}
The last factor tends to one at zero recoil. The rms progenitor
speed $u$ is $40\,\mathrm{km\,s^{-1}}$ in the reference calculation.
Treating the scalar speed error as an error in each Cartesian
component approximates the astrometric uncertainty. This approximation
loses the directional information retained for the three binaries
in Sec.~II\,B. We use this density in the numerator of
Eq.~(8) without a separate solar velocity integral.

We take masses and periods from Zhao et al.~\cite{ZhaoXRB} and,
for Swift~J1727.8$-$1613, from Ref.~\cite{MataSwift}.
We draw positive masses using the lower and upper quoted errors
on the respective halves of a Gaussian deviate. Rounded zero
errors fix the corresponding mass on that side. Only 38 compact
objects and 48 companions have two-sided mass estimates.
For missing or assumed masses we use log-uniform priors subject
to reported bounds. The ranges in solar masses are $[1,2.5]$
for neutron stars, $[3,25]$ for black holes, $[0.08,2]$ for
low-mass donors and $[2,80]$ for high-mass donors.
We retain the classifications of Ref.~\cite{DashwoodBrownKicks},
including the uncertain assignments of LS~5039 and SS~433.

We draw circular pre-collapse orbits uniformly in log period from
0.1 to $10^4$ days. The donor Roche lobe must exceed
$(d/\Msun)^{0.6}\Rsun$. The ejected mass is uniform from 0.1 to
$5\,\Msun$ for neutron stars and from 0 to $10\,\Msun$ for black
holes. We integrate over the solid angle of kicks that leave a
bound binary, retaining its fraction of the sphere. The logarithm
of the ratio of the present period to the period immediately after
collapse has a zero-mean Gaussian distribution with standard
deviation 0.5 for high-mass donors and 2 for low-mass donors.
We add the fractional period error in quadrature where available.
We omit the period constraint for the five systems with assumed
periods. These prescriptions neglect correlations between mass
transfer, changes in period and the duration of X-ray activity.

We use $2^{18}$ scrambled Sobol points per binary and deposit the
weights for the numerator and denominator separately on 2501 speed
nodes spaced uniformly in the square root of kick speed from
0 to $5000\,\mathrm{km\,s^{-1}}$. We integrate each against the
kick law before taking their ratio. We interpolate the log likelihood
with monotone piecewise cubic polynomials on 401 values of
$\ln\sigma$ or 481 values of $\theta_k$. A second scramble gives
Maxwellian medians of $\result{MotionNsRepeat}$ and
$\result{MotionBhRepeat}\,\mathrm{km\,s^{-1}}$ for neutron stars and
black holes. For the Gamma models we locate the maximum on a $101\times101$ grid
uniform in log shape and log scale, with shape between 0.01 and 100 and
scale from 1 to $10^4\,\mathrm{km\,s^{-1}}$. We then refine the maximum
with the Nelder--Mead method.

\begin{table}
\caption{\label{tab:motiontests}Median Maxwellian kick dispersion
in $\mathrm{km\,s^{-1}}$ from the systemic speeds of 48 neutron-star
binaries and 18 black-hole binaries. Each row changes one assumption
about the progenitors or the subsequent evolution.}
\begin{ruledtabular}
\begin{tabular}{lrr}
Model & NS & BH\\ \hline
Reference & \result{MotionNsMed} & \result{MotionBhMed}\\
Twice the rms speed & \result{MotionNsHot} & \result{MotionBhHot}\\
Twice the scatter in log period & \result{MotionNsWide} & \result{MotionBhWide}\\
No period constraint & \result{MotionNsNoPeriod} & \result{MotionBhNoPeriod}\\
Half the ejected mass & \result{MotionNsLoss} & \result{MotionBhLoss}\\
Mass transfer & \result{MotionNsTransfer} & \result{MotionBhTransfer}\\
\end{tabular}
\end{ruledtabular}
\end{table}

For the mass transfer test in Table~\ref{tab:motiontests}, we add
a mass drawn uniformly from 0 to $2\,\Msun$ to each low-mass donor
and subtract one tenth of that mass from the remnant to estimate
their earlier masses. The largest changes on removing one source
are $\result{MotionCen}\,\mathrm{km\,s^{-1}}$ for Cen~X$-$4 and
$\result{MotionSwift}\,\mathrm{km\,s^{-1}}$ for Swift~J1727.8$-$1613.
For the latter we use the $207\pm7\,\mathrm{km\,s^{-1}}$ of Table~5
of Ref.~\cite{DashwoodBrownKicks} throughout.

We assume the same fraction of slow kicks before disruption
for all 48 neutron-star binaries. For each binary we mix the slow and fast components in
both the numerator and denominator of Eq.~(8)
before taking their ratio. Thus the fraction of slow kicks among
survivors can depend on the measured binary properties. We
multiply the likelihoods of the binaries and integrate the product
over a uniform prior on the slow fraction from 0 to 1 with 64
Gauss--Legendre nodes.
We multiply the resulting likelihood by the independent pulsar
likelihoods at the same $\theta_k$. The mass transfer test gives a
joint median of $\result{MotionJointTransfer}$. Omitting Aql~X$-$1
and LS~5039, with uncertain counterpart and remnant classification,
respectively, gives $\result{MotionOmit}$. No black-hole system
enters this product.

\section{Pulsar--white-dwarf binaries}\label{sec:nswd}
\begin{table*}
\caption{\label{tab:nswd}The kick scale that the test model returns for pulsar--white-dwarf binaries, by the quadrature over kicks and by direct simulation. The difference of the two posterior means is in standard deviations. The span is the range of the difference of the two $\ln L$ curves. The last three rows include the sky speeds. Errors are statistical. A dagger marks a joint fit in which the kick estimates for the two types of white dwarf differ by more than 2.5 combined standard deviations, our limit for quoting a joint value. No row is a measurement of the kicks (see text).}
\begin{ruledtabular}
\begin{tabular}{lccccc}
Systems & $N$ & Quadrature over kicks & Direct simulation & Difference & Span\\
\hline
all, orbits and masses$^\dagger$ & 189 & $-2.81\pm0.21$ & $-2.80\pm0.22$ & $0.05$ & $0.35$\\
all, with sky speeds & 189 & $-2.58\pm0.23$ & $-2.55\pm0.23$ & $0.10$ & $0.48$\\
He white dwarfs & 145 & $-2.79\pm0.25$ & $-2.77\pm0.26$ & $0.08$ & $0.45$\\
CO white dwarfs & 44 & $-1.47\pm0.50$ & $-1.45\pm0.51$ & $0.04$ & $0.38$\\
without short-period He$^\dagger$ & 98 & $-2.18\pm0.47$ & $-2.14\pm0.46$ & $0.09$ & $0.60$\\
\end{tabular}
\end{ruledtabular}
\end{table*}

The sample comes from version \result{WdCatVersion} of the ATNF
catalogue~\cite{Manchester2005ATNF}. It holds the recycled pulsars of the Galactic
field whose companion the catalogue labels a helium or a carbon-oxygen white dwarf.
The eccentric systems and one triple are left out. There are \result{WdN} systems,
\result{WdHeN} with a helium and \result{WdCoN} with a carbon-oxygen white dwarf. Each
enters with its orbital period and its mass function, or with a measured companion
mass. \result{WdSpeedN} of them also have a sky speed from a proper motion and a
distance.

A history of such a system has one supernova. It starts from a binary before the
first supernova, drawn from a population made with COSMIC~\cite{2020ApJ...898...71B}.
As in Sec.~IV, we scale the kick speeds by
$\exp\theta_k$ and the odds of electron capture by $\exp\lambda$. A binary that stays bound is followed to a
neutron star with a white dwarf, nearly always through stable mass transfer. The
likelihood is conditional on whether the white dwarf has a helium or a carbon--oxygen core. For each observed system
the integral over the kick is a quadrature over kick speeds and directions on every
stored binary. A second calculation, direct simulation, draws the kicks at random for
the same binaries. The selection is a test form, without a radio survey or a Galactic
potential.

Table~\ref{tab:nswd} lists the fits. With the sky speeds the model returns
$\theta_k=\result{WdMean}\pm\result{WdSd}$, a median core-collapse kick near
\result{WdCcMed}\,km\,s$^{-1}$. This lies \result{WdIsoDiff} combined standard deviations
below the isolated pulsars of Sec.~IV. The error is statistical. The births are
log-uniform in the masses and the period and do not follow a Galactic birth law. The
Sun's motion and Galactic rotation enter the sky speeds as a scatter of
30\,km\,s$^{-1}$ per component and are not subtracted. Magnetic braking is negligible in this implementation.

The two calculations agree in every row. They share the stored binaries, the evolution
after the supernova and the likelihood, so the comparison tests only the integral over
kicks.

The model fails to reproduce the orbital periods of systems with
helium white dwarfs. At the fitted scale the median period is
\result{WdHePeriodModel} days, compared with \result{WdHePeriodObs}
days in the sample. The \result{WdShortN} helium systems with periods
below \result{WdShortDays} days account for
\result{WdShortCurvLo} to \result{WdShortCurvHi}\% of the
curvature of $\ln L$ at its maximum. Omitting them still gives
a low kick scale, but the estimates for the two types of white dwarf then differ by
\result{WdWindowClassDiff} combined standard deviations.
We show the daggered fits in Table~\ref{tab:nswd} only to
illustrate the response of the model. The failure to reproduce
the periods precludes interpreting the small statistical error
as evidence for a precise measurement of the kicks.

\section{Specifying the progenitor population at birth or at SN1}
\label{sec:birthprior}

\begin{figure*}[t]
\centering
\includegraphics[width=\textwidth]{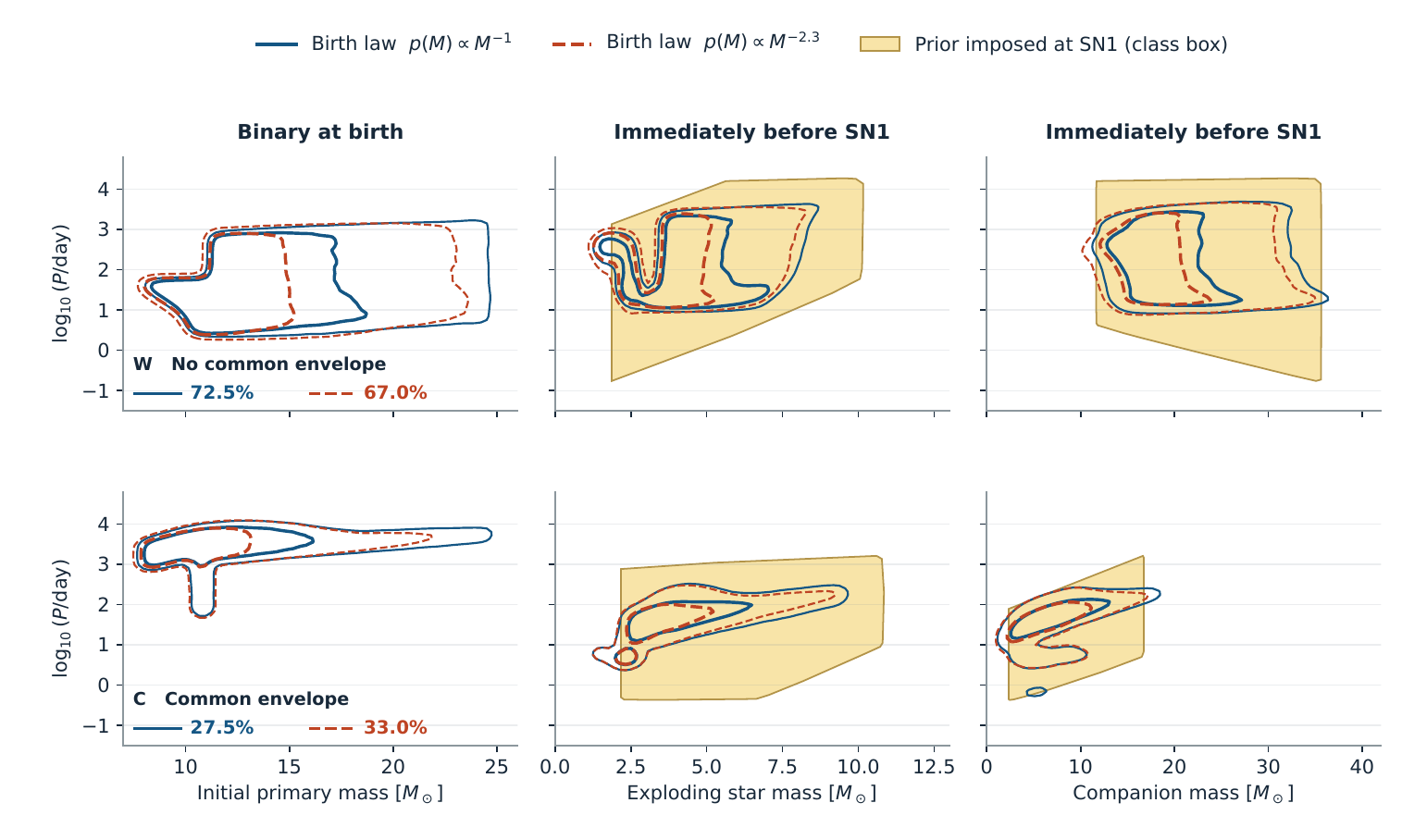}
\caption{\label{fig:birthprior}How the initial primary mass
distribution changes the progenitors of the first supernova (SN1).
Each row follows the same simulated binaries from the zero-age
main sequence (left) to immediately before SN1 (center and right).
The ordinate gives the orbital period at the indicated stage.
Immediately before SN1 the orbit is circular, the exploding star
has lost its hydrogen envelope and its companion is on the main sequence. Binaries in the top row (W) avoided a common envelope before
SN1, though they may have transferred mass stably. Those in the
bottom row (C) passed through a common envelope before SN1.
The percentages give each group's share
of these progenitors for each birth law. For both the solid blue and dashed red curves, thick and thin
contours enclose approximately 50\% and 90\% of the distribution
within each row, respectively. Gold regions show the convex hulls of
the projected mass and separation ranges fitted to each group
at SN1 (the regions labeled ``class box'' in the figure). No cut on survival of either explosion or on pulsar
detection enters this comparison. Adapted from Fig.~2 of
\PaperI{}.\llmfig}
\end{figure*}

\subsection{Which binaries enter the calculation?}

We group the progenitors by their evolution before SN1. Our
prior assigns probability 0.7234 to binaries that avoided a
common envelope (W) and 0.2766 to those that passed through
one (C). This distinction determines the companion's
age and the prescription for the helium shell. In addition to
the continuous distribution of Sec.~\ref{app:chart}, we assign
finite probability to $M_{{\rm CO},1}=1.44\,\Msun$.

A binary whose first common envelope occurs after SN1 belongs
to W. Varying $\alpha_{\rm CE}$ between the explosions leaves
its weight at SN1 fixed. If we vary the efficiency before SN1
as well, we must recompute which binaries reach SN1 and in what state.

Starting at birth changes the population to which the yield
refers. For a binary drawn from the zero-age main sequence,
$u_{\rm b}$ specifies the initial primary mass $M$, mass ratio
$q$, orbital period $P$, eccentricity and metallicity.
For example, a density proportional to $M^{-\alpha}$ per unit
primary mass gives a weight proportional to $M^{1-\alpha}$
for points spaced uniformly in $\ln M$. We normalize the
birth weights over the full range of initial conditions before
applying any requirement on the outcome.

The probability of reaching SN1 by route $r$ is $g_r(u_{\rm b})$,
and the resulting stellar and orbital state is $X_r(u_{\rm b})$.
For either the event integral or the selection yield, denote the
contribution from SN1 onward by $H(x_0)$. The two choices give
\begin{align}
 I_{\rm SN1}&=\int H(x_0)\,d\pi_{\rm SN1}(x_0),\\
 I_{\rm birth}&=\int d\pi_{\rm b}(u_{\rm b})
  \sum_r g_r(u_{\rm b})\,H[X_r(u_{\rm b})].
\end{align}
A merger before SN1 contributes zero to the double neutron star
yield per binary born. We count each route probability once.
We recompute the subsequent history from the evolved state,
including the companion age when the stellar model uses it. Two binaries
with the same $M_2$, $M_{{\rm CO},1}$ and $a_1$ may differ in
envelope mass or companion age and hence in their final orbits.

\subsection{What cancels at fixed catalog size?}

The probability that a binary reaches SN1 along any of the
included routes is
\begin{equation}
 A=\int d\pi_{\rm b}(u_{\rm b})\sum_r g_r(u_{\rm b}).
\end{equation}
For $A>0$, dividing $I_{\rm birth}$ by $A$ averages $H$ over
the states of the binaries that reached SN1. Denote averages
over this population by an overbar. For one survey, the event
density and selection yield per binary born are then
$K_{i,{\rm b}}=A\overline K_i$ and
$\epsilon_{Y,{\rm b}}=A\overline\epsilon_Y$.
At fixed catalog size their ratio gives
\begin{equation}
 \prod_{i=1}^N\frac{K_{i,{\rm b}}}{\epsilon_{Y,{\rm b}}}
 =\prod_{i=1}^N\frac{\overline K_i}{\overline\epsilon_Y}.
\end{equation}
The cancellation holds even when $A$ depends on the model
parameters. A prediction for the number of detections per
binary born retains $A$.

The two priors give the same conditional likelihood if they
produce the same distribution of full stellar and orbital states
at SN1 under the same subsequent physics. Matching only the W
and C fractions is insufficient. For example, at fixed masses
and kick speed, a tighter orbit reduces the kick relative to
the orbital speed and changes the survival probability.

\subsection{Evaluating a birth prior}

For fixed stellar physics we evolve each initial binary once
along the detached, stable transfer, immediate common-envelope
and delayed common-envelope routes. For birth point $j$ we
sum $g_r H$ over routes separately for each observed system
and for selection. Changing only the birth law then requires
a weighted sum of these quantities over $j$. Multiplying by
the probabilities of W and C again would count the evolution before
SN1 twice. A change in the kick law requires new contributions
from SN1 onward. A change in the earlier stellar physics
requires new stellar histories as well.

For the binned comparison with all eight double neutron stars
we fix $Z=0.002$. We draw the primary mass with density
proportional to $M^{-2.3}$ on $[8,25]\,\Msun$, the mass ratio uniformly
on $[0.2,1]$, the period uniformly in its logarithm from 1 to
$3\times10^4$ days, and the eccentricity with density proportional to
$e_0^{-0.45}$ on $[0.001,0.9]$. We weight each state at SN1 by the
birth probability and the probability of reaching it through its
evolutionary channel. We estimate the companion's collapse core from
a single star of its mass at SN1. We sample the first explosion
uniformly in time along the orbit. The probability that the explosion
occurs between eccentric anomalies $\mathcal{E}_1$ and $\mathcal{E}_1+d\mathcal{E}_1$ is
\begin{equation}
 d{\cal P}=\frac{1-e_1\cos \mathcal{E}_1}{2\pi}\,d\mathcal{E}_1,
 \label{eq:natalphase}
\end{equation}
where $e_1$ is the evolved eccentricity. We apply the first kick at
the instantaneous separation and velocity. Thus $H$ includes
the phase average for both the event and the selection integral.

Each of four independent simulations uses a scrambled Sobol grid
of $2^{13}$ birth points and $2^{20}$ draws at SN1 per prior and
kick scale. We average the four estimates of the detected probability
of each bin before evaluating the multinomial likelihood. The ranges
in the text give the variation in the log likelihood difference
when we use each simulation separately.

\subsection{Progenitor dependence at timing precision}\label{sec:birthtiming}

We repeat the joint fit of Eq.~(24) with the birth
distribution above. We use the same \result{KiPrimaryN} double
neutron stars as in Fig.~4, excluding J1829+2456.
For each binary we use the measured period, eccentricity and both
masses with their published marginal errors (Sec.~V).
We recompute $K_i$ and $\epsilon_Y$ and retain the isolated-pulsar
likelihood and the flat prior on
$0\leq\theta_k\leq\result{KiGridHi}$.

Evolving the binary from birth allows an
eccentric orbit at SN1 and changes the prescription for the
companion's collapse core. The birth calculation also includes
stable mass transfer between the explosions (K1) in both integrals.
The pre-SN1 timing calculation omits K1 from the event integral.
The comparison therefore tests the combined effect of these choices.

We use four independently scrambled grids of $2^{16}$ birth
binaries at $Z=0.002$. On each grid we sample the first kick
and integrate over the second kick subject to the measured orbit
and subsequent orbital decay. We average $K_i/\epsilon_Y$ over
grids for each system before multiplying the event densities.
Successive integrations use fresh kicks and concentrate more
draws near births that contributed to the preceding estimates.
They share the birth grids and detection yields.

The three estimates of the joint posterior mean of $\theta_k$
are \result{BirthTimingFirst}, \result{BirthTimingReplay} and
\result{BirthTimingLast}. In the last integration, one initial
binary contributes up to \result{BirthTimingShare}\% of the
grid-averaged conditional density $K_i/\epsilon_Y$ for J0737$-$3039
over the five sampled kick scales in $0\leq\theta_k\leq0.8$. Removing this
binary's contribution to that event integral at every kick scale,
while retaining the observed system and the yield, raises the
mean to \result{BirthTimingOmit}. We also varied the initial
primary mass, mass ratio, period and eccentricity distributions
one at a time. The scatter between integrations is comparable to the
changes in the joint mean among these birth laws.

\subsection{Effect of the initial mass distribution}

Figure~\ref{fig:birthprior} extends the comparison in \PaperI{}
using its baseline \cosmic{} archive. Of two million initially
circular binaries at $Z=0.002$, 1,077,159 reach the stripped-star
and main-sequence companion stage shown. We retain the uniform
mass ratio from 0.2 to 1 and the log-uniform initial period from
1 to 30,000 days. Changing the initial mass density from $M^{-1}$
to $M^{-2.3}$ over $8$--$25\,\Msun$ weights each binary by a
factor proportional to $(M/\Msun)^{-1.3}$. The fraction of these
progenitors that experienced a common envelope rises from 27.5\%
to 33.0\%. These fractions describe the population before SN1.
The 27.5\% includes progenitors outside the fitted ranges of
masses and separations. Within those ranges the fraction that
passed through a common envelope (C) is 27.66\%. We use the
relative abundances of W and C from \PaperI{} in the reference
timing fits.

\subsection{Progenitor populations and the inferred kick scale}\label{sec:metallicity}

\begin{figure*}[t]
\centering
\includegraphics[width=\textwidth]{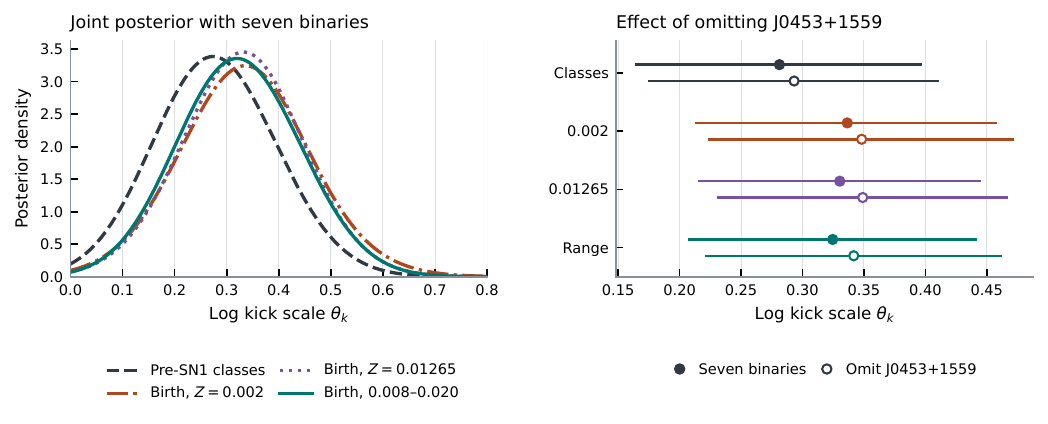}
\caption{\label{fig:figthreeZ}With the binaries grouped by period and eccentricity,
all three birth populations give a larger mean log kick scale
than the prior specified just before SN1 (``Pre-SN1 classes'' in the figure). The central 68\% intervals overlap.
The left panel shows the joint posterior for the isolated pulsars
and seven double neutron stars, integrating over both masses. The two fixed
metallicities are $Z=0.002$ and the geometric mean of the endpoints
of the range $0.008\le Z\le0.020$. For the third birth population
we take $\ln Z$ to be uniform over the same range. The right panel shows posterior
means and central 68\% intervals with all seven binaries (filled)
and after omitting J0453+1559 (open), the only binary with a period
longer than a day. Produced by
\texttt{bin/pathint\_fig3\_z\_plot.py}.\llmfig}
\end{figure*}

To compare progenitor populations for the seven binaries in
Fig.~4, we omit J1829+2456 from the eight systems
above. In Eq.~(24) we replace the timing likelihood
for each binary by the probability that a detected binary falls
in its orbital bin. We divide the sample at $P=1$ day and $e=0.3$
and integrate over both masses. We keep the accretion calibration
and the isolated-pulsar likelihood fixed.

At $Z=0.002$, evolving the binaries from birth raises the joint
posterior mean of $\theta_k$ from $\result{ZFigClassMean}$ for
the prior specified just before SN1 to $\result{ZFigLowMean}$
(Fig.~\ref{fig:figthreeZ}). No companion in this sample provides
a measurement of the birth metallicity. We therefore explore an
illustrative distribution uniform in $\ln Z$ over
$0.008\le Z\le0.020$. Averaging the expected numbers of detections
in each bin over $Z$ before normalizing the bin probabilities
gives a mean of $\result{ZFigRangeMean}$.

To isolate the effect of the spread in metallicity, we fix $Z$
at the geometric mean of the endpoints and retain the same
initial masses, periods and eccentricities. The posterior mean is then $\result{ZFigCenterMean}$.
Allowing for the spread in $Z$ thus changes the mean by
$\result{ZFigCenterShift}\pm\result{ZFigCenterError}$, less than
the change from $\result{ZFigRangeMean}$ to $\result{ZFigRangeOmit}$
when we omit J0453+1559. The quoted uncertainty is the numerical
standard error. We estimated it by leaving out each of four
independent grids of initial binaries in turn, omitting the same
grid from both calculations. Interpolating the binary log likelihood
linearly in $\theta_k$ instead of using a cubic spline changes
the shift due to the spread in $Z$ by an amount comparable to that error.

At large kick scales the simulations yield few long-period binaries
with low eccentricity. Restricting both the likelihood interpolation
and the posterior normalization to $0\le\theta_k\le0.8$ changes
each of the four posterior means by less than $\result{ZFigTailBound}$.

\section{Reconstructing the two supernovae from the orbit}\label{app:chart}

During the explosion the relative velocity of the stars can
change appreciably while their separation remains essentially
fixed. If the second supernova leaves the binary in a nearly
circular orbit, the separation at collapse must therefore be
close to the semimajor axis of the newly formed double neutron
star. For an eccentric orbit the separation can lie anywhere
between periastron and apastron. In applying these constraints
to an observed binary we allow for orbital decay since the
second explosion (Appendix~A).

\subsection{Survival of the first supernova}

We assume a circular orbit before the first supernova. For a
given companion mass $M_2$, our progenitor model specifies the
range of carbon--oxygen core masses $M_{{\rm CO},1}$ of the
exploding star. Both masses enter the limits on the separation
$a_1$. Within these limits the continuous part of the distribution
is uniform in $(M_2,M_{{\rm CO},1},\ln a_1)$.
The coordinates $r_{\rm co}$ and $t_a$ give the fractional positions
within the intervals in core mass and $\ln a_1$, respectively.
For example, $t_a=1/2$ corresponds to the geometric mean of the
limiting separations. For binaries assigned the minimum core mass
we omit $r_{\rm co}$.

The mass lost and the change in relative speed determine whether
the stars remain bound. In units of the initial relative orbital
speed $v_{\rm orb}$, the kick has components $\nu_r$ along the line
of centers, $\nu_t$ along the orbital motion and $\nu_z$ normal to
the orbital plane. Immediately after the explosion the transverse
speed is $p_\perp=v_{\rm orb}\sqrt{(1+\nu_t)^2+\nu_z^2}$.
If the total mass changes from $M$ to $M'=\mu M$, the binary
remains bound when $\nu_r^2+(p_\perp/v_{\rm orb})^2<2\mu$.
Conservation of energy and angular momentum then gives the
new semimajor axis $a'$ and eccentricity $e'$,
\begin{equation}
 \frac{a_1}{a'}=2-\frac{\nu_r^2+(p_\perp/v_{\rm orb})^2}{\mu},
 \quad 1-e'^2=\frac{a_1}{\mu a'}\left(\frac{p_\perp}{v_{\rm orb}}\right)^2.
 \label{eq:nuchart}
\end{equation}

\subsection{Averaging over the orbital tilt}

For a circular binary losing less than half its mass, a kick
that exactly reverses the relative orbital velocity gives the
same semimajor axis and eccentricity as symmetric mass loss
alone. More generally, at fixed radial and transverse speeds
we can rotate the transverse velocity without changing either
$a'$ or $e'$. Since the subsequent evolution in our model is
independent of the tilt, we integrate over these rotations when
weighting the first kick.

The angle of this rotation is
$\chi=\operatorname{atan2}(\nu_z,1+\nu_t)$. At fixed $v_{\rm orb}$ the
area element in the transverse velocity plane is
$p_\perp\,dp_\perp\,d\chi=p_\perp^2\,d\ln(p_\perp/v_{\rm orb})\,d\chi$.
Including the radial component gives
\begin{equation*}
 d^3\mathbf w_1=v_{\rm orb}p_\perp^2\,d\nu_r\,
 d\ln(p_\perp/v_{\rm orb})\,d\chi,
\end{equation*}
hence $J_1$ in Eq.~(12b).

At either explosion, nearly aligned transverse velocities can
require a small kick even when both orbital speeds are large.
For a Maxwellian kick distribution the angular integral in
Eq.~(11) reduces to a modified Bessel function.
For log-normal kicks we concentrate the integration points near
alignment. With $s$ a typical kick speed and $p_\perp$ and
$q_\perp$ the transverse speeds after and before the explosion,
we use
\begin{equation}
 \tan(\varphi/2)=\lambda\tan(t/2),\qquad
 \lambda=\frac{s}{\sqrt{s^2+4p_\perp q_\perp}} .
\end{equation}
Here $\lambda$ sets the angular spacing of the integration points.
As the orbital speeds increase relative to $s$, the same 32
midpoints in $t$ resolve a narrower range of tilts near $\varphi=0$.

\subsection{Orbital phase of the second supernova}

For a given pair of remnant masses, Kepler's third law fixes the
semimajor axis $a_P$ corresponding to the period inferred for the binary at
formation. At separation $a_2$ a circular progenitor can produce
this orbit only if
\begin{equation}
 q=a_P(1-e)\leq a_2\leq a_P(1+e)=Q .
\end{equation}
For $e>0$ and $q<a_2<Q$ there are two possible explosion points,
one with the stars moving apart just after the explosion and one
with them approaching. The two radial kicks have opposite signs
and equal probability for isotropic kicks. This accounts for the
factor of two in Eq.~(13). For a circular final orbit
the separation must equal $a_P$ and the period gives no information
about the phase.

To weight these solutions we change variables from the separation
$r$ and kick $\mathbf w_2$ to the new semimajor axis $a_f$,
eccentricity $e$, eccentric anomaly $\mathcal{E}$ and tilt $\varphi_2$.
The Jacobian $J_2$ in Eq.~(12c) converts
$da_f\,de\,d\mathcal{E}\,d\varphi_2$ to $dr\,d^3\mathbf w_2$.
Since $r=a_f(1-e\cos \mathcal{E})$, fixing $r=a_2$ gives the additional
factor $|\partial a_f/\partial r|_{e,\mathcal{E}}=a_f/a_2$.

A finite period uncertainty allows a range of explosion phases.
Let $\ell_{P,c}$ be the logarithm of the period in days for a circular
orbit of radius $a_2$ with the same remnant masses. At eccentric
anomaly $\mathcal{E}$, Kepler's law gives
\begin{equation}
 \ell_P(\mathcal{E})=\ell_{P,c}-\tfrac32\log_{10}(1-e\cos \mathcal{E}).
\end{equation}
For a measured log period $d_P$ with standard error $\sigma_P$
and $e>0$, we find the interval $[\mathcal{E}_a,\mathcal{E}_b]$ in $[0,\pi]$ consistent
with $|\ell_P-d_P|<8\sigma_P$ by inverting this relation,
\begin{equation}
 \cos \mathcal{E}=\frac{1-10^{-(\ell_P-\ell_{P,c})/1.5}}{e}.
\end{equation}
We retain only the overlap with the physically allowed period
range. Integrating directly over $\mathcal{E}$ keeps the integrand finite
even at periastron and apastron.

Near periastron or apastron the separation changes very little
with phase. Consequently a narrow interval in separation can
admit a wide range of phases. For an exact period and an interior
solution $\mathcal{E}^*$, the integral in Eq.~(13) tends to
\begin{equation}
 \frac{2W(\mathcal{E}^*)}{|d\ell_P/d\mathcal{E}|_{\mathcal{E}^*}},\qquad
 \cos \mathcal{E}^*=\frac{1-a_2/a_P}{e}.
\end{equation}
Here $W$ contains the remaining phase-dependent weights. The
derivative vanishes at both apsides because
$\sin \mathcal{E}^*=\sqrt{(a_2-q)(Q-a_2)}/(a_P e)$.
Inferring the phase from the period thus introduces an integrable
inverse square root singularity at periastron and apastron.

Alternatively, at fixed phase the required separation at the
second explosion is $a_2=a_P(1-e\cos \mathcal{E})$.
We then vary the separation before the first explosion through
$t_a$ until the intervening binary evolution gives this $a_2$.
Equation~(14) sums the contributions from all such
solutions with nonzero $\partial \ell_P/\partial t_a$. We describe
the numerical test of this procedure in Sec.~\ref{app:exact}.